\documentclass[11pt]{article}
\usepackage[letterpaper,textwidth=126.53mm,textheight=193.31mm,centering]{geometry}
\usepackage{amsmath,amssymb,amsthm,graphicx}
\usepackage{flafter}
\usepackage{microtype}
\usepackage[numbers]{natbib}
\usepackage{xurl}
\usepackage[colorlinks=true,citecolor=blue,urlcolor=blue,linkcolor=blue]{hyperref}
\theoremstyle{plain}
\newtheorem{theorem}{Theorem}[section]
\newtheorem{lemma}[theorem]{Lemma}
\newtheorem{proposition}[theorem]{Proposition}
\newtheorem{corollary}[theorem]{Corollary}
\theoremstyle{definition}
\newtheorem{definition}[theorem]{Definition}

\newtheorem{remark}[theorem]{Remark}
\newcommand{\Z}{\mathbb Z}
\newcommand{\N}{\mathbb N}
\newcommand{\R}{\mathbb R}
\newcommand{\E}{\mathbb E}
\newcommand{\Var}{\operatorname{Var}}
\newcommand{\Cov}{\operatorname{Cov}}
\newcommand{\ord}{\operatorname{ord}}
\newcommand{\KL}{\operatorname{KL}}
\newcommand{\TV}{\operatorname{TV}}
\newcommand{\Om}{\Omega}

\newcommand{\dd}{\mathrm d}
\title{A denominator-weighted thermodynamic formalism for the Collatz map}
\author{Siddharth Sharma\\[2pt]\small\href{mailto:ssharma6@terpmail.umd.edu}{\texttt{ssharma6@terpmail.umd.edu}}}
\date{}
\hypersetup{pdftitle={A denominator-weighted thermodynamic formalism for the Collatz map},pdfauthor={Siddharth Sharma}}
\begin{document}
% Break long aligned derivations only between equation rows, and keep
% page spacing natural rather than stretching vertical glue to fill pages.
\raggedbottom
\allowdisplaybreaks[2]
\setlength{\textfloatsep}{14pt plus 3pt minus 3pt}
\setlength{\intextsep}{12pt plus 3pt minus 3pt}
\setlength{\floatsep}{12pt plus 3pt minus 3pt}
\setcounter{topnumber}{2}
\setcounter{bottomnumber}{2}
\setcounter{totalnumber}{3}
\renewcommand{\topfraction}{0.85}
\renewcommand{\bottomfraction}{0.75}
\renewcommand{\textfraction}{0.12}
\renewcommand{\floatpagefraction}{0.75}
\maketitle
\begin{abstract}This work focuses on the statistical mechanics of the Collatz map. The microstates used in the calculations are finite valuation histories of the accelerated map. For each history we use the logarithm of the reduced denominator of its rational affine fixed point as a nonadditive potential. To calculate the Gibbs partition function in the thermodynamic limit, we develop a centered cyclic deletion procedure that incorporates fixed-composition entropy into classical congruence-based counting. The improvement over elementary numerator counting gives an explicit two-branch pressure, first-order coexistence, exponential suppression of intermediate sectors and critical fluctuations. The fluid pressure persists upon excluding repeated words; after removing the all-one word, nonconstant repeated blocks recover both branches along horizons with two diverging factors. We also relate the ensemble to integer trajectories. The finite-interval Haar transfer gives a relative error bound of $3^r/M$ for nonnegative weighted statistics at horizon $r$ and $M$ odd starting values. Above an explicit cutoff growing at most polynomially in $r$, multiplicative survival and exact non-descent coincide. This gives integer interpretations of the pressure and denominator concentration in the specified joint limit. We derive canonical thermodynamic relations, stationary-law fluctuation identities and guarded block composition. The Gibbs law can describe an auxiliary nonequilibrium steady-state with probability currents. We use compatibility-corrected work and conditional potentials to characterize interactions and information loss upon coarse-graining. Signed realization, escape, reconstruction and modular cancellation relate the ensemble to individual histories. The results give a correlated block-renormalization formalism based on exact arithmetic.
\end{abstract}
\section{Introduction}
We begin with the statement of the problem and the form of the map that we will be using for the calculations in this paper. The classical Collatz map on the integers is defined as follows,
\[
C(n)=\begin{cases}
 n/2,& n\equiv0\pmod2,\\
 3n+1,& n\equiv1\pmod2.
\end{cases}
\]
The Collatz conjecture is that for every positive integer, the iteration of $C$ will eventually get us to one. The difficulty is in making this statement for all positive integers.

For the purpose of studying these iterations, we do not need to treat each division by two as a separate step. A nonzero even integer, irrespective of its sign, becomes odd after a finite number of such divisions. We can therefore go from an odd integer to the next odd integer by multiplying by three, adding one and dividing by the largest power of two by which the resulting integer is divisible. This is the accelerated map that will be used throughout the paper. In doing so we retain the sequence of odd integers in the original trajectory. The construction for negative integers is the same and for zero, which is a fixed point of $C$, there is no such acceleration.

One way of looking at the problem is through the statistics of the powers of two that occur in the successive divisions. These statistics tell us something about the behavior of a typical integer and are useful for that very reason. The question of what happens for every integer is a different one. In the present work we will construct a statistical ensemble of finite arithmetic histories and, at the same time, characterize the sets of integers that realize these histories.

Before discussing the ensemble, we need to specify what is meant by thermodynamics in the context of this problem. The connection between dynamical systems and thermodynamics is well established through the work on equilibrium states by Bowen \citep{bowen}, the thermodynamic formalism of Ruelle \citep{ruelle}, and the variational principle for pressure due to Walters \citep{walters}. Here we will use a different construction, one that starts with finite weighted combinatorial ensembles and for which the free energy is calculated in the limit of increasing system size. Our system size is the number of accelerated odd steps, and the ensemble consists of histories that satisfy a survivor constraint. The pressure is the logarithm of the partition function per unit system size. What is somewhat different about the potential that we use is that it involves the reduced denominator of the rational fixed point of an affine block. We introduce a field conjugate to the logarithm of this denominator. As opposed to a potential that is a sum of contributions from the individual steps, it depends on the history in its entirety. This has implications for the renormalization procedure, in that the probability laws for two blocks cannot in general be treated as independent.

A question that arises in such a construction is whether the Gibbs distribution that we obtain is an equilibrium distribution. It is important here to distinguish between the distribution of microstates and the dynamics of the system. For a finite-state Markov process at a steady state the net probability flux into a state is zero. This does not imply that the net flux on each edge is zero, which is the additional requirement for detailed balance. The distinction between the steady-state distribution and the probability currents has been discussed by Zia and Schmittmann \citep{zia}. In this work we demonstrate that the finite Gibbs law can also be the distribution of a nonequilibrium steady-state (NESS) of an auxiliary process. There are three indices involved, i.e., the native iteration index $j$, the history length $r$, and the time $\tau$ of the auxiliary Markov process. The microstates of the latter are finite histories and not the integers of the native iteration. It is with this distinction in mind that we will calculate work and entropy production.

\subsection{Historical context and scope}
There is a substantial literature on the $3x+1$ problem and its generalizations. For a historical account we refer the reader to the survey of Lagarias \citep{lagarias85} and his later overview of the problem \citep{lagariasoverview}. His annotated bibliographies are useful in understanding how the different approaches to the problem developed, both in the literature before 2000 \citep{lagariasbib} and in the subsequent works \citep{lagariasbib2}.

The probabilistic approaches to the problem are particularly relevant to the present work. Lagarias and Weiss \citep{lagariasweiss} used two stochastic models, a random walk and a branching process, while the analysis of Kontorovich and Lagarias \citep{kontorovich} gives an intuition for the negative mean logarithmic drift. The statistics of preimage trees have been investigated in \citep{applegatetrees} and rigorous lower bounds on total stopping times in \citep{applegate03}. Applegate and Lagarias use tree searches to obtain density bounds \citep{applegate95a}; another method is through difference inequalities \citep{applegate95b}, which was subsequently refined by Krasikov and Lagarias \citep{krasikov}. These works count integer starting points in the density calculations. We will be counting histories, i.e., positive-composition words having specified reduced denominators. Benford behavior of logarithmic trajectory observables has been investigated in \citep{benford}. Of particular significance for the behavior of typical integers is the almost-all-orbits result of Tao \citep{tao}. In using probability in the present work we will keep track of the distinction between a distribution of starting integers and a distribution of finite valuation words.

The use of the thermodynamic formalism for Collatz is itself not new. The work of Santana \citep{santana}, in the revision cited here, deals with invariant measures, equilibrium states and cycle counts for partitioned maps from the viewpoint of topological and ergodic theory. Our aim is to use a potential for the entire word in a finite-horizon survivor ensemble. To calculate with such a potential we need a counting result for denominators at fixed composition, and this is where the congruence-based reconstruction method of Lagarias becomes important. We discuss Section 4 of his 1990 paper when developing our counting argument. From the resulting estimate we calculate the two-field pressure and later construct a block composition procedure in which the correlations are retained.

\subsection{Principal results}
We first develop the arithmetic of the accelerated map for signed integers, including the composition of affine blocks and the information necessary to determine their integer realization sets. What follows is a thermodynamic calculation on the \emph{multiplicative-survivor} ensemble. The main step in this calculation is Theorem~\ref{thm:sector}, which we prove using centered cyclic deletion. If the numerator of a block is sufficiently small, it is possible to reconstruct the deleted block; a geometric product cost then helps us count the number of records that have to be retained. For a uniform estimate we use the classical lower bound for linear forms in logarithms to control the arithmetic gap. To appreciate the significance of this construction we compare it with an elementary estimate in Proposition~\ref{prop:elementarysector}. The improvement for the intermediate denominator sectors is what makes the pressure optimization possible. We then calculate the coexistence and fluctuation properties of the ensemble. Theorem~\ref{thm:restrictedpressure} addresses whether the fluid pressure persists when repeated histories are excluded. Of importance for the original integer problem is Theorem~\ref{thm:haartransfer}, where we obtain a relative error estimate for the weighted statistics on finite intervals of positive odd integers and an exact cutoff for the first failure of the multiplicative condition. The subsequent arithmetic questions concern escape from an integer starting point, reconstruction from part of a history and the transport of modular cancellation under block composition.

The accompanying electronic appendix uses Lean 4 \citep{lean4} and Mathlib \citep{mathlib}. Formal counterparts and supporting declarations are identified immediately after the corresponding analytical proofs. The identifier G$n$ (with the displayed module number) denotes the unique file \texttt{GeneralG}$n$\texttt{*.lean} in \texttt{CollatzFormal/}, and the following identifier denotes the declaration within that file. The declaration index supplies the full qualified names. Local annotations specify the mathematical scope of the formal statements, including explicit premises and analytical extensions. Throughout, $\log$ denotes the natural logarithm, $\log_2$ the logarithm to base two, and $\ord_2$ the two-adic valuation. We write $\mathbb N=\{1,2,\ldots\}$ and use $0\log0=0$.

\section{Exact arithmetic and realization}\label{sec:arith}
Let $\Z_{\rm odd}$ be the odd integers. For $n\in\Z_{\rm odd}$ define
\begin{equation}
T(n)=\frac{3n+1}{2^{\ord_2(3n+1)}}.
\end{equation}
The numerator never vanishes on integer input, including negative input. The unaccelerated map on nonzero even integers reaches an odd integer after finitely many halvings, and zero is treated separately as a fixed point.

The idea of writing the affine map for a word in this manner is a run-length version of the classical equation for rational cycles. For the background to the construction we refer the reader to the cycle analysis of B\"ohm and Sontacchi \citep{bohm} and the monograph of Wirsching \citep{wirsching}.
\begin{definition} For a nonempty word $w=(a_1,\dots,a_r)$ of positive integers, let $K_j=\sum_{i=1}^j a_i$, $K_0=0$, and
\begin{equation}\label{eq:aff}
A_w=3^r,\quad B_w=2^{K_r},\quad
C_w=\sum_{j=0}^{r-1}3^{r-1-j}2^{K_j}.
\end{equation}
Write $T_w(x)=(A_w x+C_w)/B_w$. This is an affine map on the rationals, and represents an accelerated integer history only on its realization set. For the empty word use $(A,B,C)=(1,1,0)$.
\end{definition}

\begin{proposition}[Affine composition]\label{prop:semigroup}
For a word $uv$ formed by appending $v$ to $u$,
\begin{equation}\label{eq:compose}
 (A_{uv},B_{uv},C_{uv})=(A_v A_u,B_v B_u,A_v C_u+B_u C_v).
\end{equation}
This defines an associative product with identity the empty block.
\end{proposition}
\begin{proof}
For a single letter $a$, $T_a(x)=(3x+1)/2^a$ and $(A_a,B_a,C_a)=(3,2^a,1)$. The formula for $C_w$ gives, on appending a letter $a$,
\begin{align*}
C_{wa}&=\sum_{i=0}^{r}3^{r-i}2^{K_i}
 =3\sum_{i=0}^{r-1}3^{r-1-i}2^{K_i}+2^{K_r}\\
 &=3C_w+B_w,\quad A_{wa}=3A_w,\quad B_{wa}=2^a B_w.
\end{align*}
Thus induction gives the claimed affine representation at every length. More generally,
\begin{align*}
T_v(T_u(x))&=\frac{A_v(A_ux+C_u)/B_u+C_v}{B_v}\\
 &=\frac{A_vA_ux+A_vC_u+B_uC_v}{B_vB_u},\\
C_{(uv)z}&=A_z(A_vC_u+B_uC_v)+B_uB_vC_z\\
 &=A_zA_vC_u+B_u(A_zC_v+B_vC_z)=C_{u(vz)}.
\end{align*}
The identities $A_{(uv)z}=A_zA_vA_u=A_{u(vz)}$ and $B_{(uv)z}=B_zB_vB_u=B_{u(vz)}$ establish associativity. Substituting $(1,1,0)$ on either side leaves all three coordinates unchanged.
\end{proof}
\par\smallskip{\small\raggedright\noindent\textit{Lean 4 appendix.} Formal counterparts: concrete translation composition and associative block product. G01 \path{translation_append}; G96 \path{compose_assoc}; G96 \path{word_append}.\par}

\begin{proposition}[Exact cylinder and outgoing precision]\label{prop:cylinder}
For a nonempty valuation word $w$, the integers realizing it form precisely one odd residue class modulo $2^{K_r+1}$, specified by
\begin{equation}\label{eq:cyl}
A_w n+C_w\equiv 2^{K_r}\pmod {2^{K_r+1}}.
\end{equation}
For an odd endpoint residue $y\bmod 2^m$ with $m\ge1$, its pullback is the class
\begin{equation}
 n\equiv A_w^{-1}(2^{K_r}y-C_w)\pmod{2^{K_r+m}}.
\end{equation}
\end{proposition}
\begin{proof}
Use the odd $2$-adic integers $1+2\mathbb Z_2$ (for the conjugacy background see \citep{bernstein}). For $y\in1+2\mathbb Z_2$, let $I_a(y)=3^{-1}(2^ay-1)$. Then
\begin{align*}
I_a(y)&\equiv -1\equiv1\pmod2,\\
 3I_a(y)+1&=2^a y,\qquad \ord_2(3I_a(y)+1)=a,\\
T(I_a(y))&=y,\qquad I_a(T(n))=n\quad(\ord_2(3n+1)=a).
\end{align*}
Successively composing the inverse branches, and using \eqref{eq:compose}, gives
\[
I_{a_1}\circ\cdots\circ I_{a_r}(y)
 =A_w^{-1}(B_wy-C_w).
\]
Putting $y=1+2z$ with $z\in\mathbb Z_2$ yields
\begin{align*}
 n&=A_w^{-1}(B_w-C_w)+2^{K_r+1}A_w^{-1}z,\\
 \{n:y\in1+2\mathbb Z_2\}&=A_w^{-1}(B_w-C_w)+2^{K_r+1}\mathbb Z_2,
\end{align*}
since $A_w$ is a unit. This proves the congruence and its converse in $\mathbb Z_2$. For an integer in this class, the first prescribed branch has $3n+1\in2^{a_1}(1+2\mathbb Z_2)$. Because $3n+1\in\mathbb Z$, the quotient $(3n+1)/2^{a_1}$ is an odd integer. Inducting gives integer realization of every branch. Finally, for an odd integer $y_0$ and $m\ge1$ write $y=y_0+2^m z$. Then
\begin{align*}
 n&=A_w^{-1}(B_w y_0-C_w)+2^{K_r+m}A_w^{-1}z,\\
 n&\equiv A_w^{-1}(B_w y_0-C_w)\pmod {2^{K_r+m}},
\end{align*}
which gives both necessity and sufficiency of the endpoint pullback.
\end{proof}
\par\smallskip{\small\raggedright\noindent\textit{Lean 4 appendix.} Formal counterparts: exact cylinder class, affine trace and guarded precision; the displayed pullback formula specializes these identities. G12 \path{exact_cylinder}; G97 \path{trace_affine}; G100 \path{guarded_exact}; G100 \path{precision_consumption}.\par}

Normalized Haar measure on the odd two-adic integers assigns the cylinder mass $2^{-K_r}$.
Indeed the measure of a residue class modulo $2^{K_r+1}$ in $\mathbb Z_2$ is $2^{-(K_r+1)}$, while the odd set has mass $1/2$. Hence the conditional mass is $2^{-K_r}=\prod_{j=1}^r 2^{-a_j}$, with $\sum_{a\ge1}2^{-a}=1$.
This gives a geometric distribution for the individual valuations, with probability $2^{-a}$ for $a\ge1$, and gives the exact law for the finite set of coordinates under two-adic Haar measure. What happens if we keep extending the word? The nested cylinders for an infinite word determine a two-adic point, which need not be a positive integer. For any finite word, on the other hand, no matter how long its growth history, there are arbitrarily large positive integers that realize it.

For nonempty $w$ put
\begin{equation}\label{eq:gap}
G_w=|A_w-B_w|,\qquad d_w=\gcd(G_w,C_w),\qquad D_w=G_w/d_w.
\end{equation}
Since $A_w$ and $B_w$ are powers of different primes, $G_w>0$ and is coprime to six. The rational fixed point is
\begin{equation}\label{eq:q}
 q_w=\frac{C_w}{B_w-A_w}=\frac{p_w}{D_w},\qquad \gcd(p_w,D_w)=1,
\end{equation}
where $p_w$ is signed. Note that both $p_w$ and $D_w$ are odd. It is $D_w$ that we will be using for the arithmetic potential. The denominator itself occurs in the classical rational-cycle problem, in particular in \citep{lagarias90}. What we will do is to use it in the construction of a finite-word Gibbs distribution. The fixed point is an odd two-adic rational and, by the inverse-branch argument, realizes the repeated word in the two-adic sense.
In fact $B_wq_w=A_wq_w+C_w$, so $q_w=I_{a_1}\circ\cdots\circ I_{a_r}(q_w)$. Since $q_w\in1+2\mathbb Z_2$, Proposition~\ref{prop:cylinder} applies to each repetition. The rational-cycle viewpoint is further developed for fixed denominators in \citep{brent}.
It is worth noting the difference between $B_w$, the denominator in the affine map, and $D_w$, the denominator of the reduced rational fixed point. For $D_w=1$ the fixed point is an integer and if it is positive, it gives a positive periodic orbit.

\begin{lemma}[Numerator injectivity]\label{lem:inject}
For fixed length $r$ and valuation sum $K$, $w\mapsto C_w$ is injective.
\end{lemma}
\begin{proof}
For any nonempty word $C_w\equiv 3^{r-1}\equiv1\pmod2$. If $r=1$, $C_w=1$ and $w=(K)$, so the result holds. For $r\ge2$,
\begin{align*}
C_w-3^{r-1}&=\sum_{j=1}^{r-1}3^{r-1-j}2^{K_j}\\
 &=2^{a_1}\sum_{i=0}^{r-2}3^{r-2-i}2^{K_{i+1}-a_1}\\
 &=2^{a_1} C_{(a_2,\ldots,a_r)}.
\end{align*}
The suffix numerator is positive and odd. Hence
\[
 a_1=\ord_2(C_w-3^{r-1}),\qquad
C_{(a_2,\ldots,a_r)}=2^{-a_1}(C_w-3^{r-1}).
\]
If two words of length $r$ and sum $K$ have equal numerator, these two formulas give equal first letters and equal suffix numerators. The suffixes have length $r-1$ and sum $K-a_1$. The induction hypothesis identifies them, and therefore identifies the original words.
\end{proof}
\par\smallskip{\small\raggedright\noindent\textit{Lean 4 appendix.} Formal counterpart: fixed-length, fixed-total injectivity for positive valuation words. G07 \path{translation_injective_fixed_total}.\par}

\section{The trajectory ensemble}\label{sec:ensemble}
We now need a condition on the words that will be included in the ensemble. The stopping-time approaches of Terras \citep{terras} and Everett \citep{everett} use the coefficients of the iteration; see also \citep{rozier} for the distinction between the multiplicative predictions and the behavior of finite integer trajectories. We will first use a condition on the multiplicative coefficient of the affine map, as opposed to a condition on the exact integer first descent.
Set $h=\log2$, $g=\log3$, $\kappa=g/h$ and $H_j=jg-hK_j$. Define the finite set
\begin{equation}
 \Om_r=\{w\in\N_{\ge1}^r:H_j\ge0\text{ for all }1\le j\le r\}.
\end{equation}
We call a word in $\Om_r$ a multiplicative survivor. For a positive integer that realizes the word, the translation term in the affine map is positive. This means that our survivor condition is sufficient for the integer not to have a descent below its initial value over the given horizon. It is not necessary. Since $H_r\ge0$, we have $r\le K_r\le \kappa r$ and hence $\Om_r$ is a finite set. In particular, the word with all its entries equal to one is in this set for every $r$.
For $n>0$ realizing $w$ and $1\le j\le r$,
\[
 \frac{T_{w_{1:j}}(n)}{n}=e^{H_j}+\frac{C_{w_{1:j}}}{2^{K_j}n}\ge e^{H_j}.
\]
So, $H_j\ge0\Rightarrow T^j(n)\ge n$. Note that the converse does not follow because of the positive translation term.

For real $\beta,t$ and $r\ge1$, define
\begin{equation}\label{eq:Z}
Z_r(\beta,t)=\sum_{w\in\Om_r} e^{-\beta hK_r(w)+t\log D_w},\qquad
P_r=r^{-1}\log Z_r,
\end{equation}
and define the normalized probability law
\[
 \mu_{r,\beta,t}(w)=Z_r(\beta,t)^{-1}e^{-\beta hK_r(w)+t\log D_w},\qquad w\in\Om_r.
\]
For the thermodynamic limit we use $\beta>0$. There are two regimes to consider for the field $t$. For a positive field the weighting favors larger denominators, whereas for a negative field it favors smaller ones. At $\beta=1,t=0$ we recover the Haar probability law of the words conditioned on survival. By changing the fields we get a family of tilted probability distributions on the same space of words.

Recall the maximum-entropy formulation of statistical mechanics due to Jaynes \citep{jaynes}. We first state the Gibbs variational formula for our finite ensemble. The distinction from the theory of infinite-volume Gibbs measures (see Georgii \citep{georgii}) will become important when we discuss the limit.
\begin{equation}\label{eq:gibbs}
 \log Z_r=\max_{\nu\in\mathcal P(\Om_r)}\{S(\nu)-\beta h\E_\nu K_r+t\E_\nu\log D\},
\end{equation}
where $\mathcal P(\Om_r)$ is the simplex of probability laws on $\Om_r$ and $S(\nu)=-\sum_w\nu(w)\log\nu(w)$.
This is Shannon entropy \citep{shannon}. Relative entropy is the Kullback--Leibler divergence \citep{kullback}; the optimization is an elementary information projection in the sense of \citep{csiszar}. Indeed,
\begin{align*}
 \KL(\nu\Vert\mu)&=\sum_w\nu(w)\log\nu(w)-\sum_w\nu(w)\log\mu(w)\\
 &=-S(\nu)+\beta h\E_\nu K_r-t\E_\nu\log D+\log Z_r.
\end{align*}
With $z_w=\nu(w)/\mu(w)$, $z\log z-z+1\ge0$ and $\sum\nu=\sum\mu=1$ give $\KL=\sum_w\mu(w)(z_w\log z_w-z_w+1)\ge0$, with equality exactly when $z_w=1$ for every $w$.
This gives $\mu_{r,\beta,t}$ as the unique maximizer. What we have determined is the distribution of the histories. To describe a process with these distributions we would also need the transition probabilities or, for a process on infinite words, consistency of the distributions at different horizons.

\par\smallskip{\small\raggedright\noindent\textit{Lean 4 appendix.} Formal counterparts: joint partition and normalized Gibbs law on actual survivor states. G83 \path{survivor_joint_partition}; G83 \path{survivor_joint_pressure}; G83 \path{gibbs_full}.\par}

\subsection{Finite histories, projective consistency and stationarity}\label{subsec:projective}
Let $\pi_{r+1,r}$ discard the last valuation of a survivor word. The prefix constraint guarantees $\pi_{r+1,r}(\Om_{r+1})\subseteq\Om_r$, but it does not guarantee that $\mu_{r,\beta,t}=(\pi_{r+1,r})_*\mu_{r+1,\beta,t}$. For an explicit counterexample choose $\beta=1,t=0$. The inequalities $2^{K_j}\le3^j$ give
\begin{align*}
 \Om_2&=\{(1,1),(1,2)\},\\
 \Om_3&=\{(1,1,1),(1,1,2),(1,2,1)\},\\
Z_2(1,0)&=2^{-2}+2^{-3}=3/8,\\
Z_3(1,0)&=2^{-3}+2\cdot2^{-4}=1/4.
\end{align*}
Consequently
\begin{align*}
 \mu_{2,1,0}(1,1)&=\frac{1/4}{3/8}=2/3,\\
 \mu_{2,1,0}(1,2)&=\frac{1/8}{3/8}=1/3,\\
 (\pi_{3,2})_*\mu_{3,1,0}(1,1)&=\frac{1/8+1/16}{1/4}=3/4,\\
 (\pi_{3,2})_*\mu_{3,1,0}(1,2)&=\frac{1/16}{1/4}=1/4.
\end{align*}
Note that we did not need a denominator field to get this discrepancy. The finite Gibbs distributions in general cannot be the marginals of one and the same distribution of infinite histories.

This raises the question of whether we can at least obtain a limiting probability distribution for the prefixes along a subsequence. To see this, consider a coordinate $j$. The positivity of the valuations preceding it gives
\begin{align*}
K_{j-1}&\ge j-1,\qquad K_j\le\lfloor\kappa j\rfloor,\\
 1\le a_j&=K_j-K_{j-1}\le\lfloor\kappa j\rfloor-j+1.
\end{align*}
The coordinate sets are finite. Every survivor word extends indefinitely by appending ones, since $H_{j+1}=H_j+g-h>H_j$ for that extension. Extend each $\mu_{r,\beta,t}$ to infinite words in this way. For each fixed prefix length $m$ its marginals lie in a finite-dimensional compact probability simplex; successively extract subsequences for $m=1,2,\ldots$ and then take the diagonal subsequence. If $\nu_m$ denotes a limiting $m$-prefix law, the exact consistency of the extended laws and finiteness of the sums imply
\begin{align*}
 \sum_{a:wa\in\Om_{m+1}}\nu_{m+1}(wa)
 &=\lim_{\ell\to\infty}\sum_a\mu_{r_\ell,\beta,t}(wa\text{ as prefix})\\
 &=\lim_{\ell\to\infty}\mu_{r_\ell,\beta,t}(w\text{ as prefix})=\nu_m(w).
\end{align*}
The probability extension theorem on a countable product of finite spaces (see \citep{kallenberg}) therefore yields a law with these prefix marginals. The complement of the infinite-survivor set is the countable union of prefix-violation events, each of limiting probability zero. The resulting law is supported on infinite survivors. The construction yields subsequential prefix limits on the anchored survivor space. The anchoring is essential: $(1,2,1,1,\ldots)$ satisfies every prefix constraint, but deleting its first entry gives a word beginning with $2$ and $2^2>3$. Thus the survivor set itself is not shift-invariant. More strongly, let $\nu$ be a probability on the ambient one-sided sequence space, supported on infinite survivors and invariant under the left shift $\mathsf S$. The first prefix constraint forces $a_1=1$ because $2^{a_1}\le3$ and $a_1\ge1$. Consequently
\begin{align*}
 \nu(a_1=1)&=1,\\
 \nu(a_j=1)&=\nu(\mathsf S^{-(j-1)}\{a_1=1\})=1,\\
 \nu(\exists j:a_j\ne1)&\le\sum_{j\ge1}\nu(a_j\ne1)=0,\\
 \nu&=\delta_{(1,1,\ldots)}.
\end{align*}
Conversely the history consisting entirely of ones is fixed under the shift and is a survivor. So, if we require both support on the anchored infinite-survivor set and invariance with respect to the shift, the only probability law is the all-one law.

\subsection{Composition entropy}
For $k\ge1$ define
\begin{equation}
 s(k)=k\log k-(k-1)\log(k-1),\quad s(1)=0.
\end{equation}
At fixed $K$, the unrestricted number of length-$r$ positive compositions is $\binom{K-1}{r-1}$. Every composition with $Kh\le rg$ has a cyclic rotation with nonnegative prefix growth: start at a minimum of $H_i$ for $0\le i<r$. On wrapping around, the total growth is nonnegative. Each rotated word has at most $r$ preimages among its rotations.
This is a cyclic minimum argument related to the cycle lemma of Dvoretzky and Motzkin \citep{cyclelemma} and to Raney's cyclic combinatorial lemma \citep{raney}. To verify it, extend $H_{i+r}=H_i+H_r$ and choose a minimum $e\in\{0,\ldots,r-1\}$. For $0\le j\le r$,
\[
H_{e+j}-H_e=\begin{cases}H_{e+j}-H_e,&e+j<r,\\ H_{e+j-r}-H_e+H_r,&e+j\ge r,\end{cases}\quad\ge0.
\]
Fix the least minimum if there is a tie. The mapping from all compositions to survivor rotations has fibers of size at most $r$, since a word has at most $r$ rotations. The unrestricted count is the number of ways of choosing $r-1$ separators among $K-1$ possible internal gaps of a string of $K$ units.
Thus
\begin{equation}\label{eq:comp}
 r^{-1}\binom{K-1}{r-1}\le |\Om_{r,K}|\le\binom{K-1}{r-1},
\end{equation}
where $\Om_{r,K}=\{w\in\Om_r:K_r=K\}$. Stirling's estimate yields $r^{-1}\log|\Om_{r,K}|=s(K/r)+o(1)$ uniformly in the admissible window; the polynomial factor and endpoints do not change the rate.
Use $\binom{K-1}{r-1}=(r/K)\binom{K}{r}$ and $\log n!=n\log n-n+O(\log(n+1))$ for $n\ge0$, with $0\log0=0$. Then
\begin{align*}
 \log\binom{K}{r}&=K\log K-r\log r-(K-r)\log(K-r)+O(\log(r+1))\\
 &=r[k\log k-(k-1)\log(k-1)]+O(\log(r+1)).
\end{align*}
The constants are uniform for $r\le K\le\kappa r$. The factor $r/K\in[1/\kappa,1]$ and the rotation loss $\log r$ change the logarithm by $O(\log(r+1))$. This gives the entropy rate also at $K=r$. For the relation between entropy rates and exponential counting see \citep{ellis}.
Define
\begin{equation}\label{eq:F}
F(\beta)=\max_{1\le k\le\kappa}\{s(k)-\beta hk\}.
\end{equation}
In particular the pressure at $t=0$ is unconditionally $F(\beta)$. Indeed,
\[Z_r(\beta,0)=\sum_K |\Om_{r,K}|e^{-\beta hK}.\]
Writing $f_\beta(k)=s(k)-\beta hk$ and choosing a nonnegative uniform error bound $e_r=O(\log(r+1))$,
\[
 \max_K e^{r f_\beta(K/r)-e_r}\le Z_r(\beta,0)\le\lfloor\kappa r\rfloor \max_K e^{r f_\beta(K/r)+e_r}.
\]
The grids $\{K/r:r\le K\le\lfloor\kappa r\rfloor\}$ approximate $[1,\kappa]$, and $f_\beta$ is continuous. Dividing logarithms by $r$ and passing to the limit gives $F(\beta)$. This is a finite-sum version of the large-deviation Laplace principle; see \citep{touchette}.

\begin{figure}[!htb]
\centering\includegraphics[width=\textwidth]{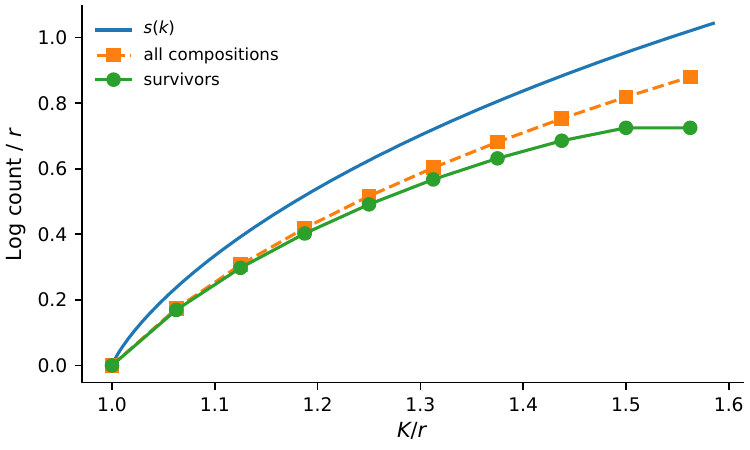}
\caption{Fixed-sum composition counts at $r=16$. The two discrete curves use the exact number of survivor words and the exact binomial composition count; the continuous curve is $s(k)$. The finite-size gap is consistent with the polynomial counting factors in \eqref{eq:comp}.}\label{fig:composition_entropy}
\end{figure}

The finite system size calculation for the composition entropy is illustrated in Fig.~\ref{fig:composition_entropy}.

\par\smallskip{\small\raggedright\noindent\textit{Lean 4 appendix.} Formal ingredients: survivor rotation and the variational optimizer for the fixed-composition rate. G74 \path{survivor_rotation_exists}; G75 \path{survivor_rotation_partition}; G76 \path{survivorFluid_maximizes}.\par}

\section{Fundamental thermodynamic relations}\label{sec:laws}
We now discuss the thermodynamics of the finite canonical ensemble that was defined in Section~\ref{sec:ensemble}. For the calculation the energy units are dimensionless and Boltzmann's constant is set to one. At fixed system size $r$, let $A(w)=\log D_w$, $E(w)=hK_w$, $\Theta=1/\beta>0$ and $f=t/\beta$. We use $\Theta$ for temperature to distinguish it from the accelerated map $T$. As per these definitions, the Hamiltonian is $\mathcal H_f=E-fA$ and the internal energy is its expectation $U=\E_\mu\mathcal H_f$. The entropy is $S(\nu)=-\sum_w\nu(w)\log\nu(w)$ and the canonical free energy is $\mathcal F=-\Theta\log Z_r(\beta,\beta f)$. More generally, for any probability distribution $\nu$ we define $\mathcal F[\nu]=\E_\nu\mathcal H_f-\Theta S(\nu)$, which for the Gibbs distribution gives $\mathcal F[\mu]=\mathcal F$ by \eqref{eq:gibbs}. Write $S_r(\Theta,f)=S(\mu_{r,1/\Theta,f/\Theta})$. Throughout the calculation, by mathematical pressure we mean $P_r=r^{-1}\log Z_r$, with $r$ playing the role of discrete volume.

\begin{proposition}[Zeroth-law variational statement]\label{prop:zeroth}
For finite additive systems on a product space, the entropy-maximizing joint law under a specified attainable interior total mean energy is a product of canonical distributions at a common inverse temperature (which may be zero or negative for bounded energies). If the energy constraint has a positive inverse-temperature multiplier, this is ordinary positive-temperature equilibrium. On an interior energy interval with nonconstant Hamiltonian, the maximum entropy at fixed mean energy has derivative $\beta$.
\end{proposition}
\begin{proof}
Use finite spaces $X_A,X_B$, energies $H_A,H_B$, and $H(x,y)=H_A(x)+H_B(y)$. For any real $\beta$,
\begin{align*}
Z(\beta)&=\sum_{x,y}e^{-\beta H_A(x)}e^{-\beta H_B(y)}=Z_A(\beta)Z_B(\beta),\\
 \mu_\beta(x,y)&=\frac{e^{-\beta H_A(x)}}{Z_A(\beta)}\frac{e^{-\beta H_B(y)}}{Z_B(\beta)}.
\end{align*}
For any $\nu$ with $\E_\nu H=U_\beta:=\E_{\mu_\beta}H$,
\begin{align*}
 \KL(\nu\Vert\mu_\beta)&=\sum_z\nu(z)\log\nu(z)+\beta\sum_z\nu(z)H(z)+\log Z\\
 &=-S(\nu)+\beta U_\beta+\log Z,\\
S(\mu_\beta)-S(\nu)&=\KL(\nu\Vert\mu_\beta)\ge0.
\end{align*}
Equality holds only at $\nu=\mu_\beta$ by strict convexity of $x\log x$ (\citep{kullback}). For $H$ nonconstant,
\begin{align*}
Z'&=-\sum_z H(z)e^{-\beta H(z)}=-ZU_\beta,\\
 \mu'_\beta(z)&=-(H(z)-U_\beta)\mu_\beta(z),\\
U'_\beta&=-\sum_z H(z)(H(z)-U_\beta)\mu_\beta(z)\\
 &=-\bigl(\E H^2-(\E H)^2\bigr)<0.
\end{align*}
Writing $H_-=\min H$, the ratio for a state above the minimum to any minimizing state is $e^{-\beta(H(z)-H_-)}\to0$ as $\beta\to+\infty$; the corresponding argument at $H_+=\max H$ holds as $\beta\to-\infty$. Thus $U_\beta$ maps $\mathbb R$ continuously and strictly decreasingly onto $(H_-,H_+)$. If $S_*(U_\beta)=S(\mu_\beta)$, then
\begin{align*}
S_*(U_\beta)&=\beta U_\beta+\log Z(\beta),\\
 \frac{\dd}{\dd\beta}S_*(U_\beta)&=U_\beta+\beta U'_\beta-U_\beta=\beta U'_\beta,\\
S_*'(U_\beta)&=\beta.
\end{align*}
At an interior maximum with $U_A+U_B=U_{\rm tot}$, differentiation gives $0=S_A'(U_A)-S_B'(U_{\rm tot}-U_A)=\beta_A-\beta_B$. The equality $\beta_A=\beta_B$ and $\beta_B=\beta_C$ implies $\beta_A=\beta_C$. At constant energy $U'_\beta=0$, so inversion to define temperature is unavailable.
\end{proof}
\par\smallskip{\small\raggedright\noindent\textit{Lean 4 appendix.} Analytical proof; the finite Gibbs variational ingredients are related to the scalar entropy inequality. G152 \path{scalar_gibbs}.\par}

The variational characterization concerns additive equilibrium systems. We have to be careful in using this idea for the composition of arithmetic blocks as the denominator field introduces a nonadditive contribution. For two nonempty blocks,
\begin{equation}\label{eq:interaction}
\mathcal H_f(uv)-\mathcal H_f(u)-\mathcal H_f(v)
=\mathcal I_f(u,v)=-f\log\frac{D_{uv}}{D_uD_v}.
\end{equation}
So the Hamiltonian of the composite has an interaction $\mathcal I_f$, and in addition we have a restriction on the support arising from the arithmetic compatibility of the two blocks.

\begin{proposition}[First law and response]\label{prop:firstlaw}
For differentiable distributions and fields on a fixed finite support, set $U_\nu=\E_\nu\mathcal H_f$. Then $\dd U_\nu=\delta Q+\delta W$ with $\delta Q=\sum_w\mathcal H_f(w)\dd\nu(w)$ and $\delta W=-\E_\nu A\,\dd f$ (work on the system). On the canonical family,
\begin{align}
 \dd U&=\Theta\dd S-\E A\,\dd f, & \dd\mathcal F&=-S\dd\Theta-\E A\,\dd f,\label{eq:firstlaw}\\
 \partial_f S|_\Theta&=\partial_\Theta\E A|_f,&
 \partial_\Theta U|_f&=\Var(\mathcal H_f)/\Theta^2,\\
 \partial_f\E A|_\Theta&=\Var(A)/\Theta,&
 \partial_\Theta\E A|_f&=\Cov(A,\mathcal H_f)/\Theta^2.
\end{align}
\end{proposition}
\begin{proof}
All sums are over the fixed finite space. Since $\sum_w\nu(w)=1$,
\begin{align*}
 \dd U_\nu&=\sum_w\mathcal H_f(w)\dd\nu(w)+\sum_w\nu(w)\dd\mathcal H_f(w)\\
 &=\sum_w\mathcal H_f(w)\dd\nu(w)-\E_\nu A\,\dd f.
\end{align*}
On the canonical family $\mu(w)>0$ and $\sum_w\dd\mu(w)=0$. Thus
\begin{align*}
 \dd S&=-\sum_w(1+\log\mu(w))\dd\mu(w)\\
 &=\sum_w(\beta\mathcal H_f(w)+\log Z)\dd\mu(w)\\
 &=\beta\sum_w\mathcal H_f(w)\dd\mu(w),\\
 \dd U&=\Theta\dd S-\E A\,\dd f,\\
 \dd\mathcal F&=\dd U-S\dd\Theta-\Theta\dd S=-S\dd\Theta-\E A\,\dd f.
\end{align*}
The finite partition is strictly positive and smooth for $\Theta>0$. Therefore
\[
 \partial_f S=-\partial_f\partial_\Theta\mathcal F
 =-\partial_\Theta\partial_f\mathcal F=\partial_\Theta\E A.
\]
At fixed $f$ and fixed $\Theta$, respectively, the derivatives are
\begin{align*}
 \partial_\Theta e^{-\mathcal H_f/\Theta}&=\Theta^{-2}\mathcal H_f e^{-\mathcal H_f/\Theta},\\
 \partial_f e^{-\mathcal H_f/\Theta}&=\Theta^{-1} A e^{-\mathcal H_f/\Theta}.
\end{align*}
Hence quotient differentiation yields
\begin{align*}
 \partial_\Theta\mu(w)&=\Theta^{-2}(\mathcal H_f(w)-U)\mu(w),\\
 \partial_f\mu(w)&=\Theta^{-1}(A(w)-\E A)\mu(w),\\
 \partial_\Theta U&=\sum_w\mathcal H_f(w)\partial_\Theta\mu(w)\\
 &=\Theta^{-2}(\E\mathcal H_f^2-U^2)\ge0,\\
 \partial_f\E A&=\Theta^{-1}(\E A^2-(\E A)^2)\ge0,\\
 \partial_\Theta\E A&=\Theta^{-2}(\E[A\mathcal H_f]-\E A\,U).
\end{align*}
\end{proof}
\par\smallskip{\small\raggedright\noindent\textit{Lean 4 appendix.} Formal components: finite energy balance, field work, and Gibbs differentiation; the canonical differential and Maxwell relation are derived above. G145 \path{energy_balance}; G145 \path{field_work}; G105 \path{fluctuation_response}; G105 \path{log_partition_response}; G106 \path{susceptibility}.\par}

For a further field $\gamma$ coupling to a specified observable $J$, replace the Hamiltonian by $E-fA+\gamma J$; the work differential adds $\E J\,\dd\gamma$. This field coupling assigns a precise thermodynamic role to the fixed-point switching observable of Section~\ref{sec:rg}.

\begin{proposition}[Second law on the ensemble and its projections]\label{prop:secondlaw}
At fixed $\Theta,f$ the free-energy functional satisfies
\begin{equation}\label{eq:freeKL}
\mathcal F[\nu]-\mathcal F[\mu]=\Theta\KL(\nu\Vert\mu)\ge0.
\end{equation}
For any Markov kernel $M$ preserving $\mu$, this excess cannot increase under $\nu\mapsto\nu M$. In particular, at fixed Hamiltonian with $Q=U_{\nu M}-U_\nu$, $S(\nu M)-S(\nu)-Q/\Theta\ge0$. For a deterministic coarse projection $\pi$, the excess splits into resolved and hidden terms by the relative entropy chain rule.
\end{proposition}
\begin{proof}
The logarithm of the Gibbs law is $-\beta\mathcal H_f-\log Z$. Substitution gives
\begin{align*}
 \Theta\KL(\nu\Vert\mu)&=-\Theta S(\nu)+\E_\nu\mathcal H_f+\Theta\log Z\\
 &=\mathcal F[\nu]-\mathcal F[\mu].
\end{align*}
Here $\mathcal F[\mu]=-\Theta\log Z$. Nonnegativity follows from $z\log z-z+1\ge0$ for $z\ge0$, by summing $\mu(w)[z_w\log z_w-z_w+1]$ with $z_w=\nu(w)/\mu(w)$.
For the Markov statement write $a_{xy}=\nu(x)M(x,y)$, $b_{xy}=\mu(x)M(x,y)$. For each $y$ with positive $B_y=\sum_x b_{xy}$, convexity of $z\log z$ gives the log-sum inequality
\begin{align*}
 \sum_x a_{xy}\log(a_{xy}/b_{xy})
 &=B_y\sum_{x:b_{xy}>0}\frac{b_{xy}}{B_y}
 \frac{a_{xy}}{b_{xy}}\log\frac{a_{xy}}{b_{xy}}\\
 &\ge A_y\log(A_y/B_y),\qquad A_y=\sum_x a_{xy}.
\end{align*}
Zero entries contribute zero. Summing over $y$ and using $\mu M=\mu$ and $\sum_y M(x,y)=1$ gives
\begin{align*}
 \KL(\nu M\Vert\mu)&\le\sum_{x,y}a_{xy}\log(a_{xy}/b_{xy})\\
 &=\sum_x\nu(x)\log(\nu(x)/\mu(x))=\KL(\nu\Vert\mu),\\
 0&\ge\mathcal F[\nu M]-\mathcal F[\nu]=Q-\Theta(S(\nu M)-S(\nu)).
\end{align*}
For a coarse fiber $R$, $\nu(w)=\nu_R(R)\nu(w\mid R)$ and similarly for $\mu$. Therefore
\begin{align*}
 \KL(\nu\Vert\mu)&=\sum_R\sum_{w\in R}\nu(w)\left[\log\frac{\nu_R(R)}{\mu_R(R)}+\log\frac{\nu(w\mid R)}{\mu(w\mid R)}\right]\\
 &=\KL(\nu_R\Vert\mu_R)+\sum_{R:\nu_R(R)>0}\nu_R(R)\KL(\nu(\cdot\mid R)\Vert\mu(\cdot\mid R)).
\end{align*}
The conditional terms are nonnegative by the same scalar inequality. This is the relative-entropy chain rule (\citep{cover}); it compares projections of the same two laws, not unrelated horizons.
\end{proof}
\par\smallskip{\small\raggedright\noindent\textit{Lean 4 appendix.} Formal components: relative entropy nonnegativity and the free-energy identity for strictly positive finite laws. The proof above includes zero weights, Markov contraction and the conditional decomposition. G152 \path{relativeEntropy_nonneg}; G152 \path{free_energy_excess}.\par}

The relaxation described by Proposition~\ref{prop:secondlaw} is towards the reference Gibbs distribution. Here $Q$ is the change in the ensemble energy for a fixed Hamiltonian. For $\nu=\mu$ the free energy ceases to contract, even for a kernel that has nonzero stationary probability currents. We return to this issue when we calculate the housekeeping entropy along the paths in Section~\ref{sec:work}.

\begin{theorem}[Uniform zero-temperature entropy]\label{thm:thirdlaw}
For each finite $r$, fixed $f\le0$ and $\Theta\downarrow0$, the canonical law converges to the unique all-one word. Moreover
\begin{equation}
 \lim_{\Theta\downarrow0}\sup_{r\ge1,\ f\le0} S(\mu_{r,1/\Theta,f/\Theta})/r=0.
\end{equation}
\end{theorem}
\begin{proof}
Let $H_0=\min_w\mathcal H_f(w)$, $G_0=\{w:\mathcal H_f(w)=H_0\}$, and $g_0=|G_0|$. Factoring $e^{-\beta H_0}$ gives
\[
 \mu_\beta(w)=\frac{e^{-\beta(\mathcal H_f(w)-H_0)}}{g_0+\sum_{v\notin G_0}e^{-\beta(\mathcal H_f(v)-H_0)}}
 \longrightarrow \frac{\mathbf1_{G_0}(w)}{g_0}.
\]
By continuity of $-x\log x$ on $[0,1]$, $S(\mu_\beta)\to\log g_0$. For $f\le0$,
\[
 \mathcal H_f(w)-rh=h(K-r)+|f|\log D_w\ge0.
\]
For the all-one word, $K=r$ and $C=3^r-2^r$, so $D=1$. Equality requires $K=r$, hence every letter is one and $g_0=1$.
For uniformity, set $k=\E K/r\in[1,\kappa]$. If $k=1$, $\mu$ is concentrated on the all-one word. If $k>1$, extend $\mu$ by zero outside $\Om_r$ and use the product geometric law $\pi_k^{\otimes r}$ on positive words. Its negative log likelihood is
\begin{align*}
 -\log\pi_k^{\otimes r}(w)&=r\log k+(K-r)\log(k/(k-1)),\\
 \KL(\mu\Vert\pi_k^{\otimes r})&=-S+r\log k+r(k-1)\log(k/(k-1))\\
 &=-S+rs(k)\ge0.
\end{align*}
Compare the Gibbs free energy to the ground-state point mass:
\begin{align*}
 \E\mathcal H_f-\Theta S&\le rh,\\
 rh(k-1)&\le \E\mathcal H_f-rh\le \Theta S\le\Theta rs(\kappa),\\
 0&\le k-1\le \Theta s(\kappa)/h.
\end{align*}
Since $s'(k)=\log(k/(k-1))>0$ and $s$ is continuous at $1$,
\[
 0\le\sup_{r\ge1,\, f\le0}\frac{S_r(\Theta,f)}{r}
 \le s\bigl(\min\{\kappa,1+\Theta s(\kappa)/h\}\bigr)\longrightarrow0.
\]
The bound is uniform in both volume and nonpositive field.
\end{proof}
\par\smallskip{\small\raggedright\noindent\textit{Lean 4 appendix.} Formal components: ground-state energy bounds and energy-density estimate. The uniform entropy limit is obtained by the geometric entropy bound above. G145 \path{ground_bound}; G145 \path{ground_unique_energy}; G154 \path{ground_energy_density}.\par}

\begin{figure}[!htb]
\centering\includegraphics[width=\textwidth]{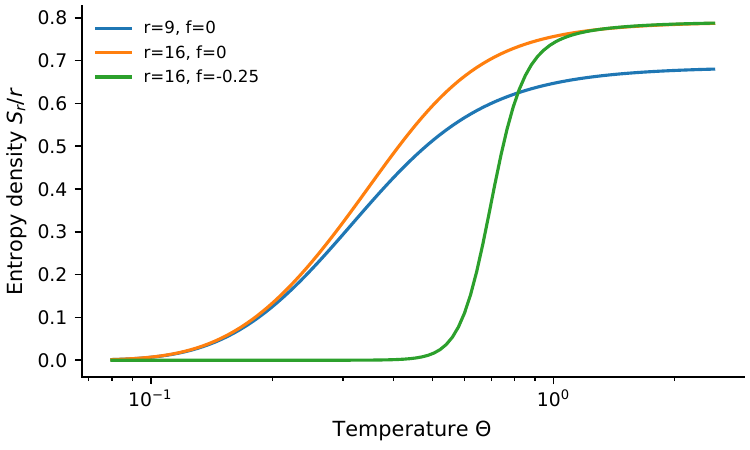}
\caption{Finite-volume entropy density $S_r/r$ versus temperature $\Theta$ at fixed fields $f=0$ and $f=-1/4$. Every survivor word is included at the stated horizons. Entropies are evaluated as $(\log Z_r+\beta U)/r$; the curves illustrate the uniform zero-temperature limit.}\label{fig:third_law}
\end{figure}

Fig.~\ref{fig:third_law} shows the calculation for the entropy density of the finite ensembles in the nonpositive-field regime for which the limit has been proved.

\section{Pressure and arithmetic deletion}\label{sec:pressure}
The calculations thus far have been for the finite ensemble. To calculate the pressure we need estimates for the number of words with particular denominator values as we increase the system size. In fact, when $t$ is negative, words with small denominators can have a large contribution to the partition function. These are the words for which $G_w$ and $C_w$ have a large common factor. The counting problem for these words is the subject of this section.

\subsection{Arithmetic gap}
\begin{lemma}[Uniform subextensive loss]\label{lem:gap}
For integers $r\ge1$ and $r\le K\le\kappa r$,
\begin{equation}
L_{r,K}=rg-\log(3^r-2^K)=O(\log(r+1))
\end{equation}
uniformly in $K$.
\end{lemma}
\begin{proof}
We use the following consequence of Matveev's logarithmic-form theorem \citep{matveev}: for the fixed positive algebraic numbers $2,3$, there are constants $c_0,C_0>0$ such that, whenever integers $u,v$ satisfy $u\log3-v\log2\ne0$,
\[
 |u\log3-v\log2|\ge c_0\max(2,|u|,|v|)^{-C_0}.
\]
Here $3^r\ne2^K$ for $r,K\ge1$, by unique prime factorization. Thus $\Lambda=rg-Kh>0$ in the specified window. Since $K\le\kappa r$, there is $c_1>0$ independent of $K,r$ such that $\Lambda\ge c_1(r+1)^{-C_0}$. Now $e^x\ge1+x$ implies $1-e^{-x}\ge x/(1+x)$ for $x>0$. The function $x/(1+x)$ is increasing, so
\begin{align*}
 1-e^{-\Lambda}&\ge\frac{\Lambda}{1+\Lambda}\ge\frac{c_1(r+1)^{-C_0}}{1+c_1(r+1)^{-C_0}}\\
 &\ge \frac{c_1}{1+c_1}(r+1)^{-C_0},\\
 3^r-2^K&=3^r(1-e^{-\Lambda}),\\
 0\le L_{r,K}&=-\log(1-e^{-\Lambda})\le C_0\log(r+1)+\log((1+c_1)/c_1).
\end{align*}
This is uniform in the required window.
\end{proof}
\par\smallskip{\small\raggedright\noindent\textit{Lean 4 appendix.} Formal counterpart for the gap estimate conditional on a logarithmic lower bound: the hypothesis is supplied analytically by Matveev in the proof above. G67 \path{gapLoss_subextensive}; G80 \path{gap_budget_of_log_bound}.\par}

An alternative general source for bounds on linear forms in logarithms is Baker and W\"ustholz \citep{bakerwustholz}.
Let $\tau(G)$ denote the number of positive divisors of $G$. We also use $\log\tau(G)=o(r)$ uniformly for integers $1\le G\le3^r$. For every $\epsilon>0$, $\tau(G)\le C_\epsilon G^\epsilon$: from $G=\prod p^{e_p}$, for large primes $e+1\le 2^e\le p^{\epsilon e}$, and for each of the finitely many small primes the supremum of $(e+1)/p^{\epsilon e}$ is finite. Let $\epsilon$ tend to zero after the limit.
Explicitly, for fixed $\epsilon>0$, define $C_\epsilon=\prod_{p<2^{1/\epsilon}}\sup_{e\ge0}(e+1)p^{-\epsilon e}$. Then
\[
 \tau(G)=\prod_{p^e\parallel G}(e+1)\le C_\epsilon G^\epsilon,
 \quad 0\le\frac{\log\tau(G)}r\le\frac{\log C_\epsilon}r+\epsilon g.
\]
Taking the upper limit uniformly and then the infimum over $\epsilon>0$ gives zero.

\subsection{Uniform divisor-sector counting by centered cyclic deletion}
For the counting calculation it is convenient to relax the survivor condition. Consider \emph{all} positive compositions of $K$ into $r\ge1$ parts, at fixed admissible $k=K/r\le\kappa$, with $G=3^r-2^K>0$. Let $N^{=}_{r,K}(D)$ be the number of these words for which the reduced denominator is exactly $D$. It is an upper bound for the corresponding count of survivors. We will obtain a finite bound before going to the limit. A detail of the construction is that we retain the valuation at the crossing as a separate label. This helps account for the case where a large valuation by itself takes us across the deletion threshold.

\subsubsection*{Prior numerator-residue bounds}
We first discuss the relation of our counting procedure to the earlier work of Lagarias \citep[Section 4.1, Theorems 4.1--4.2]{lagarias90}. To compare the two calculations let $n$ be the length of the binary vector and $l$ the number of ones in his notation. Given a word of length $r$ and total valuation $K$, our corresponding binary vector is $v\in\{0,1\}^K$ with
\[
 v_j=\mathbf1_{\{K_0,K_1,\ldots,K_{r-1}\}}(j),\quad 0\le j<K,\qquad \sum_jv_j=r.
\]
So the positive-composition words and the length-$K$ binary vectors with $v_0=1$ and $r$ ones are in one-to-one correspondence. In the notation of Lagarias, the numerator expressed in terms of our binary vector $v$ is
\begin{align*}
N(v)&=\sum_{j=0}^{K-1}v_j2^j3^{\sum_{i=j+1}^{K-1}v_i}\\
 &=\sum_{q=0}^{r-1}2^{K_q}3^{r-1-q}=C_w.
\end{align*}
Theorem 4.1 in that paper bounds the maximum multiplicity $F(n,M)$ of a numerator residue modulo $M$ over all binary vectors of length $n$. Put $\varphi=h/g$ and $M=2^{\alpha n}$. For $1<M\le 3^n$ and $\gcd(M,3)=1$, its bound is
\[
F(n,M)\le 2n\,2^{(1-\varphi\alpha)n}=2n\,e^{nh-\varphi\log M}.
\]
Lagarias's proof fixes a complementary word and the number of ones in a deleted block. A numerator smaller than $M$ is recovered from its residue because the multiplying power of three is a unit; fixed-weight numerator injectivity then recovers the block. His Theorem 4.2 instead uses a sliding window and a separate estimate of exceptional vectors, obtaining $F(n,M)=O(n^4 2^n/M)$ for $M=2^{\alpha n}$, $\gcd(M,6)=1$ and $0<\alpha\le\alpha_c$, where
\[
H_2(x)=-x\log_2 x-(1-x)\log_2(1-x),\qquad
 \alpha_c=\frac{1-H_2(\varphi)}{2-H_2(\varphi)}\simeq0.04766.
\] Thus both the reconstruction idea and the combination of arithmetic reconstruction with entropy counting have clear prior precedents.

For our cancellation modulus $d=G/D>1$, $d<3^r\le3^K$ and $d\mid C_w$. Consequently Lagarias's first bound implies directly
\[
N^{=}_{r,K}(D)\le F(K,d)\le2K\exp\{Kh-(h/g)\log d\}.
\]
What we want to retain in the refinement is the information about composition, i.e., $K/r=k$. We cut the word cyclically at a centered maximum and account for the entropy cost of deleting a block. The rate that we obtain is
\[
 rs(k)-\frac{s(k)}g\log d
 =rs(k)\left(1-\frac{\log d}{rg}\right).
\]
For $\log d=rg-o(r)$ this rate is $o(r)$, whereas the displayed general binary bound has rate $Kh-rh+o(r)$. The comparison with Theorem 4.1 isolates the fixed-composition refinement of the classical deletion method and its role in the Gibbs pressure. Lagarias \citep[Section 4.2]{lagarias90} also combines numerator-residue bounds with divisor counts and a Diophantine gap estimate to bound average rational-cycle counts. We use related arithmetic inputs for a different weighted partition sum.
\begin{lemma}[Cyclic denominator invariance]\label{lem:cyclicD}
At fixed $r,K$ in the admissible window $r\le K\le\kappa r$, cyclic rotation of a valuation word preserves $\gcd(G,C_w)$ and $D_w$.
\end{lemma}
\begin{proof}
The rational-cycle denominator is invariant under cyclic shifts in the classical setting of \citep{lagarias90}; here is the finite-word calculation. Put $G=A_uA_v-B_uB_v>0$. Then
\begin{align*}
A_uC_{uv}-B_uC_{vu}&=A_u(A_vC_u+B_uC_v)-B_u(A_uC_v+B_vC_u)\\
 &=(A_uA_v-B_uB_v)C_u=GC_u.
\end{align*}
For each divisor $d\mid G$, $\gcd(d,A_u)=\gcd(d,B_u)=1$. Thus
\[
 d\mid C_{uv}\ \Longleftrightarrow\ d\mid A_uC_{uv}\ \Longleftrightarrow\ d\mid B_uC_{vu}\ \Longleftrightarrow\ d\mid C_{vu}.
\]
Taking the greatest common divisor over these identical divisor sets gives $\gcd(G,C_{uv})=\gcd(G,C_{vu})$ and hence $D_{uv}=D_{vu}$. Any cyclic shift is such a cut; no survivor condition for the shifted word is needed.
\end{proof}
\par\smallskip{\small\raggedright\noindent\textit{Lean 4 appendix.} Formal counterpart: concrete denominator rotation; its proof uses the cancellation invariance. G44 \path{actual_denominator_rotation}.\par}

\begin{theorem}[Finite divisor-sector envelope]\label{thm:sector}
For integers $r\ge1$, $r\le K\le\kappa r$ and positive $D\mid G$, set $d=G/D$, $c=s(k)/g$. Then
\begin{equation}\label{eq:finiteenv}
N^{=}_{r,K}(D)\le r^2 K(r+1)^c\exp\{rs(k)-c\log d\}.
\end{equation}
In particular, there is a deterministic $b_r=O(\log(r+1))$, uniform in $K,D$, such that
\begin{equation}\label{eq:env}
N^{=}_{r,K}(D)\le \exp\{b_r+(s(k)/g)\log D\}.
\end{equation}
\end{theorem}
\begin{proof}
If $k=1$, $K=r$ forces all letters to be one. Then $s(1)=c=0$ and the right hand side of \eqref{eq:finiteenv} equals $r^2K\ge1$, proving the bound whether or not the bucket is occupied. Suppose $k>1$. Define a probability law on individual valuations,
\[
 \pi_k(a)=k^{-1}(1-k^{-1})^{a-1},\qquad a\ge1,
\]
and its cost $\omega(a)=-\log\pi_k(a)$, with $\vartheta=\log(k/(k-1))$. For any block $u$ of length $m$ and sum $J$,
\begin{equation}\label{eq:cost}
 \omega(u)=ms(k)+\vartheta(J-km).
\end{equation}
The product law is used for a counting bound, not as an assumption of independence of the actual Gibbs ensemble.
In detail, the geometric series gives $\sum_{a\ge1}\pi_k(a)=k^{-1}/(1-(1-k^{-1}))=1$, and
\begin{align*}
 \omega(u)&=\sum_{i=1}^m[\log k+(a_i-1)\vartheta]\\
 &=m\log k+(J-m)\vartheta\\
 &=m[\log k+(k-1)\vartheta]+\vartheta(J-km)\\
 &=ms(k)+\vartheta(J-km).
\end{align*}
Every length-$r$, sum-$K$ word has cost $rs(k)$, so their number is at most $e^{rs(k)}$. Also $0\le c\le1$: $s(k)=k H(1/k)\le kh\le g$, where $H(x)=-x\log x-(1-x)\log(1-x)$ is binary entropy in natural units. As $1<k\le\kappa<2$,
\[
 s(k)=k\vartheta+\log(k-1)\le k\vartheta,
 \qquad c h=\frac{h}{g}s(k)\le\frac{kh}{g}\vartheta\le\vartheta.
\]
If $d\le r+1$, the trivial product-law count already implies \eqref{eq:finiteenv}.
Indeed $d^{-c}(r+1)^c\ge1$ and $r^2K\ge1$, while
\[
 1\ge\sum_{w:\, |w|=r,\ K_w=K}\pi_k^{\otimes r}(w)
 =\#\{w:|w|=r,K_w=K\}e^{-rs(k)}.
\]

For $d>r+1$, choose an index $e$ at a maximum of the centered walk $K_i-ki$, $0\le i<r$, in the original word. Extend the walk periodically, using $K_r-kr=0$. For each $m=0,\ldots,r$, let $u_m$ be the cyclic block of $m$ letters immediately preceding $e$ (ending at $e$), and let $J_m$ be its sum. Maximality gives $J_m-km\ge0$ for every $m$.
With $S_i=K_i-ki$ extended $r$-periodically, the exact identities are
\[
J_m-km=S_e-S_{e-m}\ge0,\quad K_i(u_m)-ki=S_{e-m+i}-S_{e-m}\le S_e-S_{e-m}.
\]

Define the arithmetic size budget
\begin{equation}\label{eq:deletebudget}
 \mathcal L_m=mg+h(J_m-km).
\end{equation}
Extending backwards adds $a$ to $J_m$ and one to $m$, so
\begin{align*}
 \mathcal L_{m+1}-\mathcal L_m&=g+h(a-k)=g-kh+ah\ge ah>0,\\
 \mathcal L_0&=0,\qquad \mathcal L_r=rg+h(K-kr)=rg.
\end{align*} For $m\ge1$, the affine numerator of $u_m$ satisfies
\begin{align}
C_{u_m}&=3^{m-1}\sum_{i=0}^{m-1}\exp(hK_i(u_m)-ig)\notag\\
 &\le (m/3)\exp\{mg+h(J_m-km)\}=(m/3)e^{\mathcal L_m}.\label{eq:deletedC}
\end{align}
Indeed $hK_i(u_m)-ig=h(K_i(u_m)-ki)+i(kh-g)\le h(J_m-km)$. The formula for the empty block is $C=0$. Equations~\eqref{eq:cost}--\eqref{eq:deletebudget} also imply $\omega(u_m)\ge c\mathcal L_m$, since $\vartheta\ge ch$ and $J_m-km\ge0$.
Explicitly,
\[
 \omega(u_m)-c\mathcal L_m=m(s(k)-cg)+(\vartheta-ch)(J_m-km)\ge0.
\]

Let $X=\log(d/(r+1))$, which lies strictly between $0$ and $rg$. Choose the unique $m<r$ for which $\mathcal L_m<X\le\mathcal L_{m+1}$. The next backward letter $a_\star$ satisfies $u_{m+1}=a_\star u_m$. Rotate the whole word to start at $u_m$, writing it as $u_m v a_\star$; the rotated word has the same cancellation divisor $d$ by Lemma~\ref{lem:cyclicD}. The retained data are: the rotation offset, the crossing letter $a_\star$, and the ordered remaining block $v$. The length of $v$ determines $m=r-1-|v|$ and the known letters determine $J_m=K-a_\star-K_v$. For $m>0$, \eqref{eq:deletedC} and $\mathcal L_m<X$ give
\[
 0<C_{u_m}\le (m/3)e^{\mathcal L_m}<(m/3)\frac{d}{r+1}<d.
\]
For $m=0$, $C_{u_m}=0<d$. The congruence
\[
 3^{r-m} C_{u_m}+2^{J_m}C_{v a_\star}\equiv0\pmod d
\]
has a unique residue for $C_{u_m}$ because $3$ is invertible modulo $d$. Thus it determines the actual numerator, and Lemma~\ref{lem:inject} recovers the missing word at its fixed length and sum.
If $C,C'$ both solve the congruence and lie in $[0,d)$, then $d\mid3^{r-m}(C-C')$, hence $d\mid C-C'$. Since $|C-C'|<d$, $C=C'$. This includes $m=0$ with $C=0$.
The rotation offset recovers the original word. No assumption is made that the rotated word is a survivor; this is why the centered-walk bound is necessary.

The crossing letter must be retained separately: the budget increment at the crossing may be large. The bound also covers $m=0$ (nothing deleted), $m=r-1$ (empty retained block), and periodic words with multiple maximizing rotations: choose the least maximizing index and retain the rotation offset. No bound on the size of a single valuation beyond $a_\star\le K$ is used. Since $u_{m+1}=a_\star u_m$ and $\mathcal L_{m+1}\ge X$,
\[
 \omega(a_\star u_m)\ge c\mathcal L_{m+1}\ge cX,\qquad
 \omega(v)=rs(k)-\omega(a_\star u_m)\le rs(k)-cX.
\] For each fixed length $j=0,\ldots,r-1$, the sum of geometric product probabilities over all words of that length is one (including the empty word at length zero). Hence there are at most $\exp(rs(k)-cX)$ candidates for $v$ of that length. If the budget is negative, there are no such candidates. There are at most $r$ offsets, $K$ crossing-letter choices and $r$ possible lengths. Injectivity now gives \eqref{eq:finiteenv}.
More explicitly, writing $V_j$ for the retained words of length $j$,
\begin{align*}
 1&\ge\sum_{v\in V_j}\pi_k^{\otimes j}(v)\ge |V_j|e^{-rs(k)+cX},\\
N^{=}_{r,K}(D)&\le rK\sum_{j=0}^{r-1}|V_j|\le r^2K e^{rs(k)-cX}\\
 &=r^2K(r+1)^c e^{rs(k)-c\log d}.
\end{align*}

Finally $\log d=rg-L_{r,K}-\log D$ and $rs(k)=crg$. The logarithm of the prefactor in \eqref{eq:finiteenv} is $O(\log(r+1))$, uniformly since $0\le c\le1$ and $K\le\kappa r$. The logarithmic gap lemma above bounds $cL_{r,K}$ by $O(\log(r+1))$.
In fact
\begin{align*}
 \log N^{=}_{r,K}(D)&\le 2\log r+\log K+c\log(r+1)+rs(k)-c\log d\\
 &=2\log r+\log K+c\log(r+1)+cL_{r,K}+c\log D\\
 &\le b_r+c\log D
\end{align*}
when the bucket is nonempty, where $b_r$ may be chosen as the sum of the uniform bounds on the first four terms. Empty buckets satisfy the inequality without taking their logarithm.
This proves \eqref{eq:env}.
\end{proof}
\par\smallskip{\small\raggedright\noindent\textit{Lean 4 appendix.} Formal counterpart: integrated divisor counting with polynomial prefactor $r(r+1)^2(K+1)^2$ and the same exponential rate. The centered proof above yields the displayed prefactor. G42 \path{integrated_per_divisor}; G43 \path{actual_per_divisor_polynomial}; G44 \path{actual_bucket_bound}; G87 \path{survivor_entropy_deletion_eq}.\par}

\begin{figure}[!htb]
\centering\includegraphics[width=\textwidth]{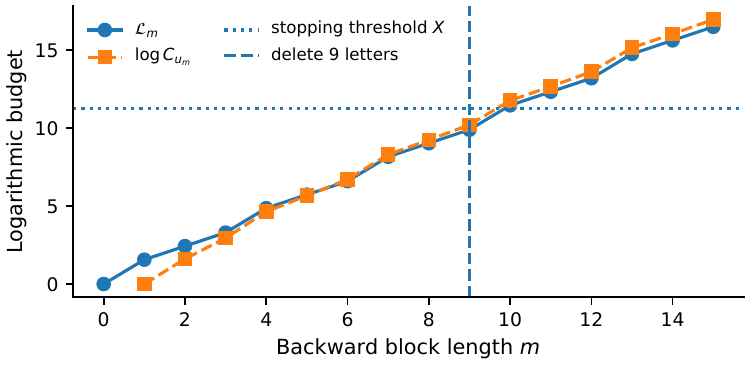}
\caption{Centered cyclic deletion for $w=(1,1,2)^5$, with $r=15$, $K=20$, $D=11$, and $d=1209121$. The arithmetic budget $\mathcal L_m$ crosses $X=\log(d/(r+1))$ after $m=9$. The deleted numerator has $C_{u_9}<d$; the crossing letter is retained. The empty numerator has no logarithm and is not plotted.}\label{fig:centered_deletion}
\end{figure}

To illustrate how the strict cutoff in the proof is used, consider the periodic word with large cancellation in Fig.~\ref{fig:centered_deletion}.

\begin{figure}[!htb]
\centering\includegraphics[width=\textwidth]{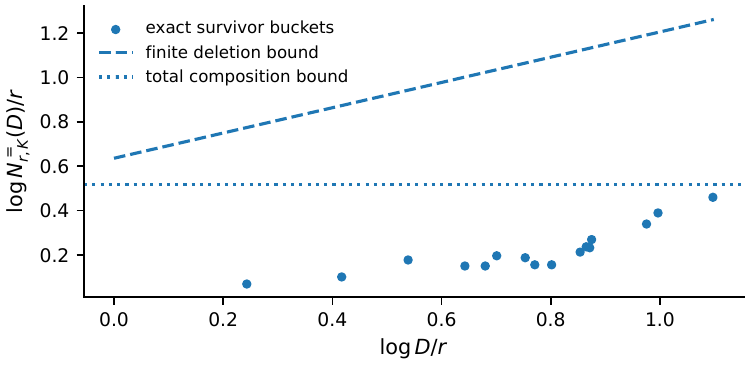}
\caption{Occupied survivor denominator buckets at $r=16$, $K=20$. Integer counts are compared with the complete finite bound in \eqref{eq:finiteenv}, including its polynomial prefactor, and the unrestricted composition count. The vertical coordinate is the log multiplicity divided by $r$; the upper bounds apply also to the corresponding survivor subset.}\label{fig:denominator_buckets}
\end{figure}

In Fig.~\ref{fig:denominator_buckets} we compare the actual multiplicities of the denominators with the finite bound from the counting result. Note that at the system size used for this calculation the polynomial prefactor makes the deletion bound weaker than the total-composition bound over the entire range in the figure. We use this figure to illustrate which sectors are occupied and the slack in the finite bound, rather than as evidence that the bound is numerically sharp.

\begin{remark} The finite estimate \eqref{eq:finiteenv} follows from elementary arithmetic and counting. Lemma~\ref{lem:gap} converts it to the uniform denominator-sector estimate \eqref{eq:env}.\end{remark}

\subsection{Comparison with an elementary denominator bound}
\begin{proposition}[Elementary numerator count]\label{prop:elementarysector}
In the fixed-composition window $r\le K\le\kappa r$, for $D\mid G=3^r-2^K$,
\begin{equation}\label{eq:elementarysector}
 N^{=}_{r,K}(D)\le \min\left\{\binom{K-1}{r-1},\frac{r^2}{3}D e^{L_{r,K}}\right\}.
\end{equation}
\end{proposition}
\begin{proof}
For a survivor $w$ of length $r$ and sum $K$, its numerator satisfies
\begin{align*}
 C_w&=\sum_{i=0}^{r-1}3^{r-1-i}2^{K_i}
 =3^{r-1}\sum_{i=0}^{r-1} e^{-H_i}\\
 &\le r3^{r-1},\qquad d=G/D\mid C_w.
\end{align*}
Let $B$ denote the number of survivors with this $K,D$. Lemma~\ref{lem:inject} gives
\begin{align*}
 B&\le \#\{c\in\N:c\le r3^{r-1},\ d\mid c\}\\
 &=\left\lfloor\frac{r3^{r-1}}{d}\right\rfloor
 \le \frac r3 D\frac{3^r}{G}.
\end{align*}
The cyclic minimum argument of \eqref{eq:comp} sends every unrestricted word to a survivor rotation with the same denominator by Lemma~\ref{lem:cyclicD}. Each image has at most $r$ preimages. Thus
\begin{align*}
 N^{=}_{r,K}(D)&\le rB\le \frac{r^2}{3}D\frac{3^r}{G}
 =\frac{r^2}{3}De^{L_{r,K}}.
\end{align*}
Combining this inequality with the unrestricted composition count proves \eqref{eq:elementarysector}.
\end{proof}
\par\smallskip{\small\raggedright\noindent\textit{Lean 4 appendix.} Formal ingredients: fixed-total numerator injection, denominator invariance and survivor rotation. G07 \path{translation_injective_fixed_total}; G44 \path{actual_denominator_rotation}; G74 \path{survivor_rotation_exists}. G155 \path{numerator_bound}, \path{survivor_numerator_bound}, \path{survivor_bucket_count}, \path{elementary_excess}. The unrestricted rotation multiplicity and final comparison are assembled analytically.\par}

At $a=r^{-1}\log D$, Lemma~\ref{lem:gap} and the composition estimate give two uniform upper rate envelopes for occupied sectors:
\begin{align*}
 \frac1r\log N^{=}_{r,K}(D)&\le \min\{s(k),a\}+O(\log(r+1)/r),\\
 \frac1r\log N^{=}_{r,K}(D)&\le \frac{s(k)}g a+O(\log(r+1)/r).
\end{align*}
The second is \eqref{eq:env}. For $1<k\le\kappa<2$, the binary-entropy bound is strict, since $1/k>1/2$:
\begin{align*}
 0<s(k)=kH(1/k)<kh\le g.
\end{align*}
If $0<a\le s(k)$, then $s(k)a/g<a$. If $s(k)\le a<g$, then $s(k)a/g<s(k)$. Hence
\begin{equation}\label{eq:strictcomparison}
 \frac{s(k)}g a<\min\{s(k),a\}\qquad (1<k\le\kappa,\ 0<a<g).
\end{equation}
At this point one could ask why we need the centered deletion calculation when the elementary count already tells us that the multiplicity of words with subexponential denominators is subexponential. The issue is with the intermediate values of the denominator density. It is the improvement over this entire region that enables us to write the optimization for the pressure as an affine maximization in $a$.

\begin{theorem}[Two-branch pressure]\label{thm:pressure}
For $\beta>0$ and $t<\beta$,
\begin{equation}\label{eq:pressure}
P(\beta,t)=\lim_{r\to\infty}P_r(\beta,t)=\max\{-\beta h,F(\beta)+tg\}.
\end{equation}
\end{theorem}
\begin{proof}
Write $s_k=s(k)$, $a=\log D/r$ and $k=K/r$. Since $1\le D\le G<3^r$, $0\le a\le g$. By \eqref{eq:env},
\begin{align*}
 \sum_{w\in\Om_{r,K}:D_w=D}e^{-\beta hK+t\log D}
 &\le e^{b_r+r\phi(k,a)},\\
 \phi(k,a)&=-\beta hk+(s_k/g+t)a\\
 &=(1-a/g)(-\beta hk)+(a/g)(s_k-\beta hk+tg)\\
 &\le \max\{-\beta h,F(\beta)+tg\}=M.
\end{align*}
There are at most $\lfloor\kappa r\rfloor$ admissible $K$, each with at most $\tau(G)$ divisors. With $u_r=\max_{1\le G\le3^r}\log\tau(G)=o(r)$,
\[
Z_r\le \lfloor\kappa r\rfloor e^{u_r+b_r+rM},\qquad
 \limsup P_r\le M.
\]
The all-one word satisfies
\[
C_{(1,\ldots,1)}=\sum_{i=0}^{r-1}3^{r-1-i}2^i=\frac{3^r-2^r}{3-2}=3^r-2^r,
\]
so $d=G$ and $D=1$, giving $Z_r\ge e^{-\beta hr}$. To obtain the other branch for $t\le0$, choose $K_r=\lfloor rk_*\rfloor$ (for large $r$ this is admissible). For each word in the sector, $t\log D\ge trg$. Consequently
\begin{align*}
Z_r&\ge |\Om_{r,K_r}|e^{-\beta hK_r+trg},\\
 \liminf P_r&\ge s(k_*)-\beta hk_*+tg=F(\beta)+tg.
\end{align*}
For $t>0$ take any fixed $k\in(1,\kappa]$ and $K_r=\lfloor rk\rfloor$, $k_r=K_r/r$. For $0<\epsilon<g$ write $B_r^\epsilon$ for the number in that sector with $a\le g-\epsilon$. By the counting bound,
\begin{align*}
B_r^\epsilon&\le\tau(G)e^{b_r+r s(k_r)(1-\epsilon/g)},\\
 \frac{B_r^\epsilon}{|\Om_{r,K_r}|}&\le\exp[-r s(k_r)\epsilon/g+o(r)]\longrightarrow0.
\end{align*}
Here $s(k)>0$ and \eqref{eq:comp} controls the denominator. The good part has cardinality $|\Om_{r,K_r}|(1-o(1))$ and weight per word at least $e^{-\beta hK_r+tr(g-\epsilon)}$. Therefore
\[
 \liminf P_r\ge s(k)-\beta hk+t(g-\epsilon).
\]
For $k\downarrow1$, $s'(k)\to+\infty$, so the maximum of $s(k)-\beta hk$ is attained at $k_*>1$. Taking $k=k_*$ and then $\epsilon\downarrow0$ proves the second lower bound. Combining both lower bounds with the upper bound gives $\lim P_r=M$.
\end{proof}
\par\smallskip{\small\raggedright\noindent\textit{Lean 4 appendix.} Formal counterpart: survivor pressure limit for $\beta>0$, $t<\beta$, with explicit logarithmic-gap input supplied by Lemma~\ref{lem:gap}; the positive-field theorem has an independent proof. G79 \path{survivor_pressure_limit}; G79 \path{survivor_positive_pressure_limit}; G80 \path{survivor_pressure_limit_of_log_bound}.\par}

\begin{remark} The preceding analytical upper and lower estimates also give the same pressure formula for every real $t$ at $\beta>0$.\end{remark}

From Theorem~\ref{thm:pressure} we now have the pressure in the thermodynamic limit. We will use its two branches and their derivatives to study the statistical properties of the histories. Recall from Section~\ref{subsec:projective} that the question of consistency of the prefix distributions and shift invariance is a separate one.

\subsection{Phase diagram}
Differentiation gives $s'(k)=\log(k/(k-1))$ and $s''(k)=-1/[k(k-1)]$. Thus the unique maximizer is
\begin{equation}\label{eq:kstar}
 k_*(\beta)=\min\{\kappa,(1-2^{-\beta})^{-1}\}.
\end{equation}
For $\beta\le\beta_s=h^{-1}\log[g/(g-h)]$, $F=s(\kappa)-\beta g$; for $\beta\ge\beta_s$, $F=-\log(2^\beta-1)$. The two pieces agree with matching first derivative at $\beta_s$.
The unconstrained stationary point solves
\[
 0=\log(k/(k-1))-\beta h\ \Longleftrightarrow\ k=\frac{1}{1-e^{-\beta h}}.
\]
Strict concavity and the right derivative at one give the constrained optimizer \eqref{eq:kstar}. At $k=k_0=(1-e^{-\beta h})^{-1}$,
\begin{align*}
 s(k_0)-\beta hk_0&=k_0\log(k_0/(k_0-1))+\log(k_0-1)-\beta hk_0\\
 &=\log(k_0-1)=-\log(e^{\beta h}-1).
\end{align*}
The boundary $k_0=\kappa$ occurs at $\beta_s=h^{-1}\log[\kappa/(\kappa-1)]$. The branch derivatives are $-h\kappa$ and $-he^{\beta h}/(e^{\beta h}-1)$, respectively, and agree there. In both regimes $F'(\beta)=-hk_*$.
The limiting field of coexistence is
\begin{equation}
 t_c(\beta)=\frac{-\beta h-F(\beta)}{g}<0.
\end{equation}
Since the right derivative of $s$ at one is infinite we have $F(\beta)>-\beta h$. The derivative of the pressure with respect to $t$ is $g$ in the fluid regime $t>t_c$, and is zero in the frozen regime $t<t_c$. So, in terms of the density of the logarithm of the denominator this is a first-order transition.

\begin{figure}[!htb]
\centering\includegraphics[width=\textwidth]{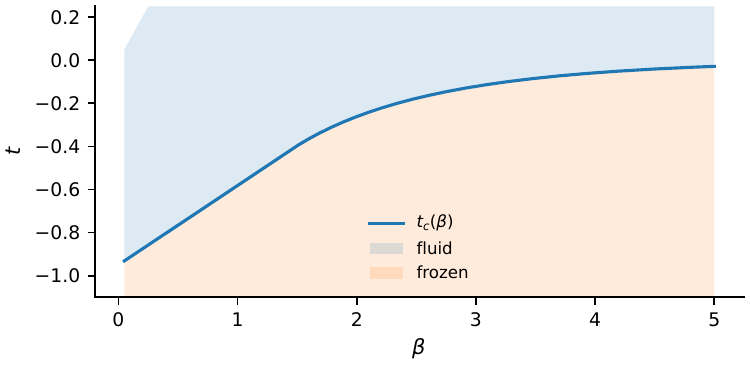}
\caption{Analytical coexistence line $t_c(\beta)$ from the pressure theorem. Shading is restricted to the displayed portion of the domain $t<\beta$. The fluid branch has denominator density $g$ and the frozen branch has density zero.}\label{fig:phase_diagram}
\end{figure}

Figure~\ref{fig:phase_diagram} shows the two equilibrium branches in the field plane.

\begin{figure}[!htb]
\centering\includegraphics[width=\textwidth]{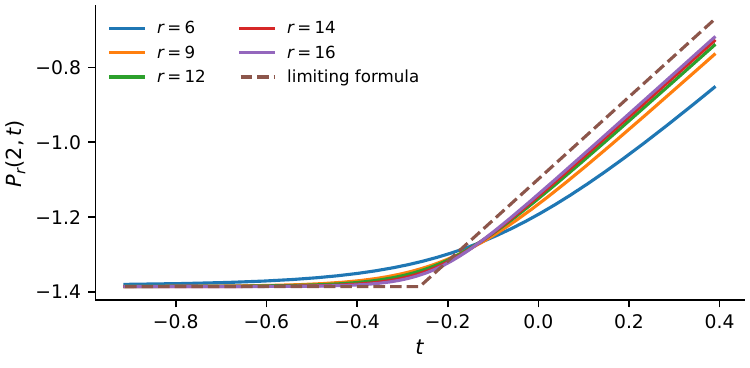}
\caption{Finite pressure $P_r(2,t)$ for $r=6,9,12,14,16$, obtained by complete enumeration of survivor words and exact integer gcds followed by floating-point log-sum-exp. The dashed curve is the analytical limiting pressure; the finite curves use the complete valuation-word ensembles.}\label{fig:pressure}
\end{figure}

We show the analytical pressure along with the finite system size calculations in Fig.~\ref{fig:pressure}. There are no parameters fitted to the finite system data.

\paragraph{Role of the sharp sector envelope.}
At the coexistence field $t_c<0$ the two endpoint rates agree. The elementary upper envelope in \eqref{eq:elementarysector} would instead give the maximization
\[
 \sup_{1\le k\le\kappa,\ 0\le a\le g}\{-\beta hk+\min(s(k),a)+t_ca\}.
\]
At $k=k_*(\beta)$ and $a=s(k_*)\in(0,g)$ this objective equals
\begin{align*}
 -\beta hk_*+s(k_*)+t_cs(k_*)&=F(\beta)+t_cs(k_*)\\
 &=P(\beta,t_c)+|t_c|(g-s(k_*))\\
 &>P(\beta,t_c).
\end{align*}
Note what is being compared here. The excess pertains to the \emph{upper bound} obtained by the elementary count and does not tell us that intermediate sectors are populated. With the centered estimate, the objective is affine in $a$, and the maximum on $[0,g]$ is at an endpoint. It is in this step that the improved arithmetic estimate enters the two-branch pressure calculation and subsequently the estimate for suppression of intermediate sectors.

\subsection{Pressure under exclusion of periodic histories}\label{subsec:primitivepressure}
We next want to understand the role of repeated words in the calculation of the pressure. We call a word primitive if it is not made up of $m\ge2$ copies of a shorter word. Define
\begin{align*}
 \Om_r^{\rm pr}&=\{w\in\Om_r:w\text{ is primitive}\},\\
 \Om_r^{\ne1}&=\Om_r\setminus\{(1,\ldots,1)\},\\
 P_r^\mathcal A(\beta,t)&=r^{-1}\log\sum_{w\in\mathcal A_r}e^{-\beta hK(w)+t\log D_w}.
\end{align*}
Here $\mathcal A$ denotes either of the restricted families and the logarithm of the empty sum is taken to be $-\infty$. This helps us ascertain to what extent the pressure is a property of the history space as opposed to being due to repeated words. In the rational-cycle problem, a repeated valuation word is a repeated code for a rational cycle (see \citep{lagarias90}).

\begin{theorem}[Restricted pressure and repeated histories]\label{thm:restrictedpressure}
Fix $\beta>0$ and $t\in\R$. Write $M=\max\{-\beta h,F(\beta)+tg\}$. Then, for either $\mathcal A=\Om^{\rm pr}$ or $\mathcal A=\Om^{\ne1}$,
\begin{equation}\label{eq:restrictedbounds}
 F(\beta)+tg\le\liminf_{r\to\infty} P_r^\mathcal A\le\limsup_{r\to\infty}P_r^\mathcal A\le M.
\end{equation}
In particular the restricted pressure exists and equals $P(\beta,t)$ for $t\ge t_c(\beta)$. For the family $\Om^{\ne1}$, every sequence of horizons $r=\ell m$ with $\ell,m\to\infty$ satisfies
\begin{equation}\label{eq:repeatlimit}
 P_{\ell m}^{\ne1}(\beta,t)\longrightarrow M.
\end{equation}
Thus $\limsup_{r\to\infty} P_r^{\ne1}(\beta,t)=M$ for all real $t$.
\end{theorem}
\begin{proof}
Fix $1<k\le\kappa$, let $K_r=\lfloor kr\rfloor$, $k_r=K_r/r$. For all sufficiently large $r$, $k_r>1$. An imprimitive length-$r$ word of sum $K_r$ has a root of length $r/m$ and sum $K_r/m$ for some integer $m\ge2$ dividing both $r$ and $K_r$. The unrestricted number of possible roots is at most
\begin{align*}
 \binom{K_r/m-1}{r/m-1}
 &\le e^{(r/m)s(k_r)}\le e^{rs(k_r)/2}.
\end{align*}
The first inequality follows by assigning each root its common geometric product probability $e^{-(r/m)s(k_r)}$ as in \eqref{eq:cost}. Summing over at most $r$ choices of $m$ gives
\begin{align*}
 |\Om_{r,K_r}\setminus\Om_r^{\rm pr}|&\le r e^{rs(k_r)/2},\\
 |\Om_{r,K_r}|&\ge e^{rs(k_r)-e_r},\qquad e_r=O(\log(r+1)),\\
 \frac{|\Om_{r,K_r}\setminus\Om_r^{\rm pr}|}{|\Om_{r,K_r}|}
 &\le r e^{-rs(k_r)/2+e_r}\longrightarrow0,
\end{align*}
since $s(k)>0$. Moreover the counting estimate \eqref{eq:env}, with the divisor bound, gives for $0<\epsilon<g$,
\begin{align*}
 \frac{\#\{w\in\Om_{r,K_r}:\log D_w\le r(g-\epsilon)\}}{|\Om_{r,K_r}|}
 &\le \exp\{b_r+u_r+e_r-rs(k_r)\epsilon/g\}\\
 &\longrightarrow0.
\end{align*}
Here $u_r=\max_{1\le G\le3^r}\log\tau(G)=o(r)$. Let $V_r$ be the primitive words in the sector with $\log D_w>r(g-\epsilon)$. By the union bound, $|V_r|/|\Om_{r,K_r}|\to1$. For $t\ge0$, the weight of every such word is at least $e^{-\beta hK_r+tr(g-\epsilon)}$; for $t<0$ it is at least $e^{-\beta hK_r+trg}$ because $D_w<3^r$. Writing $t_+=\max(t,0)$ yields in both cases
\begin{align*}
 P_r^{\rm pr}&\ge r^{-1}\log|V_r|-\beta hk_r+tg-t_+\epsilon,\\
 \liminf_r P_r^{\rm pr}&\ge s(k)-\beta hk+tg-t_+\epsilon.
\end{align*}
Take $k=k_*(\beta)>1$ and $\epsilon\downarrow0$. For $r\ge2$, a primitive word is nonconstant, so
\begin{align*}
 P_r^{\rm pr}\le P_r^{\ne1}\le P_r,
\end{align*}
and the full pressure theorem proves \eqref{eq:restrictedbounds}.

For $\ell\ge2$ let $v_\ell=(1,\ldots,1,2)$ with $\ell-1$ ones. This is primitive because there is exactly one letter two. All proper prefix sums are their lengths, and $2^{\ell+1}<3^\ell$ for $\ell\ge2$. Thus $v_\ell\in\Om_\ell$. Each repetition $w=v_\ell^m$ is a survivor, since a prefix of $j$ full blocks followed by a prefix of $i$ letters has growth $jH_\ell(v_\ell)+H_i(v_\ell)\ge0$. Also $K(w)=m(\ell+1)$. To compute the denominator, the affine map for $v_\ell$ has the form $T_v(x)=q_v+\lambda(x-q_v)$ with $\lambda=3^\ell/2^{\ell+1}>1$. Induction gives
\begin{align*}
 T_v^{m}(x)&=q_v+\lambda^{m}(x-q_v),\\
 T_v^m(x)=x&\Longleftrightarrow (\lambda^m-1)(x-q_v)=0\\
 &\Longleftrightarrow x=q_v.
\end{align*}
Therefore $D_{v_\ell^m}=D_{v_\ell}$. In fact $C_{v_\ell}=3^\ell-2^\ell$ and $G=3^\ell-2^{\ell+1}$, so
\begin{align*}
 \gcd(G,C_{v_\ell})&=\gcd(G,C_{v_\ell}-G)=\gcd(G,2^\ell)=1,\\
 D_{v_\ell}&=3^\ell-2^{\ell+1}<3^\ell.
\end{align*}
With $r=\ell m$, the nonconstant witness $w$ has
\begin{align*}
 K(w)/r&=1+1/\ell,\qquad 0\le\log D_w/r\le g/m,\\
 P_r^{\ne1}&\ge-\beta h(1+1/\ell)-|t|g/m.
\end{align*}
Taking $\ell,m\to\infty$ gives the frozen lower bound $-\beta h$ along those horizons. Together with \eqref{eq:restrictedbounds} this proves \eqref{eq:repeatlimit}; choosing $\ell=m$ proves the upper-limit assertion.
\end{proof}
\par\smallskip{\small\raggedright\noindent\textit{Lean 4 appendix.} Formal ingredients: affine composition, survivor rotation, denominator counting and the fluid optimizer. G96 \path{compose_assoc}; G44 \path{actual_bucket_bound}; G74 \path{survivor_rotation_exists}; G76 \path{survivorFluid_maximizes}. G156 \path{repeat_length_total}, \path{repeated_rational_fixed_point}, \path{retained_count}, \path{half_root_decay}, \path{restricted_fluid_limit}. The primitive-sector lower bound and repeated-history asymptotic construction are analytical.\par}

The strictly frozen regime also admits an exact criterion for pressure preservation by a restricted family. Fix $t<t_c(\beta)$ and a sequence of nonempty subsets $\mathcal A_r\subseteq\Om_r$. Define
\[
 \delta_r(\mathcal A)=\min_{w\in\mathcal A_r}\left(\frac{K(w)}r-1+\frac{\log D_w}{rg}\right).
\]
Then $P_r^\mathcal A\to-\beta h$ if and only if $\delta_r(\mathcal A)\to0$. Indeed, a minimizing word has $0\le K/r-1\le\delta_r$ and $0\le a/g\le\delta_r$, hence
\[
 P_r^\mathcal A\ge-\beta h-(\beta h+|t|g)\delta_r.
\]
For the converse put $\Delta=-\beta h-F(\beta)-tg>0$. The pressure exponent in the proof of Theorem~\ref{thm:pressure} satisfies
\begin{align*}
 \phi(k,a)&=(1-a/g)(-\beta hk)+(a/g)(s(k)-\beta hk+tg)\\
 &\le-\beta h-\beta h(k-1)(1-a/g)-\Delta a/g.
\end{align*}
The nonnegative loss on the right vanishes only at $(k,a)=(1,0)$. For every $\epsilon>0$ its minimum on the compact set $1\le k\le\kappa$, $0\le a\le g$, $k-1+a/g\ge\epsilon$ is strictly positive whenever that set is nonempty. If $\delta_r\ge\epsilon$ along a subsequence, summation of the sector bound over at most $\lfloor\kappa r\rfloor e^{u_r}$ sectors gives a strictly smaller upper limiting pressure on that subsequence. This proves the criterion. It identifies the simultaneous near-minimal valuation and subextensive denominator conditions for restricted frozen pressure; the repeated-word witnesses in \eqref{eq:repeatlimit} satisfy both, whereas the primitive fluid result uses exponentially many words rather than these witnesses.

\section{Coexistence and fluctuation--response}\label{sec:fdt}
Having obtained the two branches of the pressure, we now calculate what happens to the distribution of the two observables as the system size increases. For this purpose let $B_r=K_r/r$ and $A_r=\log D/r$ be the intensive variables. These are to be distinguished from the affine coefficients $B_w,A_w$. Their values are in $[1,\kappa]\times[0,g]$. For $p,q\in\R$, exponential tilting gives the following identity,
\begin{equation}\label{eq:mgf}
 r^{-1}\log\E e^{r(pB_r+qA_r)}=P_r(\beta-p/h,t+q)-P_r(\beta,t).
\end{equation}
For sufficiently small field perturbations with positive inverse temperature, a signed Chernoff bound proves concentration wherever the limiting pressure is differentiable. More precisely, if $P$ has directional derivative $c$ in a field direction corresponding to an observable $X_r$, then for each $\epsilon>0$ choose a sufficiently small positive shift for which the limiting log moment generating function is at most $s(c+\epsilon/2)$. Markov's inequality bounds $\Pr(X_r\ge c+\epsilon)$ exponentially; the negative shift treats the lower tail. This applies to moving fields tending to a fixed point because the finite pressures are uniformly Lipschitz in both fields, with bounds $h\kappa$ and $g$. Hence, away from coexistence $(B_r,A_r)$ concentrates at $(1,0)$ or $(k_*,g)$ according to the pressure branch.

For reference, the full exponential bound is the following elementary Chernoff argument (see the large-deviation framework in \citep{dz}). If $\ell(s)$ is the limiting scaled log moment generating function of $X_r$ and $\ell'(0)=c$, then for small $s>0$,
\begin{align*}
 \Pr(X_r\ge c+\epsilon)&\le e^{-rs(c+\epsilon)}\E e^{rs X_r},\\
 \limsup_r r^{-1}\log\Pr(X_r\ge c+\epsilon)&\le\ell(s)-s(c+\epsilon)\le-s\epsilon/2.
\end{align*}
Similarly $\ell(-s)\le-s(c-\epsilon/2)$ and $\Pr(X_r\le c-\epsilon)\le e^{rs(c-\epsilon)}\E e^{-rsX_r}$, giving the same negative upper bound. For moving fields, uniformly in $r$,
\[
 |P_r(\beta+u,t+v)-P_r(\beta,t)|\le h\kappa|u|+g|v|,
\]
by bounding each ratio of weights between $e^{-r(h\kappa|u|+g|v|)}$ and its reciprocal. Thus fixed-field log moment limits also hold for convergent fields. This proves the asserted concentration without invoking a differentiability theorem for infinite-volume measures.
\begin{theorem}[Intermediate suppression and balanced fields]\label{thm:balanced}
Fix $\beta>0$ and $0<\epsilon<g/2$. There are $c>0$ and sufficiently large $r$ for which the probability of $\epsilon\le A_r\le g-\epsilon$ at $t=t_c$ is at most $e^{-cr}$. For all sufficiently large $r$ there is a unique field $t_r$ balancing the low ($A_r<\epsilon$) and high ($A_r>g-\epsilon$) restricted partition sums. Moreover $t_r\to t_c$, and
\begin{equation}\label{eq:two}
A_r\ \Rightarrow\ \tfrac12\delta_0+\tfrac12\delta_g
 \quad\text{under }\mu_{r,\beta,t_r}.
\end{equation}
\end{theorem}
\begin{proof}
Write $t_c=t_c(\beta)$ and $M=-\beta h$. For $\epsilon\le a\le g-\epsilon$, the rate $\phi$ of the pressure proof satisfies
\[
 \phi(k,a)=(1-a/g)(-\beta hk)+(a/g)(s(k)-\beta hk+t_cg).
\]
Since the second endpoint is at most $M$, for $k\ge1+\delta$,
\[
 \phi(k,a)\le M-(1-a/g)\beta h\delta\le M-\epsilon\beta h\delta/g.
\]
Choose $\delta>0$ small enough that $s(1+\delta)\le |t_c|\epsilon/2$ and $1+\delta\le\kappa$. If $k<1+\delta$, monotonicity of $s$ gives
\[
 \phi(k,a)\le M+s(1+\delta)-|t_c|\epsilon\le M-|t_c|\epsilon/2.
\]
Let $c_0=\min\{\epsilon\beta h\delta/g,|t_c|\epsilon/2\}>0$. Summing as in the pressure proof and using $Z_r\ge e^{rM}$ yields
\[
 \Pr_{t_c}(\epsilon\le A_r\le g-\epsilon)\le e^{-rc_0+b_r+u_r+\log(\kappa r)}\le e^{-rc_0/2}
\]
for large $r$. The tilt identity gives
\[
 \frac{\dd\mu_{t_c+q}}{\dd\mu_{t_c}}(w)=\frac{e^{rqA_r(w)}}{\E_{t_c}e^{rqA_r}}\le e^{r|q|g}.
\]
Thus for $|q|\le c_0/(4g)$ the middle probability is at most $e^{-rc_0/4}$.
Let $Z_-(t),Z_+(t)$ denote the partition restricted respectively to $A_r<\epsilon$ and $A_r>g-\epsilon$. Both are nonzero for sufficiently large $r$ by concentration at $t_c\pm\delta'$ for any fixed sufficiently small $\delta'>0$. At $t_c-\delta'$, the probabilities of the low and high sectors tend to one and zero, respectively, so $Z_+/Z_-\to0$. At $t_c+\delta'$, they tend to zero and one, respectively, so $Z_+/Z_-\to\infty$. On every finite horizon where both are nonzero,
\begin{align*}
 \frac{\dd}{\dd t}\log(Z_+/Z_-)&=r(\E_{+,t}A_r-\E_{-,t}A_r)\\
 &\ge r(g-2\epsilon)>0.
\end{align*}
Continuity and strict increase give a unique $t_r$ with $Z_+(t_r)=Z_-(t_r)$, and for every sufficiently small $\delta'>0$ eventually $|t_r-t_c|<\delta'$. Hence $t_r\to t_c$.
At $t_r$,
\[
 \Pr(A_r<\epsilon)=\Pr(A_r>g-\epsilon)=\tfrac12[1-\Pr(\epsilon\le A_r\le g-\epsilon)]\to\tfrac12.
\]
For $0<\eta<\epsilon$ repeat the suppression proof with $\eta$; since $t_r\to t_c$, $\Pr(\eta\le A_r\le g-\eta)\to0$. In particular both smaller endpoint neighborhoods still have mass tending to $1/2$. For any continuous $F$ on $[0,g]$, with modulus of continuity $\omega_F$, this gives
\[
 \limsup_r\left|\E F(A_r)-\tfrac12(F(0)+F(g))\right|\le\omega_F(\eta).
\]
Let $\eta\downarrow0$ to obtain the weak limit.
\end{proof}
\par\smallskip{\small\raggedright\noindent\textit{Lean 4 appendix.} Formal components: intermediate suppression and balanced finite-horizon fields under the gap budget, and uniqueness. The weak limit is assembled in the proof above. G90 \path{actual_coexistence_suppression}; G94 \path{actual_balanced_coexistence}; G95 \path{balanced_unique}.\par}

Equal endpoint weights are obtained along the balancing sequence $t_r$.

\begin{figure}[!htb]
\centering\includegraphics[width=\textwidth]{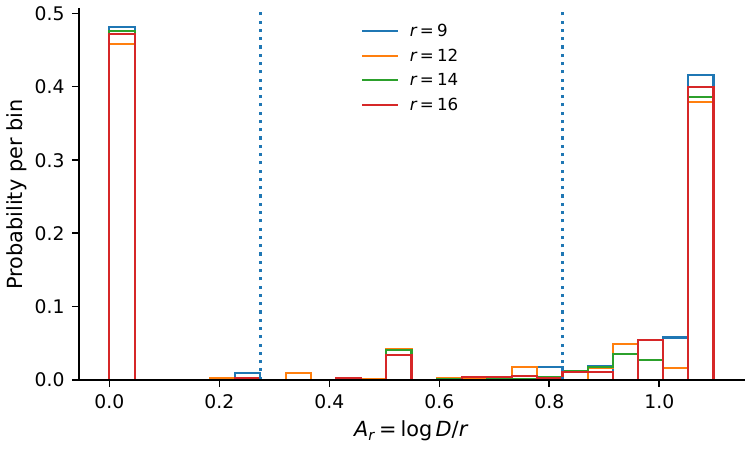}
\caption{Probability per bin of $A_r$ at $\beta=2$ and each numerically balanced $t_r$, with $\epsilon=g/4$. Dotted lines mark the two endpoint neighborhoods. The low and high restricted masses are equal by construction; the remaining mass is not removed or renormalized. All finite word multiplicities are included.}\label{fig:balanced_histogram}
\end{figure}

Figure~\ref{fig:balanced_histogram} displays the entire finite distribution, including intermediate mass.

\subsection{Static response and finite-size scaling}
The next calculation is for the response of the system to a change in a field. Consider any observable $O$ of the finite ensemble that does not itself depend on the field, with weights $e^{b(w)+sX(w)}$. By differentiating the expectation with respect to $s$ we get,
\begin{equation}\label{eq:fdt}
 \partial_s\E_s O=\Cov_s(O,X),\qquad
 \partial_s^2\log Z=\Var_s X.
\end{equation}
In particular $\chi_r=\partial_t\E A_r=r\Var(A_r)$ and the Hessian of $P_r$ in $(\beta,t)$ is $r^{-1}\Cov[(-hK_r,\log D)^{\mathsf T}]$, where $\Cov[Z]=\E[(Z-\E Z)(Z-\E Z)^{\mathsf T}]$ denotes the covariance matrix of a random vector $Z$. It is positive semidefinite.
To see this directly let $b_w(s)=e^{b(w)+sX(w)}$ and $Z=\sum_w b_w$. Then
\begin{align*}
Z'&=\sum_w X(w)b_w,\qquad Z''=\sum_w X(w)^2b_w,\\
 \partial_s\E_s O&=\frac{\sum_w O(w)X(w)b_w}{Z}-\frac{(\sum_w O(w)b_w)Z'}{Z^2}\\
 &=\E_s[OX]-\E_sO\,\E_sX,\\
 (\log Z)''&=Z''/Z-(Z'/Z)^2=\Var_s(X).
\end{align*}
For $v\in\mathbb R^2$, $v^{\mathsf T}\nabla^2P_rv=r^{-1}\Var(-v_1hK+v_2\log D)\ge0$. The static covariance identity is standard; compare equilibrium response in \citep{kubo}. The first-order two-phase scaling structure is studied in a different, spatial setting in \citep{borgs}.
These static covariances depend on the Gibbs law alone. The time-dependent correlations in Section~\ref{sec:work} depend additionally on the transition kernel.

\par\smallskip{\small\raggedright\noindent\textit{Lean 4 appendix.} Formal counterparts: finite Gibbs differentiation and susceptibility. G105 \path{fluctuation_response}; G105 \path{log_partition_response}; G106 \path{susceptibility}.\par}

\begin{corollary}[Logistic crossover]\label{cor:logistic}
At $t=t_r+x/r$ for fixed $x\in\R$,
\begin{align}
 \lim_{r\to\infty}\E A_r&=g\frac{e^{gx}}{1+e^{gx}},\\
 \lim_{r\to\infty}\frac{\chi_r}{r}&=g^2\frac{e^{gx}}{(1+e^{gx})^2}.
\end{align}
At balance $\chi_r\sim rg^2/4$.
\end{corollary}
\begin{proof}
Let $\E_0$ be expectation at $t_r$ and $\E_x$ at $t_r+x/r$. Directly from the weights,
\[
 \E_x A_r^j=\frac{\E_0[A_r^j e^{xA_r}]}{\E_0[e^{xA_r}]},\qquad j=1,2.
\]
The bounded continuous functions in these sums have limits by \eqref{eq:two}:
\begin{align*}
 \E_0[e^{xA_r}]&\to(1+e^{gx})/2,\\
 \E_0[A_r e^{xA_r}]&\to ge^{gx}/2,\\
 \E_0[A_r^2 e^{xA_r}]&\to g^2e^{gx}/2.
\end{align*}
The denominator limit is positive. Thus
\begin{align*}
 \E_x A_r&\to gp,\qquad \E_x A_r^2\to g^2p,\quad p=\frac{e^{gx}}{1+e^{gx}},\\
 \chi_r/r&=\Var_x(A_r)\to g^2p-(gp)^2=g^2p(1-p).
\end{align*}
Setting $x=0$ gives $p=1/2$ and the claimed susceptibility asymptotic.
\end{proof}
\par\smallskip{\small\raggedright\noindent\textit{Lean 4 appendix.} Formal components: finite tilt bounds and two-point moments; the weak-convergence argument yields the stated limit. G95 \path{restricted_tilt}; G108 \path{weighted_approximation}; G108 \path{balanced_two_point_variance}; G114 \path{balanced_tilt_weight}.\par}

\begin{figure}[!htb]
\centering\includegraphics[width=\textwidth]{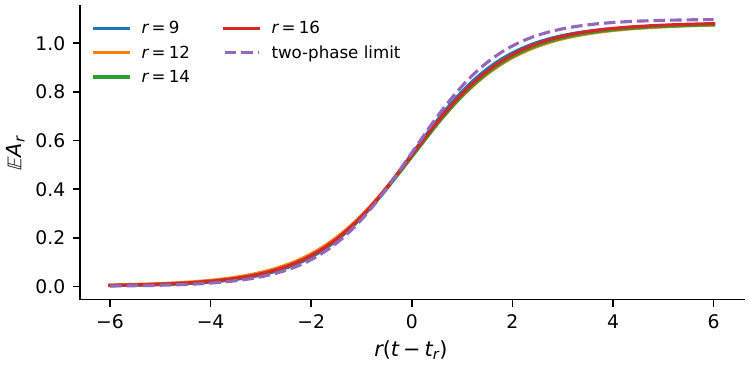}
\caption{Finite Gibbs expectations $\E A_r$ at the numerically balanced field $t_r+x/r$, compared with the analytical logistic limit $g/(1+e^{-gx})$. Here $\beta=2$, $\epsilon=g/4$, and $r=9,12,14,16$. No fitted horizontal or vertical rescaling is applied.}\label{fig:crossover}
\end{figure}

\begin{figure}[!htb]
\centering\includegraphics[width=\textwidth]{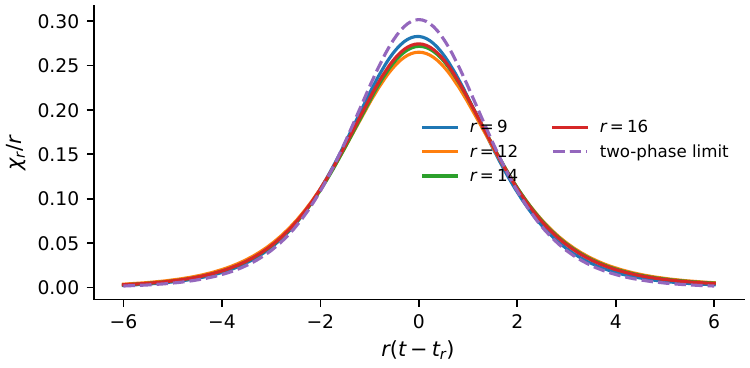}
\caption{Normalized susceptibility $\chi_r/r=\Var(A_r)$ at the same fields and horizons as Figure~\ref{fig:crossover}. The dashed curve is the two-point limiting variance $g^2p(1-p)$. Finite horizons need not reach the asymptotic height.}\label{fig:susceptibility}
\end{figure}

The direct finite-volume tests in Figures~\ref{fig:crossover} and~\ref{fig:susceptibility} use exactly the balancing prescription of Theorem~\ref{thm:balanced}.

The normalized susceptibility also tests the fluctuation prediction independently of the mean crossover.

\subsection{Joint critical fluctuations}
Thus far we have discussed fluctuations in individual observables. To understand fluctuations in both of them at coexistence, consider the tangent to the coexistence curve. We have $F'=-hk_*$ and $t_c'=h(k_*-1)/g$. Define $Y_r=hB_r-t_c' A_r$. The derivative of either pressure branch along $(1,t_c')$ is $-h$. Using Eq.~\eqref{eq:mgf} in the same Chernoff argument as before, we have exponential convergence in probability of $Y_r\to h$ at $t_r$. This, along with \eqref{eq:two}, gives the joint distribution in the limit,
\begin{equation}\label{eq:joint}
 (B_r,A_r)\Rightarrow\tfrac12\delta_{(1,0)}+\tfrac12\delta_{(k_*,g)}.
\end{equation}
The covariance matrix converges by compactness to $\frac14 vv^{\mathsf T}$ with $v=(k_*-1,g)^{\mathsf T}$.
The direction $(1,t_c')$ satisfies $-h=-hk_*+gt_c'$, and therefore both branches have the same directional derivative. The moment generating function for $Y_r$ uses direction $(-1,-t_c')$ and has derivative $h$. The preceding Chernoff inequality gives $Y_r-h\to0$ in probability. Since $B_r=(Y_r+t_c'A_r)/h$ and both variables are bounded, the joint limit is the pushforward of the two-point law under $a\mapsto(1+t_c'a/h,a)$. With $z_-=(1,0)$, $z_+=(k_*,g)$ and $m=(z_-+z_+)/2$,
\[
 \lim_{r\to\infty}\Cov[(B_r,A_r)^{\mathsf T}]=\tfrac12(z_--m)(z_--m)^{\mathsf T}+\tfrac12(z_+-m)(z_+-m)^{\mathsf T}=\tfrac14vv^{\mathsf T},
\]
For the centered variable $X\in\{-g/2,g/2\}$ with equal masses,
\begin{align*}
 \E e^{sX}&=\cosh(gs/2),\quad \E X^2=g^2/4,\quad \E X^4=g^4/16,\\
 \kappa_4&=\E X^4-3(\E X^2)^2=-g^4/8,\\
 1-\frac{\E X^4}{3(\E X^2)^2}&=1-1/3=2/3.
\end{align*}
The rank is one, reflecting phase mixing rather than an assumption of Gaussian fluctuations. The centered limiting denominator observable has cumulant-generating function $\log\cosh(gs/2)$. Its second and fourth cumulants and Binder ratio are given by the preceding calculation; see \citep{binder} for the latter convention. The higher even cumulants are obtained by differentiation and the odd ones vanish. These limiting statements use the arithmetic counting theorem and classical logarithmic gap estimate of Section~\ref{sec:pressure}.

\begin{figure}[!htb]
\centering\includegraphics[width=\textwidth]{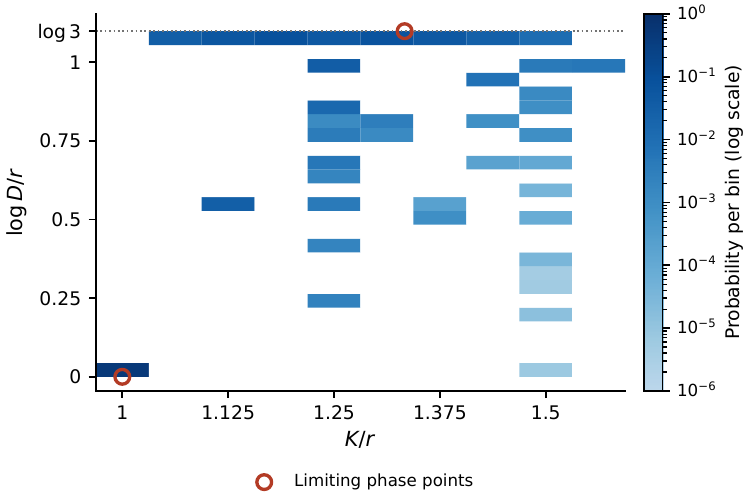}
\caption{Finite Gibbs joint distribution of $(K/r,\log D/r)$ at $r=16$, $\beta=2$ and the balanced field with $\epsilon=g/4$. Open circles mark the two analytical limiting points in \eqref{eq:joint}. The logarithmic color scale gives probability per bin; zero-mass bins are white.}\label{fig:joint_coexistence}
\end{figure}

The joint distribution from the finite system size calculation and the two endpoints predicted by the limiting law are shown in Fig.~\ref{fig:joint_coexistence}.

\par\smallskip{\small\raggedright\noindent\textit{Lean 4 appendix.} Formal components: tangent partition, balanced cumulants and the two-point covariance algebra; the joint limit is derived above. G113 \path{actual_tangent_partition}; G114 \path{balanced_cumulants}; G114 \path{two_point_cross_covariance}.\par}

\section{Block renormalization and switching work}\label{sec:rg}
We now look at the composition of histories from the viewpoint of the renormalization group. The idea of combining degrees of freedom in blocks goes back to Kadanoff \citep{kadanoff}, and the development of successive block transformations as a flow with scale to Wilson \citep{wilson} (see the review in \citep{wilsonkogut}). In the present arithmetic problem, the affine block semigroup needs to retain both the translation part of the map and the realization guards. This is different from the multiplicative $3x+1$ semigroup investigated in \citep{applegatesemi}.
For the decimation procedure we have the composition of affine maps from \eqref{eq:compose}. In addition to these coefficients we would like the coarse description to tell us whether a word is a survivor. The variables required for this are the additive growth $H_w$ and $m_w$, the minimum over the prefix growths, including the empty prefix. Upon composition of two blocks we get,
\begin{equation}
H_{uv}=H_u+H_v,\qquad m_{uv}=\min(m_u,H_u+m_v).
\end{equation}
It follows directly from splitting the prefix set at the concatenation point.
For $|u|=s$, prefixes of $uv$ have growth values $\{H_i(u):0\le i\le s\}\cup\{H_u+H_j(v):0\le j\le |v|\}$. Taking the minimum of this union gives the stated formula. For three blocks,
\[
 m_{(uv)z}=\min(m_u,H_u+m_v,H_u+H_v+m_z)=m_{u(vz)}.
\]
The survivor constraint is $m_w=0$. The exact compatibility relation for integer support is
\begin{equation}\label{eq:guard}
 \mathcal C_{uv}=\mathcal C_u\cap T_u^{-1}(\mathcal C_v),
\end{equation}
where $\mathcal C_w$ denotes the cylinder of Proposition~\ref{prop:cylinder}.
For each integer $n$, $n\in\mathcal C_{uv}\iff n\in\mathcal C_u$ and $T_u(n)\in\mathcal C_v$. Repeating for three blocks gives
\[
 \mathcal C_{uvz}=\mathcal C_u\cap T_u^{-1}\mathcal C_v\cap (T_v\circ T_u)^{-1}\mathcal C_z.
\]
The expression is independent of bracketing. In these pullbacks the domain restrictions are imposed before applying the next block.
The relation is associative and remains valid if we restrict the allowed initial set. This is of importance to the coarse representation: the histories represented by a coarse state need not all admit the same continuations. The guard keeps track of which compositions are possible.

\par\smallskip{\small\raggedright\noindent\textit{Lean 4 appendix.} Formal counterparts: exact guarded composition and precision consumption. G100 \path{guarded_exact}; G100 \path{guarded_assoc}; G100 \path{precision_consumption}.\par}

\subsection{Correlated mixtures rather than a scalar flow}
How should we describe the distribution of a composite block if we have a distribution of each of its constituents? Let $(U,V)$ be a pair of blocks and $\Gamma$ their joint probability distribution, including any compatibility conditions. The distribution of the composite is the pushforward $\star_*\Gamma$ using \eqref{eq:compose} with the other block information retained. In general the marginals are not sufficient to do this calculation. Consider the two words $u=(1,1,2)$ and $v=(1,2,1)$. For both we have $(A,B)=(27,16)$ and $D=11$, but $C_u=19$, $C_v=23$. For the compositions $uu,vv$ we get $D=11$ and for $uv,vu$ we get $D=473$. If we give equal probability to $uu,vv$ in one distribution and to $uv,vu$ in the other, their marginals are identical but their composite denominator distributions are different. Note that all these words are multiplicative survivors.
For example $C_{uu}=27\cdot19+16\cdot19=817$, $C_{uv}=27\cdot19+16\cdot23=881$, $C_{vu}=27\cdot23+16\cdot19=925$, and $C_{vv}=27\cdot23+16\cdot23=989$. The common gap is $729-256=473=11\cdot43$. The gcds for the same-type products are $43$, while those for the mixed products are $1$. The growth of either elementary three-letter block at each prefix is nonnegative (the most restrictive prefix of $v$ has $3^2>2^3$); the growth-minimum rule proves survival of each concatenation. If $\Gamma_1(uu)=\Gamma_1(vv)=1/2$ and $\Gamma_2(uv)=\Gamma_2(vu)=1/2$, both marginals are $(1/2,1/2)$, but the denominator pushforwards are $\delta_{11}$ and $\delta_{473}$.
So, as far as the calculation of the denominator is concerned, replacing the joint distribution by a product of the marginals does not in general work.

An exact integer merger cannot split, since the future is deterministic given the integer. A residue merger can split: if two inputs differ by $2^m$ and have the same word of valuation sum $K<m$, their endpoints differ by $3^r 2^{m-K}$. Thus precision is lost by exactly $K$ bits. Already at an elementary valuation-one step, equality modulo $2^m$ with $m\ge2$ is not preserved modulo $2^m$. A coarse representation at a fixed modulus is not an autonomous deterministic quotient of the integer map. Keeping the exact pullback cylinder or a suitably refined conditional state restores compatibility.

\par\smallskip{\small\raggedright\noindent\textit{Lean 4 appendix.} Formal counterparts: pushforward associativity and the concrete same-marginal denominator counterexample. G99 \path{push_assoc}; G99 \path{denominator_nonclosure}.\par}

\subsection{Stationary current under a coarse projection}\label{subsec:currentrg}
In addition to the arithmetic composition there is a question of coarse-graining the probability currents if we specify an auxiliary stationary chain on a finite space of words $X$. For this calculation let $M$ be a row-stochastic matrix with positive stationary distribution $\mu$, let $\pi:X\to Y$ be a surjective projection, and put
\begin{align*}
F_{xy}&=\mu(x)M(x,y),\\
J_{xy}&=F_{xy}-F_{yx},\\
 \bar\mu(R)&=\sum_{\pi(x)=R}\mu(x),\\
 \bar F_{RS}&=\sum_{\pi(x)=R,\,\pi(y)=S}F_{xy},\\
 \bar M(R,S)&=\bar F_{RS}/\bar\mu(R).
\end{align*}
Since $\sum_y M(x,y)=1$ and $\sum_x\mu(x)M(x,y)=\mu(y)$,
\begin{align*}
 \sum_S\bar F_{RS}&=\sum_{\pi(x)=R}\mu(x)\sum_y M(x,y)=\bar\mu(R),\\
 \sum_R\bar F_{RS}&=\sum_{\pi(y)=S}\sum_x\mu(x)M(x,y)=\bar\mu(S),\\
 \sum_S\bar M(R,S)&=1,\qquad \sum_R\bar\mu(R)\bar M(R,S)=\bar\mu(S).
\end{align*}
The projected current is therefore
\begin{align*}
 \bar J_{RS}&=\bar F_{RS}-\bar F_{SR}
 =\sum_{\pi(x)=R,\,\pi(y)=S}J_{xy},\\
 \sum_S\bar J_{RS}&=\bar\mu(R)-\bar\mu(R)=0.
\end{align*}
For symmetric edge support, define the one-step stationary path irreversibility by $\sigma=\sum_{x,y}F_{xy}\log(F_{xy}/F_{yx})$, with zero-flux terms omitted. The log-sum inequality on each coarse edge gives
\begin{align*}
 \sum_{\pi(x)=R,\,\pi(y)=S}F_{xy}\log\frac{F_{xy}}{F_{yx}}
 &\ge \bar F_{RS}\log\frac{\bar F_{RS}}{\bar F_{SR}},\\
 \sigma&\ge\bar\sigma:=\sum_{R,S}\bar F_{RS}\log\frac{\bar F_{RS}}{\bar F_{SR}}\ge0.
\end{align*}
Zero-flux terms are omitted also after projection. The last inequality is relative entropy between the normalized coarse edge law and its transpose. This is a one-step instance of the dissipation bounds under coarse-graining studied by G\'{o}mez-Mar\'{i}n et al. \citep{gomezmarin}. In particular $\bar J=0$ need not imply $J=0$.

The matrix $\bar M$ reproduces the stationary one-step coarse pair law, because $\Pr(\pi(X_0)=R,\pi(X_1)=S)=\bar F_{RS}$. It need not reproduce the full projected process. A sufficient condition for Markov closure for every initial law is that $\sum_{\pi(y)=S}M(x,y)$ be independent of $x$ within each fiber. Write this common value as $m(R,S)$. For a coarse past $Y_0,\ldots,Y_n$ of positive probability with $Y_n=R$, the Markov property of the microscopic chain gives
\begin{align*}
 \Pr(Y_{n+1}=S\mid Y_0,\ldots,Y_n)
 &=\sum_{\pi(x)=R}\Pr(X_n=x\mid Y_0,\ldots,Y_n)
 \sum_{\pi(y)=S}M(x,y)\\
 &=m(R,S)\sum_{\pi(x)=R}\Pr(X_n=x\mid Y_0,\ldots,Y_n)\\
 &=m(R,S).
\end{align*}
In that case $m(R,S)=\bar M(R,S)$, since $\bar F_{RS}=\sum_{\pi(x)=R}\mu(x)m(R,S)=\bar\mu(R)m(R,S)$. The fiber-sum condition thus characterizes a sufficient mechanism for exact Markov closure, while the projected pair law is specified directly by the full flux matrix.

\par\smallskip{\small\raggedright\noindent\textit{Lean 4 appendix.} Analytical derivation of stationary flux projection, log-sum bound and the sufficient fiber-sum closure condition.\par}

\subsection{Switching fixed-point landscape}
Another way to view a succession of blocks is through their fixed points. Let $x_{j+1}=\lambda_j x_j+c_j$, where $\lambda_j=A_j/B_j$ and $c_j=C_j/B_j$ are the coefficients for successive blocks. Define $q_j=c_j/(1-\lambda_j)$ and measure the position relative to the corresponding fixed point by $z_j=x_j-q_j$. Then
\begin{equation}\label{eq:work}
 z_{j+1}=\lambda_jz_j+q_j-q_{j+1},\qquad
 \frac{z_m}{\Lambda_m}=z_0+\sum_{j=0}^{m-1}\frac{q_j-q_{j+1}}{\Lambda_{j+1}},
\end{equation}
where $\Lambda_j=\prod_{i<j}\lambda_i$ (with $\Lambda_0=1$) and $q_m$ is the next reference point. We call the slope-weighted sum in \eqref{eq:work} the arithmetic switching observable. The unweighted signed sum telescopes to $q_0-q_m$. The fixed point of the composite of $m$ nonempty blocks is
\begin{equation}\label{eq:convex}
 q_{\rm eff}=\frac{\sum_{j=0}^{m-1}q_j(\Lambda_j^{-1}-\Lambda_{j+1}^{-1})}{1-\Lambda_m^{-1}}.
\end{equation}
This follows by dividing the affine iteration by $\Lambda_m$ and using $c_j=(1-\lambda_j)q_j$.
In detail,
\begin{align*}
 z_{j+1}&=\lambda_j(z_j+q_j)+(1-\lambda_j)q_j-q_{j+1}=\lambda_j z_j+q_j-q_{j+1},\\
 z_{j+1}/\Lambda_{j+1}-z_j/\Lambda_j&=(q_j-q_{j+1})/\Lambda_{j+1}.
\end{align*}
Sum this identity over $j$. Also
\begin{align*}
 x_{j+1}/\Lambda_{j+1}-x_j/\Lambda_j&=(1-\lambda_j)q_j/\Lambda_{j+1}\\
 &=q_j(\Lambda_{j+1}^{-1}-\Lambda_j^{-1}),\\
 x_m&=\Lambda_m x_0+\Lambda_m\sum_jq_j(\Lambda_{j+1}^{-1}-\Lambda_j^{-1}).
\end{align*}
For nonempty blocks the total slope is a nontrivial ratio of powers of three and two, so $\Lambda_m\ne1$. Set $x_m=x_0=q_{\rm eff}$ and solve, giving \eqref{eq:convex}. For expanding blocks $\Lambda_{j+1}>\Lambda_j$, and
\[
 \sum_j\frac{\Lambda_j^{-1}-\Lambda_{j+1}^{-1}}{1-\Lambda_m^{-1}}=\frac{1-\Lambda_m^{-1}}{1-\Lambda_m^{-1}}=1.
\]
If all blocks expand, $\lambda_j>1$, the weights in \eqref{eq:convex} are positive and sum to one. Therefore $q_{\rm eff}$ lies in the convex hull of the constituent fixed points even when the blocks are arbitrarily correlated. Mixed expanding and contracting blocks need not obey this convexity.

At the elementary scale $q(a)=1/(2^a-3)\in[-1,1]$. Define
\[J_r=\sum_{j=1}^{r-1}|q(a_{j+1})-q(a_j)|.\]
Then $0\le J_r\le2(r-1)$, and $J_r\le4(K_r-r)$ because a nonzero pair must touch an entry larger than one, each such entry affecting at most two pairs.
Writing $I_j=\mathbf1_{a_j>1}$, $|q(a_{j+1})-q(a_j)|\le2(I_j+I_{j+1})$. Hence
\[
J_r\le2(r-1),\qquad J_r\le4\sum_j I_j\le4\sum_j(a_j-1)=4(K_r-r).
\]
The finite partition with additional field $-\gamma J_r$ is well defined and obeys \eqref{eq:fdt}. The extensivity estimate applies to the elementary switching observable.

\par\smallskip{\small\raggedright\noindent\textit{Lean 4 appendix.} Formal components: switching cocycle, signed telescoping and expanding-mixture estimates. G101 \path{work_cocycle}; G101 \path{signed_telescope}; G102 \path{expanding_mixture_bounds}.\par}

\section{Effective potentials and hidden arithmetic information}\label{sec:info}
We would like to understand what information is lost when we go from a distribution on the words to a distribution on the coarse states. This is a familiar issue in position-space renormalization, where the exact marginalization does not necessarily give closure under the chosen block transformation \citep{vanenter}. In the work of Katsoulakis and collaborators \citep{katsoulakis}, relative entropy is used to characterize coarse-graining errors for stochastic lattice systems. Here we use this concept for fibers of arithmetic histories.
Let $R=\pi(w)$ denote a coarse state. For a real observable $E$ and its conjugate field $\eta$, the restricted potential for a nonempty cell $R$ is defined as
\begin{equation}
 \Phi_R(\eta)=\log\sum_{w:\pi(w)=R}e^{b(w)+\eta E(w)}.
\end{equation}
Applying \eqref{eq:fdt} within the cell yields $\Phi_R'=\E(E\mid R)$ and $\Phi_R''=\Var(E\mid R)$. Positive weights imply that curvature vanishes if and only if $E$ is constant on the cell. The law of total variance gives
\begin{equation}\label{eq:var}
 \Var(E)=\Var(\E[E\mid R])+\E\Var(E\mid R).
\end{equation}
The first term is the part of the fluctuation we can see from the coarse variables, whereas the second term is the part that is hidden within the cell. Their sum per unit volume is the static susceptibility of the observable. In a similar manner, the higher derivatives of $\Phi_R$ give the conditional cumulants.
For clarity, put $m_R=\E(E\mid R)$ and $m=\E E$. Then
\begin{align*}
 \E[(E-m)^2\mid R]&=\E[(E-m_R)^2\mid R]\\
 &\quad+2(m_R-m)\E[E-m_R\mid R]+(m_R-m)^2\\
 &=\Var(E\mid R)+(m_R-m)^2.
\end{align*}
Multiplying by $\Pr(R)$ and summing proves \eqref{eq:var}. The conditional variance is $\sum_{w\in R}\mu(w\mid R)(E(w)-m_R)^2$, so it is zero exactly when each positive-weight term vanishes. The conditional cumulant-generating function equals $\Phi_R(\eta+s)-\Phi_R(\eta)$.

\par\smallskip{\small\raggedright\noindent\textit{Lean 4 appendix.} Formal counterparts: grouped variance decomposition and conditional potential curvature. G109 \path{grouped_variance_decomp}; G110 \path{cell_potential_curvature}.\par}

\begin{proposition}[Quantitative merger error]\label{prop:kl}
Let $\Delta_R=\max_R E-\min_R E$. If $\mu_{R,\eta}$ denotes the conditional Gibbs measure, then
\begin{align}
 \KL(\mu_{R,\eta}\Vert\mu_{R,\eta+s})&=\Phi_R(\eta+s)-\Phi_R(\eta)-s\Phi_R'(\eta)\nonumber\\
 &=s^2\int_0^1(1-u)\Var_{\eta+us}(E\mid R)\,\dd u\nonumber\\
 &\le s^2\Delta_R^2/8,\label{eq:kl}\\
 \|\mu_{R,\eta}-\mu_{R,\eta+s}\|_{\TV}&\le\min(1,|s|\Delta_R/4).
\end{align}
\end{proposition}
\begin{proof}
On the cell, $\log\mu_{R,\eta}(w)=b(w)+\eta E(w)-\Phi_R(\eta)$. Hence
\begin{align*}
 \log\frac{\mu_{R,\eta}(w)}{\mu_{R,\eta+s}(w)}&=-sE(w)+\Phi_R(\eta+s)-\Phi_R(\eta),\\
 \KL(\mu_{R,\eta}\Vert\mu_{R,\eta+s})&=\Phi_R(\eta+s)-\Phi_R(\eta)-s\Phi_R'(\eta).
\end{align*}
Apply integration by parts to $G(u)=\Phi_R(\eta+us)$:
\[
 \int_0^1(1-u)G''(u)\,\dd u=-G'(0)+G(1)-G(0).
\]
Since $G''(u)=s^2\Var_{\eta+us}(E\mid R)$, this proves the integral formula for every real $s$. Let $a=\min_R E$, $b=\max_R E$, $m=(a+b)/2$. Then
\begin{align*}
 \Var(E)&=\E[(E-m)^2]-(\E E-m)^2\\
 &\le\E[(E-m)^2]\le (b-a)^2/4,\\
 \KL&\le s^2\Delta_R^2\int_0^1(1-u)\,\dd u/4=s^2\Delta_R^2/8.
\end{align*}
For completeness, Pinsker's inequality in this convention (\citep{cover}) follows from the log-sum inequality of Proposition~\ref{prop:secondlaw}. For probability laws $p,q$ on the cell, let $L=\{w:p(w)\ge q(w)\}$, $u=p(L)$, $v=q(L)$. Then $\TV(p,q)=u-v$ and
\[
 \KL(p\Vert q)\ge F_v(u):=u\log(u/v)+(1-u)\log((1-u)/(1-v)).
\]
For $0<v<1$, $F_v(v)=F_v'(v)=0$ and $F_v''(u)=1/[u(1-u)]\ge4$. Integrating twice gives $F_v(u)\ge2(u-v)^2$ (endpoint values by continuity). The cases $v=0,1$ follow from absolute continuity or infinite relative entropy. Thus $\TV\le\sqrt{\KL/2}\le |s|\Delta_R/4$; also $\TV\le1$.
\end{proof}
\par\smallskip{\small\raggedright\noindent\textit{Lean 4 appendix.} Formal components: conditional potential curvature and range bounds. The integrated relative-entropy and total-variation estimates follow analytically above. G110 \path{cell_potential_curvature}; G111 \path{cell_curvature_range}; G111 \path{log_potential_increment}.\par}

This gives us a quantitative way of deciding when it is appropriate to retain a conditional distribution as we change the field. If we use a succession of approximate splitting kernels, we can sum these conditional errors through the relative-entropy chain rule, provided we have absolute continuity.

The following counterexample shows why instantaneous conditional curvature is insufficient for predicting future arithmetic observables. For the two words $u,v$ in Section~\ref{sec:rg}, the observable $E=hK-\log D$ agrees. The exact integer histories $231\to347\to521\to391$ and $155\to233\to175\to263$ realize $u$ and $v$, respectively, and both endpoints equal $7\bmod32$. Both allow the continuation $u$, giving endpoints $661$ and $445$. The resulting denominators are $11$ and $473$, so the future observable differs by $\log43$. A two-point mixture with both masses positive has zero instantaneous hidden variance but positive future variance. This disproves the inference from instantaneous static closure to future arithmetic closure.

One may therefore examine the conditional range of $E(wv)$ over histories compatible with each continuation $v$ of length at most $\ell$. Its supremum over such continuations is a worst-case future discrepancy. Variance is a useful weight-sensitive diagnostic, while the range and exact support guards are needed to track rare histories.

For an equally weighted two-state reference law with observable range $\Delta_R=\log43$, as in the future-observable counterexample, the conditional relative entropy for reusing the reference at field shift $s$ is $\log\cosh(s\Delta_R/2)\le s^2\Delta_R^2/8$. This is a two-state specialization of Proposition~\ref{prop:kl}, not an assumption on general fibers.

\section{Nonequilibrium work, reversal and arithmetic renormalization}\label{sec:work}
We next want to use the statistical description of the arithmetic system to calculate work for a change of field or for a block transformation. Fluctuation symmetries and entropy production along stochastic trajectories are studied by Lebowitz and Spohn \citep{lebowitzspohn}. The trajectory calculation of Seifert \citep{seifert05} is particularly useful for distinguishing an observable on a path from its expectation; we refer the reader also to his review \citep{seifert12} for the physical assumptions of stochastic thermodynamics. In our arithmetic problem there are two features that need to be taken into account, i.e., the interaction between blocks and the restriction on compatible histories. We will first calculate on a fixed state space and later treat compatibility selection and growth of the word space. The processes considered for these calculations are on finite history laws, with specified auxiliary transition kernels.

\subsection{Gibbs laws with nonequilibrium currents}\label{subsec:ness}
Fix a finite survivor space $X=\Om_r$, with $|X|\ge3$, and let $\mu=\mu_{r,\beta,t}$ be its strictly positive Gibbs law. A continuous-time chain with rates $k_{xy}$ for $x\ne y$ has master equation
\begin{align*}
 \frac{\dd p(x)}{\dd\tau}&=\sum_{y\ne x}[p(y)k_{yx}-p(x)k_{xy}],\\
J_{xy}&=\mu(x)k_{xy}-\mu(y)k_{yx}.
\end{align*}
Recall the distinction made in the introduction between a steady state and a state with detailed balance. As per the master equation the condition for stationarity is $\sum_{y\ne x}J_{xy}=0$ for each $x$. For detailed balance, $J_{xy}=0$ on each edge. See the discussion of this distinction by Zia and Schmittmann \citep{zia}.

\begin{proposition}[A finite arithmetic Gibbs NESS]\label{prop:gibbsness}
For any such Gibbs law there exists an irreducible auxiliary Markov chain with that stationary law, and a strictly positive stationary path entropy production rate. There also exists a reversible irreducible chain with the same law.
\end{proposition}
\begin{proof}
Choose distinct words $w_1,w_2,w_3$, using cyclic indices modulo three. Choose prescribed fluxes $c_+,c_-,b>0$ with $c_+\ne c_-$ for the nonreversible construction. Set off-diagonal stationary fluxes $F_{w_i,w_{i+1}}=c_+$, $F_{w_{i+1},w_i}=c_-$ and $F_{xy}=b$ on every other distinct pair. Define
\begin{align*}
 k_{xy}&=F_{xy}/\mu(x),\qquad k_{xx}=-\sum_{y\ne x}k_{xy},\\
 \mu(x)k_{xy}&=F_{xy}\quad(x\ne y).
\end{align*}
For a word outside the triple, the flux on every incident edge is symmetric. For each word in the triple,
\begin{align*}
 \sum_{y\ne w_i}J_{w_i,y}
 &=(c_+-c_-)+(c_--c_+)+0=0,\\
 \left.\frac{\dd p(x)}{\dd\tau}\right|_{p=\mu}&=-\sum_{y\ne x}J_{xy}=0.
\end{align*}
All distinct pairs have positive rates, so the finite chain is irreducible and $\mu$ is its unique stationary law by the finite-state stationary-distribution theorem \citep{norris}. On the triple $J_{w_i,w_{i+1}}=c_+-c_-$. With ordinary reversal of the word-state labels, the stationary path entropy production per unit auxiliary time is
\begin{align*}
 \dot S_{\rm prod}&=\frac12\sum_{x\ne y}(F_{xy}-F_{yx})\log\frac{F_{xy}}{F_{yx}}\\
 &=\frac12\sum_{i=1}^3\left[(c_+-c_-)\log\frac{c_+}{c_-}
 +(c_--c_+)\log\frac{c_-}{c_+}\right]\\
 &=3(c_+-c_-)\log(c_+/c_-)\ge0.
\end{align*}
Each summand is nonnegative because the logarithm is strictly increasing, and the rate is positive exactly when $c_+\ne c_-$. Setting $c_+=c_-$ yields detailed balance while leaving the stationary law unchanged. This proves both assertions.
\end{proof}
\par\smallskip{\small\raggedright\noindent\textit{Lean 4 appendix.} Analytical proof: explicit stationary circulation and entropy production.\par}

For a differentiable family $\mu_f$, the construction is differentiable in $f$ with fixed fluxes. A discrete-time family is obtained locally in $f$ by $M_f=I+\delta k_f$, where $\delta>0$ is small enough that all diagonal entries are positive. Indeed $\sum_y k_f(x,y)=0$ and $\mu_f k_f=0$ give $M_f\mathbf1=\mathbf1$ and $\mu_f M_f=\mu_f$. The off-diagonal flux is $\delta F_{xy}$, so its stationary irreversibility per step equals $\delta\dot S_{\rm prod}$. The pressure is independent of the auxiliary flux parameters $c_\pm$ and $b$, whereas the irreversibility depends on them.

For the length-three ensemble of Section~\ref{subsec:projective}, $\mu=(1/2,1/4,1/4)$ at $\beta=1,t=0$. Taking $c_\pm=(1\pm\eta)/2$, $|\eta|<1$, gives $J=\eta$ and $\dot S_{\rm prod}=3\eta\log[(1+\eta)/(1-\eta)]$, while $\mu$ is independent of $\eta$. The formula quantifies irreversibility at fixed Gibbs occupancies.

\subsection{Fixed-space work and adjoint reversal}
Let $X$ be a nonempty finite state space, fix $\beta>0$, and let $H_0,\dots,H_m$ be real-valued Hamiltonians, $Z_j=\sum_X e^{-\beta H_j}$ and $\mu_j=e^{-\beta H_j}/Z_j$. Initially sample $x_0\sim\mu_0$; at step $j$ quench from $H_{j-1}$ to $H_j$ at $x_{j-1}$, then apply a Markov kernel $M_j$ with $\mu_j M_j=\mu_j$. Define
\begin{equation}
W(\omega)=\sum_{j=1}^m [H_j(x_{j-1})-H_{j-1}(x_{j-1})].
\end{equation}
\begin{theorem}[Isothermal work and reverse protocol]\label{thm:protocol}
Writing $\Delta\mathcal F=-\beta^{-1}\log(Z_m/Z_0)$, one has $\E_F e^{-\beta W}=e^{-\beta\Delta\mathcal F}$. A reverse protocol starts at $\mu_m$, applies $M_j^*(y,x)=\mu_j(x)M_j(x,y)/\mu_j(y)$ and then reverses the quench, in decreasing order of $j$. Its work is $-W$ on a reversed forward path. On the common path support,
\begin{equation}\label{eq:crooks}
 \frac{P_F(\omega)}{P_R(\omega^{\rm rev})}=e^{\beta(W(\omega)-\Delta\mathcal F)}.
\end{equation}
The mean dissipated work times $\beta$ is the relative entropy of the forward law to the time-reversed reverse law and is nonnegative.
\end{theorem}
\begin{proof}
The adjoint $M_j^*$ is nonnegative, and stationarity gives
\[
 \sum_xM_j^*(y,x)=\frac{\sum_x\mu_j(x)M_j(x,y)}{\mu_j(y)}=1.
\]
For a forward path $\omega=(x_0,\ldots,x_m)$ and its reversal,
\begin{align*}
P_F(\omega)&=\mu_0(x_0)\prod_{j=1}^m M_j(x_{j-1},x_j),\\
P_R(\omega^{\rm rev})&=\mu_m(x_m)\prod_{j=1}^m M_j^*(x_j,x_{j-1}).
\end{align*}
Because all $\mu_j$ are positive, each forward edge has positive weight exactly when its adjoint reverse edge does. On common support,
\begin{align*}
 \log\frac{P_F}{P_R^{\rm rev}}
 &=\log\mu_0(x_0)-\log\mu_m(x_m)\\
 &\quad+\sum_{j=1}^m[\log\mu_j(x_j)-\log\mu_j(x_{j-1})]\displaybreak[3]\\
 &=\log(Z_m/Z_0)-\beta H_0(x_0)+\beta H_m(x_m)\\
 &\quad+\beta\sum_{j=1}^m[H_j(x_{j-1})-H_j(x_j)]\\
 &=\log(Z_m/Z_0)+\beta\sum_{j=1}^m[H_j(x_{j-1})-H_{j-1}(x_{j-1})]\\
 &=\beta(W-\Delta\mathcal F).
\end{align*}
The reverse quench after the adjoint move is evaluated at $x_{j-1}$ and therefore contributes $H_{j-1}(x_{j-1})-H_j(x_{j-1})$. Its total equals $-W$. The pathwise relation implies
\begin{align*}
 \E_F e^{-\beta W}&=e^{-\beta\Delta\mathcal F}\sum_\omega P_R(\omega^{\rm rev})=e^{-\beta\Delta\mathcal F},\\
 \KL(P_F\Vert P_R^{\rm rev})&=\beta(\E_F W-\Delta\mathcal F)\ge0,\\
 \Pr_F(W=w)&=\sum_{\omega:W(\omega)=w}e^{\beta(w-\Delta\mathcal F)}P_R(\omega^{\rm rev})\\
 &=e^{\beta(w-\Delta\mathcal F)}\Pr_R(W_R=-w).
\end{align*}
This is the discrete finite-state version of the work relations of \citep{jarzynski} and \citep{crooks}. Detailed balance would make $M_j^*=M_j$, but is not required for this construction.
\end{proof}
\par\smallskip{\small\raggedright\noindent\textit{Lean 4 appendix.} Formal components: actual survivor quench, arbitrary-length invariant-weight induction and one-step adjoint algebra. The path likelihood and dissipation identity are assembled above. G146 \path{actual_survivor_quench}; G153 \path{full_protocol_partition}; G148 \path{adjoint_normalized}; G148 \path{crooks_one_step_crossmul}.\par}

For the arithmetic quench $f_0\to f_1$ at fixed volume, $W=-(f_1-f_0)A$, so $\E_0 D^{\beta(f_1-f_0)}=Z_r(\beta,\beta f_1)/Z_r(\beta,\beta f_0)$. For this quench $\beta(\E W-\Delta\mathcal F)=\KL(\mu_0\Vert\mu_1)$.
The connection between work and relative entropy has a physical precedent in \citep{kawai}. In the present finite ensemble, with $\delta=f_1-f_0$ and $Z_i=Z_r(\beta,\beta f_i)$,
\begin{align*}
 \E_0 e^{-\beta W}&=\sum_w\frac{e^{-\beta(E-f_0A)}}{Z_0}e^{\beta\delta A}=Z_1/Z_0,\\
 \KL(\mu_0\Vert\mu_1)&=\sum_w\mu_0(w)(-\beta\delta A(w)+\log(Z_1/Z_0))\\
 &=\beta(\E W-\Delta\mathcal F).
\end{align*}
Let $L(s)=\log\E_0e^{sA}$. Then $L(0)=0$, $L'(0)=\E_0 A$, $L''(0)=\Var_0(A)$ and $\beta\Delta\mathcal F=-L(\beta\delta)$. Thus
\[
 \beta(\E_0W-\Delta\mathcal F)=L(\beta\delta)-\beta\delta L'(0)=\tfrac12\beta^2\delta^2\Var_0(A)+O(\delta^3).
\]
More generally, write $L_W(s)=\log\E e^{sW}$. When its Taylor series converges at $-\beta$, the work relation gives
\begin{align*}
 \Delta\mathcal F&=-\beta^{-1}L_W(-\beta)=-\beta^{-1}\sum_{j\ge1}\frac{(-\beta)^j}{j!}\kappa_j(W)\\
 &=\E W-\tfrac\beta2\Var(W)+\tfrac{\beta^2}{6}\kappa_3(W)-\cdots.
\end{align*}
For a small change of field we can always use the Taylor expansion to second order. For a quench $\Delta f$, the dissipated work at fixed volume is $\beta(\Delta f)^2\Var(A)/2+O((\Delta f)^3)$. This is the near-equilibrium static response for the finite ensemble.

\subsection{Transitions between steady states and housekeeping entropy}\label{subsec:hatano}
Note that detailed balance is not required in the work theorem. For a stationary but nonreversible kernel, the relation should be understood in terms of the finite-protocol version of the Hatano--Sasa identity \citep{hatano}. To see this in a more general setting take strictly positive stationary laws $\rho_j$ with $\rho_j M_j=\rho_j$, which need not be Gibbs distributions, and let $\phi_j(x)=-\log\rho_j(x)$. Starting at $\rho_0$, let
\begin{align*}
Y(\omega)&=\sum_{j=1}^m[\phi_j(x_{j-1})-\phi_{j-1}(x_{j-1})],\\
 e^{-Y(\omega)}&=\prod_{j=1}^m\frac{\rho_j(x_{j-1})}{\rho_{j-1}(x_{j-1})}.
\end{align*}
For the weighted endpoint mass let $L_0(x)=\rho_0(x)$ and
\begin{align*}
L_j(y)&=\sum_x L_{j-1}(x)\frac{\rho_j(x)}{\rho_{j-1}(x)}M_j(x,y),\\
L_{j-1}=\rho_{j-1}\quad&\Longrightarrow\quad
L_j(y)=\sum_x\rho_j(x)M_j(x,y)=\rho_j(y).
\end{align*}
Induction gives $L_j=\rho_j$ for all $j$. Expanding the recursion over paths and summing endpoints therefore yields
\begin{align*}
 \E_F e^{-Y}&=\sum_y L_m(y)=\sum_y\rho_m(y)=1,\\
 e^{-\E_FY}&\le\E_F e^{-Y}=1\quad\Longrightarrow\quad\E_FY\ge0.
\end{align*}
For $\rho_j=\mu_j$ at common inverse temperature $\beta$,
\begin{align*}
 \phi_j(x)&=\beta H_j(x)+\log Z_j=\beta(H_j(x)-\mathcal F_j),\\
Y&=\beta\sum_{j=1}^m[H_j(x_{j-1})-H_{j-1}(x_{j-1})]
 -\beta\sum_{j=1}^m(\mathcal F_j-\mathcal F_{j-1})\\
 &=\beta(W-\Delta\mathcal F).
\end{align*}
So the work equality of Theorem~\ref{thm:protocol} can also be obtained as an excess relation for a protocol with stationary distributions. What changes for the nonreversible case is the relation between the adjoint reverse process and the process obtained by going through the protocol backwards using the same transition kernels.

To make the distinction quantitative, assume symmetric transition support, $M_j(x,y)>0\Leftrightarrow M_j(y,x)>0$. Write $P_R^{\rm same}$ for the reverse protocol starting at $\mu_m$ and using $M_j$ instead of $M_j^*$ in reverse order. Define the housekeeping functional along a forward path by
\begin{align*}
 \Sigma_{\rm hk}(\omega)&=\sum_{j=1}^m\log\frac{M_j(x_{j-1},x_j)}{M_j^*(x_{j-1},x_j)}\\
 &=\sum_{j=1}^m\log\frac{\mu_j(x_{j-1})M_j(x_{j-1},x_j)}{\mu_j(x_j)M_j(x_j,x_{j-1})}.
\end{align*}
This is the stationary-current contribution. It is related to the distinction between adiabatic and nonadiabatic entropy production of Esposito and Van den Broeck \citep{esposito2010}. If $P_F^*$ is the forward-order protocol with $M_j^*$ replacing $M_j$ and the same initial distribution, its normalization gives
\begin{align*}
 \log(P_F/P_F^*)&=\Sigma_{\rm hk},\\
 \E_F e^{-\Sigma_{\rm hk}}&=\sum_{\omega}P_F^*(\omega)=1,\\
 \E_F\Sigma_{\rm hk}&=\KL(P_F\Vert P_F^*)\ge0.
\end{align*}
The same-kernel reversed path probability is
\[P_R^{\rm same}(\omega^{\rm rev})=\mu_m(x_m)\prod_j M_j(x_j,x_{j-1}).\]
Hence
\begin{align*}
 \log\frac{P_F(\omega)}{P_R^{\rm same}(\omega^{\rm rev})}
 &=\log\frac{P_F(\omega)}{P_R(\omega^{\rm rev})}
 +\sum_j\log\frac{M_j^*(x_j,x_{j-1})}{M_j(x_j,x_{j-1})}\\
 &=\beta(W-\Delta\mathcal F)+\Sigma_{\rm hk}.
\end{align*}
This is a reference-endpoint path likelihood ratio; a total entropy production defined with the actual final forward law would also account for any difference between that law and $\mu_m$. For an undriven stationary chain $W=\Delta\mathcal F=0$, yet
\begin{align*}
 \E_\mu \Sigma_{\rm hk}&=m\sum_{x,y}\mu(x)M(x,y)
 \log\frac{\mu(x)M(x,y)}{\mu(y)M(y,x)}=m\sigma.
\end{align*}
For example, with the nonreversible dynamics of Proposition~\ref{prop:gibbsness} we have $\sigma=\delta\dot S_{\rm prod}>0$. The work relations of Jarzynski and Hatano--Sasa are therefore consistent with stationary entropy production, but are calculations of different quantities. For reversible dynamics, $M_j=M_j^*$, so the housekeeping contribution is identically zero.

\par\smallskip{\small\raggedright\noindent\textit{Lean 4 appendix.} Formal components: invariant-weight induction and adjoint flux. The Hatano--Sasa interpretation and housekeeping split follow from the analytical path calculation above. G153 \path{weightedLaw_eq}; G148 \path{adjoint_flow}.\par}

\subsection{Causal response in a stationary process}

\begin{proposition}[Causal FDT for a chosen Gibbs-preserving dynamics]\label{prop:dynamicfdt}
Let $M_f$ be a differentiable family of finite stochastic matrices preserving $\mu_f\propto e^{-\beta(E-fA)}$. At stationary $\mu_f$, perturb only the first transition to $M_{f+\epsilon}$, then apply $M_f$ for $n-1$ transitions. For a field-independent observable $O$, the derivative of the final mean at $\epsilon=0$ is
\begin{equation}\label{eq:dynamicfdt}
R_O(n)=\beta[C_{AO}(n-1)-C_{AO}(n)],\qquad n\ge1,
\end{equation}
where $C_{AO}(n)=\Cov_{\mu_f}(A(X_0),O(X_n))$ for the stationary chain.
\end{proposition}
\begin{proof}
Write $M=M_f$, $\mu=\mu_f$ and use row distributions. Differentiate the stationarity identity and the normalized Gibbs weights:
\begin{align*}
 \mu'M+\mu M'&=\mu',\qquad \mu M'=\mu'(I-M),\\
 \mu'(x)&=\beta(A(x)-\E_\mu A)\mu(x).
\end{align*}
An impulse perturbation of the first transition gives
\begin{align*}
R_O(n)&=\left.\frac{\dd}{\dd\delta}\mu M_{f+\delta}M^{n-1}O\right|_{\delta=0}\\
 &=\mu M'M^{n-1}O=\mu'(M^{n-1}-M^n)O.
\end{align*}
Stationarity implies $\E O(X_n)=\mu O$. In particular
\[
 \mu'M^jO=\beta\sum_{x,y}\mu(x)(A(x)-\E A)M^j(x,y)O(y)=\beta C_{AO}(j).
\]
This proves the impulse formula. For the step response, differentiating each factor of the matrix power gives
\begin{align*}
 \left.\frac{\dd}{\dd\delta}\mu M_{f+\delta}^nO\right|_{\delta=0}
 &=\sum_{j=0}^{n-1}\mu M^jM'M^{n-1-j}O\\
 &=\sum_{i=0}^{n-1}\mu'(M^i-M^{i+1})O\\
 &=\beta(C_{AO}(0)-C_{AO}(n)).
\end{align*}
If $C_{AO}(n)\to0$, the limit is $\beta\Cov(A,O)$. For the refresh example put $\Pi(x,y)=\mu(y)$; $\Pi^2=\Pi$, $\Pi(I-\Pi)=0=(I-\Pi)\Pi$. Therefore $M=\Pi+(1-p)(I-\Pi)$ and
\[
M^n=\Pi+(1-p)^n(I-\Pi),\qquad C_{AO}(n)=(1-p)^n\Cov(A,O).
\]
Moreover $\mu(x)M(x,y)=(1-p)\mu(x)\mathbf1_{x=y}+p\mu(x)\mu(y)$ is symmetric in $x,y$. The refresh kernel is reversible. The derivation of \eqref{eq:dynamicfdt} uses stationarity and differentiability alone and thus also applies to the locally differentiable nonreversible family constructed after Proposition~\ref{prop:gibbsness}. Its correlations depend on the chosen fluxes and are measured in auxiliary Markov time. For broader Markov response theory see \citep{baiesi}.
\end{proof}
\par\smallskip{\small\raggedright\noindent\textit{Lean 4 appendix.} Formal component: response telescoping. The differentiable stationarity identity and causal response are derived above. G154 \path{response_telescopes}.\par}

\subsection{Composition with hard arithmetic compatibility}\label{subsec:hardwork}
Fix positive lengths $r,s$. Let $X=\Om_r\times V_s$, where $V_s$ is a finite set of length-$s$ valuation words containing every suffix of $\Om_{r+s}$ (e.g., all positive compositions with sum at most $\lfloor\kappa(r+s)\rfloor-r$). Let $C=\{(u,v):uv\in\Om_{r+s}\}$. For an additional compatibility guard, the final partition is taken over the correspondingly restricted set. For the displayed survivor partition, concatenation is a bijection from $C$ to $\Om_{r+s}$. Set $H_0(u,v)=\mathcal H_f(u)+\mathcal H_f(v)$, $H_1(u,v)=\mathcal H_f(uv)$ on $C$, and $Z_0=Z_r Z_{V_s}$, $Z_1=Z_{r+s}$. Write $p_0=e^{-\beta H_0}/Z_0$ on $X$, and $p_1=e^{-\beta H_1}/Z_1$ on $C$ with $p_1=0$ on $X\setminus C$; assume $C$ nonempty. Define $W=\mathcal I_f$ on $C$ and $W=+\infty$ outside, and $W_R=-\mathcal I_f$ on $C$ for the reverse quench. With $c=p_0(C)>0$ and $\Delta\mathcal F=-\Theta\log(Z_1/Z_0)$ we obtain a pair of identities that differ in normalization.
\begin{theorem}[Compatibility-corrected arithmetic work]\label{thm:hardwork}
\begin{align}
 \E_0[\mathbf1_C e^{-\beta\mathcal I_f}]&=e^{-\beta\Delta\mathcal F},\label{eq:hardforward}\\
 \E_1[e^{-\beta(W_R+\Delta\mathcal F)}]&=c,\label{eq:hardreverse}\\
 \frac{p_0(x)}{p_1(x)}&=e^{\beta(\mathcal I_f(x)-\Delta\mathcal F)},\quad x\in C.\label{eq:hardcrooks}
\end{align}
If $\widehat p_0=p_0(\cdot\mid C)$, the exact free-energy decomposition is
\begin{align}
 \Delta\mathcal F&=-\Theta\log c+\E_{\widehat p_0}\mathcal I_f-\Theta\KL(\widehat p_0\Vert p_1),\label{eq:selectioncost}\\
 \Theta\KL(p_1\Vert p_0)&=\Delta\mathcal F-\E_1\mathcal I_f.
\end{align}
In particular $\E_1\mathcal I_f\le\Delta\mathcal F\le\E_{\widehat p_0}\mathcal I_f-\Theta\log c$.
\end{theorem}
\begin{proof}
Since $H_1=H_0+\mathcal I_f$ on $C$,
\begin{align*}
 \E_0[\mathbf1_Ce^{-\beta\mathcal I_f}]&=Z_0^{-1}\sum_{x\in C}e^{-\beta H_0(x)}e^{-\beta\mathcal I_f(x)}\\
 &=Z_1/Z_0=e^{-\beta\Delta\mathcal F},\\
 \frac{p_0(x)}{p_1(x)}&=\frac{Z_1}{Z_0}e^{\beta(H_1(x)-H_0(x))}=e^{\beta(\mathcal I_f(x)-\Delta\mathcal F)},\quad x\in C,\\
 \E_1 e^{-\beta(W_R+\Delta\mathcal F)}&=\sum_{x\in C}p_1(x)e^{\beta(\mathcal I_f(x)-\Delta\mathcal F)}\\
 &=\sum_{x\in C}p_0(x)=c.
\end{align*}
On $C$, $\widehat p_0=p_0/c$, so
\begin{align*}
 \KL(\widehat p_0\Vert p_1)&=\sum_{x\in C}\widehat p_0(x)[\beta(\mathcal I_f(x)-\Delta\mathcal F)-\log c]\\
 &=\beta(\E_{\widehat p_0}\mathcal I_f-\Delta\mathcal F)-\log c,\\
 \KL(p_1\Vert p_0)&=\sum_{x\in C}p_1(x)\beta(\Delta\mathcal F-\mathcal I_f(x))\\
 &=\beta(\Delta\mathcal F-\E_1\mathcal I_f).
\end{align*}
Rearrangement and $\Theta=1/\beta>0$ give both equalities and both inequalities. For each finite work value $w$,
\[
 \Pr_0(W=w)=e^{\beta(w-\Delta\mathcal F)}\Pr_1(W_R=-w).
\]
Summing the complementary support gives $\Pr_0(W=+\infty)=1-c$. If $c<1$, the unconditioned forward mean work is infinite. For a finite penalty $L$ on $X\setminus C$, $Z_{1,L}=Z_1+\sum_{x\notin C}e^{-\beta(H_0(x)+L)}\to Z_1$ and the finite penalty Gibbs law tends to $p_1$. The reverse exponential average in the limiting law is $c$, not the finite-penalty value one, because the exponential on excluded states is not uniformly bounded. This is the support-mismatch correction studied in \citep{murashita}.
\end{proof}
\par\smallskip{\small\raggedright\noindent\textit{Lean 4 appendix.} Formal components: guarded forward and reverse sums and compatibility mass. The logarithmic free-energy decomposition is derived above. G147 \path{forward_guarded}; G147 \path{reverse_guarded}; G147 \path{compatibility_mass_le_one}.\par}

Here the forward weight is explicitly $\mathbf1_C(D_{uv}/(D_uD_v))^{t}$. The reverse deficit $1-c$ measures the excluded mass of the reference product law. The suffix reference determines $Z_0,c$ and the work statistics. In the example of Section~\ref{sec:rg}, restricting both factors to $\{(1,1,2),(1,2,1)\}$ gives $c=1$ and $Z_1/Z_0=\tfrac12 11^{-t}+\tfrac12(43/11)^t$ for the restricted four composites. The ratio refers to this four-composite ensemble.

\begin{figure}[!htb]
\centering\includegraphics[width=\textwidth]{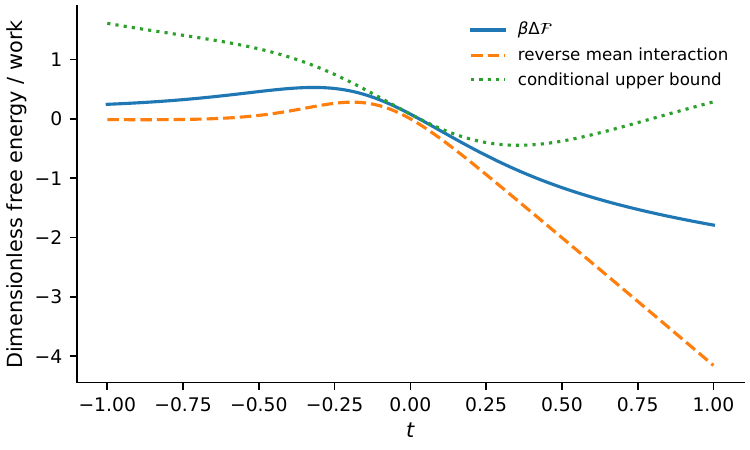}
\caption{Compatibility-corrected free energy and its two interaction-work bounds, for $\beta=2$ and blocks $r=s=4$. The reference consists of all pairs from $\Omega_4$ and all positive four-letter suffixes of sum at most eight. Of 490 pairs, 173 are compatible. The curves use the exact denominator calculations and numerical Gibbs sums of Theorem~\ref{thm:hardwork}.}\label{fig:guarded_work}
\end{figure}

Figure~\ref{fig:guarded_work} evaluates the hard-compatibility work identities on complete finite block supports.

For this same guarded ensemble, the compatible probabilities at $t=-1,0,1$ are approximately $0.99407$, $0.92405$, and $0.75516$, respectively. The excluded masses are $1-c$, and by \eqref{eq:hardreverse} the reverse exponential work average equals $c$. The values are recorded in the guarded-work data; they depend on the chosen reference and do not measure entropy production in native integer time.

\subsection{Exact reverse splitting and hidden path entropy}
A coarse state $R=\pi(x)$ can merge compatible histories. For a nonempty fiber define $H_{\rm eff}(R)=-\Theta\log\sum_{x:\pi(x)=R}e^{-\beta H_1(x)}$, restricting the sum to $C$. Thus the marginal $p_{1,R}$ is exactly Gibbs at $H_{\rm eff}$, with the same partition $Z_1$. The reverse splitting kernel $B(R,x)=p_1(x\mid R)$ on its fibers reconstructs $p_1$ from its marginal. If $\widetilde B(R,\cdot)$ is a probability law supported on the compatible fiber $\{x\in C:\pi(x)=R\}$ and is positive wherever $B(R,\cdot)$ is positive, then
\begin{equation}\label{eq:splitKL}
 \KL(p_1\Vert q_R\widetilde B)=\KL(p_{1,R}\Vert q_R)+\E_{p_{1,R}}\KL(B(R,\cdot)\Vert\widetilde B(R,\cdot)),
\end{equation}
provided $q_R$ dominates $p_{1,R}$. To obtain this expression we factor the likelihood ratio in each of the fibers. The additional term measures the cost of using an approximate conditional law to reconstruct the fine distribution.
Indeed $p_{1,R}(R)=e^{-\beta H_{\rm eff}(R)}/Z_1$ and $\sum_R e^{-\beta H_{\rm eff}(R)}=Z_1$. For each $x$ in fiber $R$, $p_{1,R}(R)B(R,x)=p_1(x)$; summing over $R$ reconstructs $p_1$. Also
\begin{align*}
 \log\frac{p_1(x)}{q_R(R)\widetilde B(R,x)}&=\log\frac{p_{1,R}(R)}{q_R(R)}+\log\frac{B(R,x)}{\widetilde B(R,x)},\\
 \sum_x p_1(x)\log\frac{p_1(x)}{q_R(R)\widetilde B(R,x)}
 &=\sum_R p_{1,R}(R)\log\frac{p_{1,R}(R)}{q_R(R)}\\
 &\quad+\sum_Rp_{1,R}(R)\sum_{x\in R}B(R,x)\log\frac{B(R,x)}{\widetilde B(R,x)}.
\end{align*}
Repeated compatible splittings obey the analogous path relative-entropy chain rule. The reverse kernel retains the reference-dependent conditional information required for reconstruction, as illustrated by the future-observable counterexample in Section~\ref{sec:info}.

For full-support forward and reversed path laws $P,Q$ (or identical supports), define $\Sigma=\log(P/Q)$ and a coarse path record $Y=\pi(\omega)$. Its resolved entropy production is $\Sigma_Y=\log(P_Y/Q_Y)$. Then
\begin{equation}\label{eq:coarsecrooks}
 e^{-\Sigma_Y}=\E_P[e^{-\Sigma}\mid Y],\qquad
 \E_P\Sigma-\E_{P_Y}\Sigma_Y=\E_{P_Y}\KL(P(\cdot\mid Y)\Vert Q(\cdot\mid Y)).
\end{equation}
The first identity follows by summing the likelihood ratio over each fiber, and the second by the relative entropy chain rule.
Explicitly, for $P_Y(y)>0$,
\[
 \E_P[e^{-\Sigma}\mid Y=y]=\sum_{\omega:\pi(\omega)=y}\frac{P(\omega)}{P_Y(y)}\frac{Q(\omega)}{P(\omega)}=\frac{Q_Y(y)}{P_Y(y)}=e^{-\Sigma_Y(y)}.
\]
And
\begin{align*}
 \Sigma(\omega)-\Sigma_Y(y)&=\log\frac{P(\omega\mid y)}{Q(\omega\mid y)},\\
 \E_P[\Sigma-\Sigma_Y]&=\sum_y P_Y(y)\sum_{\omega\in y}P(\omega\mid y)\log\frac{P(\omega\mid y)}{Q(\omega\mid y)}\ge0.
\end{align*}
The loss of resolved dissipation upon coarse-graining has a physical precedent in \citep{gomezmarin}.
Thus the coarse path observable need not equal the conditional mean work; the omitted conditional likelihood fluctuations account exactly for the lost mean dissipation. For the hard-compatibility quench use the conditioned forward law and its matching reverse law in this identity; account separately for the selection cost in \eqref{eq:selectioncost}. This gives the path-space second law for the specified pair of laws and its coarse projection.

\par\smallskip{\small\raggedright\noindent\textit{Lean 4 appendix.} Formal component: finite resolved likelihood ratio; the conditional path entropy calculation is analytical. G154 \path{resolved_ratio}.\par}

\subsection{Changing horizon and sequential work}\label{subsec:growthwork}
For $j\ge1$ write $b_j(w)=2^{-\beta K_w}D_w^t$. For growth from $r$ to $R>r$, sample $w_r\sim b_r/Z_r$. At each live prefix choose a child with probability $p_j(a\mid w)>0$ for every admissible child; send prefixes without children to an absorbing cemetery with zero final weight. Proposals may also allocate mass to killing; all live extensions of positive target weight must have positive proposal probability. On surviving paths set
\[
 \beta W_j=\beta ha-t\log(D_{wa}/D_w)+\log p_j(a\mid w).
\]
Set the cumulative exponential work to zero on killed paths. Then
\begin{equation}\label{eq:growthjarz}
 \E\exp(-\beta W_{r:R})=Z_R/Z_r.
\end{equation}
Indeed the product of incremental factors is $b_R(w_R)/(b_r(w_r)\prod p_j)$; multiplying by the proposal path probability leaves $b_R(w_R)/Z_r$. Every final word has a unique prefix path in the tree, so summing gives the claim.
In symbols, on a live path $\omega$,
\begin{align*}
 e^{-\beta W_j}&=\frac{b_{j+1}(w_{j+1})}{b_j(w_j)p_j(a\mid w_j)},\\
P_0(\omega)e^{-\beta\sum_j W_j}&=\frac{b_r(w_r)}{Z_r}\prod_{j=r}^{R-1}p_j(a\mid w_j)\prod_{j=r}^{R-1}\frac{b_{j+1}(w_{j+1})}{b_j(w_j)p_j(a\mid w_j)}\\
 &=b_R(w_R)/Z_r,\\
 \E_0 e^{-\beta W_{r:R}}&=\sum_{w_R\in\Om_R} b_R(w_R)/Z_r=Z_R/Z_r.
\end{align*}
If there is a finite reverse branching multiplicity, one must specify a normalized reverse kernel and incorporate its probability in the weight; simply counting each history once is valid here because the word tree has unique prefixes. This is sequential importance sampling, related to annealed importance sampling and sequential Monte Carlo \citep{neal}. For the general sequential Monte Carlo construction see \citep{delmoral}. The proposal term accounts for the sampling law; the variance is calculated below.

In fact the exact relative variance of the normalized estimator is
\[\chi^2(P_1\Vert P_0)=\sum_{\omega:P_0(\omega)>0}\frac{P_1(\omega)^2}{P_0(\omega)}-1,\]
where $P_0$ is the growth proposal (including killed paths) and $P_1$ is the final Gibbs law lifted to unique live paths, with zero mass on killed paths. This follows by squaring its likelihood ratio.
Namely, $L(\omega)=(Z_r/Z_R)e^{-\beta W_{r:R}}=P_1(\omega)/P_0(\omega)$ on $P_0$-support (zero on killed paths), so
\[
 \E_0 L=1,\qquad \Var_0 L=\E_0 L^2-1=\sum_{\omega:P_0(\omega)>0}\frac{P_1(\omega)^2}{P_0(\omega)}-1.
\]
If the initial and conditional proposal laws are those of $P_1$, then $P_0=P_1$ and $L=1$ almost surely. The needed initial law is proportional to the sum of terminal weights over all its descendants.
The zero-variance proposal uses initial marginal induced by $P_1$ and its exact conditional transition probabilities; these require future partition sums and are not a computational shortcut.

\par\smallskip{\small\raggedright\noindent\textit{Lean 4 appendix.} Formal components: incremental weight cancellation, two-step growth and final path summation; the full tree identity is derived above. G149 \path{growth_cancel}; G149 \path{growth_two_step}; G149 \path{final_path_sum}.\par}

\subsection{Critical work fluctuations and phase equilibrium}
We can now go back to the two-phase limit in Section~\ref{sec:fdt} to understand what the critical fluctuations imply for the work calculation. Keeping $\beta$ fixed, start at the balanced field $t_r$ and quench to $t_r+x/r$. The bounded variable $\beta W=-x\log D/r$ has limiting distribution $\tfrac12\delta_0+\tfrac12\delta_{-gx}$. From weak convergence, and since the supports are uniformly bounded, we get
\begin{equation}\label{eq:workscale}
 \beta\Delta\mathcal F_r\to-\log\frac{1+e^{gx}}2,\qquad
 \beta(\E W-\Delta\mathcal F_r)\to\log\cosh(gx/2).
\end{equation}
The exact quench work and its mean satisfy $\beta\E W=-x\E A_r\to-gx/2$. The exponential average satisfies $\E e^{-\beta W}=\E e^{xA_r}\to(1+e^{gx})/2$. Hence
\begin{align*}
 \beta(\E W-\Delta\mathcal F_r)&=-x\E A_r+\log\E e^{xA_r}\\
 &\longrightarrow -gx/2+\log((1+e^{gx})/2)\\
 &=\log\cosh(gx/2).
\end{align*}
The latter is quadratic only for small $x$; it retains the non-Gaussian cumulants at larger quenches. This is the finite-size scaling of the two-phase work distribution.

\begin{figure}[!htb]
\centering\includegraphics[width=\textwidth]{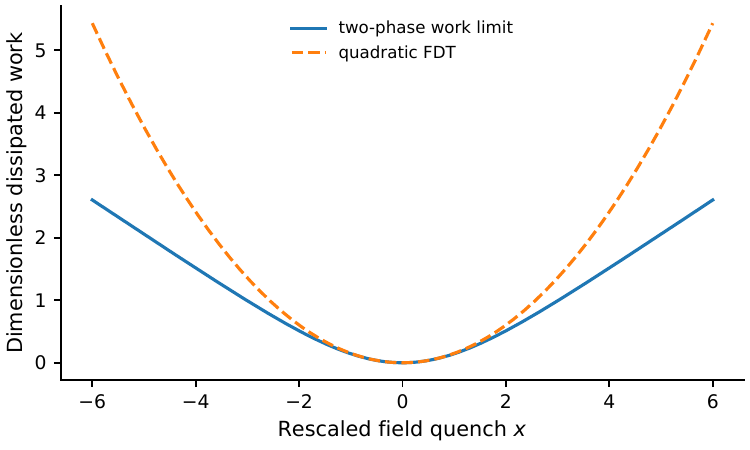}
\caption{Analytical critical dissipated-work limit $\log\cosh(gx/2)$ versus the quadratic approximation $g^2x^2/8$. The curves come from the limiting two-phase law in \eqref{eq:workscale}; no nonequilibrium simulation or empirical fit is used.}\label{fig:critical_work}
\end{figure}

Figure~\ref{fig:critical_work} displays where the quadratic fluctuation approximation ceases to represent the full work identity.

In the canonical field coordinates $(\Theta,f)$ the coexistence line is $f_c=\Theta t_c(1/\Theta)$. The frozen and fluid limiting entropy densities are respectively $0$ and $s(k_*)$, from the differentiable pressure branches and their first derivatives (or from $S=\log Z+\beta U$ on either side). The latent heat per site at coexistence is
\begin{equation}\label{eq:latent}
 \mathcal L=\Theta s(k_*)=h(k_*-1)-f_cg,
 \qquad \frac{\dd f_c}{\dd\Theta}=-\frac{s(k_*)}{g}.
\end{equation}
The two branches have the same free energy on the coexistence line.
For the one-sided phases, $U/r=hk-f a$ and $S/r=P+\beta(hk-fa)$, where $(k,a)=(1,0)$ or $(k_*,g)$. Thus
\begin{align*}
S_{\rm fr}/r&=-\beta h+\beta h=0,\\
S_{\rm fl}/r&=s(k_*)-\beta hk_*+\beta fg+\beta(hk_*-fg)=s(k_*),\\
 0&=\mathcal F_{\rm fl}/r-\mathcal F_{\rm fr}/r=h(k_*-1)-f_cg-\Theta s(k_*).
\end{align*}
Using $\beta=1/\Theta$ and $F'=-hk_*$, differentiate $f_c=\Theta(-\beta h-F(\beta))/g$:
\[
 \frac{\dd f_c}{\dd\Theta}=-\frac{F(\beta)}{g}+\frac{\beta F'(\beta)}{g}=-\frac{s(k_*)}{g}.
\]
This also follows from the equality of the two branch differentials. Differentiating the equality of free energies using \eqref{eq:firstlaw} yields the same Clausius--Clapeyron slope. The latent heat is the internal-energy difference between the one-sided equilibrium branches.

\section{Arithmetic packing and reconstruction}\label{sec:packing}
In the pressure calculation we were primarily concerned with the contribution of histories to a partition function. We now ask a related arithmetic question. How many distinct histories can there be in a given sector of the denominator? The bounds in this section are obtained separately from the centered cyclic deletion argument.

\begin{theorem}[Pairwise packing]\label{thm:pair}
Fix two distinct prefix words $u_1,u_2$ of the same length and valuation sum, with respective numerators $C_1,C_2$ and common $A,B$. Append the same continuation $v$ with coefficients $a,b,c$. Write $G=|aA-bB|$ and $D_i=D_{u_iv}$. Then
\begin{equation}
D_1D_2\ge\frac{G}{\gcd(G,C_1-C_2)}\ge\frac{G}{|C_1-C_2|}.
\end{equation}
\end{theorem}
\begin{proof}
Let $C_i'=aC_i+Bc$ and $d_i=\gcd(G,C_i')$. For $e=\gcd(d_1,d_2)$,
\[
 e\mid G,\qquad e\mid (C_1'-C_2')=a(C_1-C_2).
\]
Since $\gcd(a,G)=1$, $e\mid C_1-C_2$. Thus $e\le\gcd(G,C_1-C_2)$. Also $d_1,d_2\mid G$ implies $\operatorname{lcm}(d_1,d_2)\mid G$. Using $d_1d_2=e\operatorname{lcm}(d_1,d_2)$, we obtain
\begin{align*}
 d_1d_2&\le G\gcd(G,C_1-C_2),\\
D_1D_2&=G^2/(d_1d_2)\ge G/\gcd(G,C_1-C_2)\\
 &\ge G/|C_1-C_2|.
\end{align*}
Lemma~\ref{lem:inject} ensures $C_1-C_2\ne0$, so the last division is valid.
\end{proof}
\par\smallskip{\small\raggedright\noindent\textit{Lean 4 appendix.} Formal components: common divisor difference and denominator product bounds with explicit coprimality premises. G116 \path{common_divisor_difference}; G116 \path{denominator_product}; G116 \path{actual_denominator_product}.\par}

If all denominators are at most $Q$, adjacent sorted numerators must differ by at least $G/Q^2$. In an interval of width $W$, their number is at most $1+WQ^2/G$.

\begin{theorem}[Divisor-fiber packing]\label{thm:linear}
For the same fixed multiplicative coefficients and common continuation, the number $M(Q)$ of distinct initial numerators in an interval of width $W$ whose composite denominator is at most $Q$ obeys
\begin{equation}\label{eq:pack}
M(Q)\le\min\{1+WQ^2/G,\;\tau(G)(1+WQ/G)\}.
\end{equation}
\end{theorem}
\begin{proof}
For a fixed $D\mid G$, put $d=G/D$. Since $d\mid aC_i+Bc$ and $a$ is invertible modulo $d$, all admissible $C_i$ lie in the same residue class modulo $d$. For $M_D\ge1$ distinct numerators ordered as $c_1<\cdots<c_{M_D}$ in an interval of width $W$,
\[
W\ge c_{M_D}-c_1=\sum_{i=1}^{M_D-1}(c_{i+1}-c_i)\ge (M_D-1)d.
\]
Thus $M_D\le1+\lfloor WD/G\rfloor$ (also true for $M_D=0$). Summing,
\[
M(Q)=\sum_{D\mid G,\ D\le Q}M_D\le\tau(G)(1+WQ/G).
\]
Independently, for any two distinct numerators of denominator at most $Q$, Theorem~\ref{thm:pair} gives $|C_i-C_j|\ge G/(D_iD_j)\ge G/Q^2$. Ordering the union as above gives $(M(Q)-1)G/Q^2\le W$ and $M(Q)\le1+\lfloor WQ^2/G\rfloor$. Taking the minimum proves the two claimed bounds.
\end{proof}
\par\smallskip{\small\raggedright\noindent\textit{Lean 4 appendix.} Formal components: affine bucket spacing, linear counting and divisor-fiber aggregation. G120 \path{affine_bucket_spacing}; G121 \path{linear_count}; G122 \path{uniform_fiber_bound}.\par}

For a survivor prefix of length $s$ the identity
\begin{equation}\label{eq:normC}
C_u/3^s=\tfrac13\sum_{j=0}^{s-1} e^{-H_j}
\end{equation}
implies $W\le (s/3)3^s$. For full survivor words of length $r=s+\ell$, fixed total valuation sum and fixed suffix $v$ of length $\ell$, Eq.~\eqref{eq:pack} thus bounds the number of admissible prefixes. With $Q=e^{\alpha r}$, $\ell/r\to\lambda$ and Lemma~\ref{lem:gap}, this yields
\begin{equation}\label{eq:condent}
 \limsup_{r\to\infty}r^{-1}\log\max(1,M(Q))\le [\alpha-\lambda g]_+.
\end{equation}
This bound pertains to one continuation class. The earlier quadratic bound implies eventual uniqueness in a nonempty class when $2\alpha<\lambda g$, whereas the linear bound implies only subexponential multiplicity for $\alpha<\lambda g$.

Summing over suffixes gives an exact global counting inequality. For $s,\ell\ge1$ and fixed full valuation sum $K$, put $G=3^r-2^K$ and let $\mathcal B_s$ be the right-hand side of \eqref{eq:pack} with $W=s3^s/3$. Then
\begin{equation}\label{eq:globalcount}
N_{r,K}(Q)\le\sum_{j=s}^{K-\ell}\binom{K-j-1}{\ell-1}
 \min\left\{\binom{j-1}{s-1},\mathcal B_s\right\},
\end{equation}
where $N_{r,K}(Q)=\#\{w\in\Om_{r,K}:D_w\le Q\}$. Each term counts all suffix compositions, not just suffixes surviving independently.
At each fixed prefix sum $j$, the suffix has length $\ell$ and sum $K-j$. There are $\binom{K-j-1}{\ell-1}$ possible suffixes. For each one the number of admissible prefixes is no more than both $\binom{j-1}{s-1}$ and $\mathcal B_s$; summing this product over $j$ gives \eqref{eq:globalcount}.
A suffix may consume growth stored in the prefix.

\subsection{The reverse bound and correlated entropy}
If the prefix $u$ of length $s$ and valuation sum $j$ is fixed, the unknown suffix contribution in $C_{uv}$ is $2^j C_v$. This multiplier is coprime to $G$. Full survival implies $H_{s+i}-H_s\ge-H_s$ and hence
\begin{equation}\label{eq:sufbudget}
C_v\le\frac{\ell}{3}\frac{3^r}{2^j}.
\end{equation}
Indeed with suffix prefix exponents $K_i(v)=K_{s+i}-j$,
\begin{align*}
C_v/3^\ell&=\tfrac13\sum_{i=0}^{\ell-1}\exp(h(K_{s+i}-j)-ig)\\
 &=\tfrac13\sum_{i=0}^{\ell-1}e^{H_s-H_{s+i}}\le(\ell/3)e^{H_s}\\
 &=(\ell/3)3^s/2^j.
\end{align*}
The proof of Theorem~\ref{thm:linear} now gives at most
\begin{equation}
 \tau(G)\left(1+\frac{\ell Q3^r}{3G2^j}\right)
\end{equation}
suffixes per prefix. Thus, for $Q=e^{\alpha r}$ with $\alpha\ge0$, along sequences with $\ell/r\to\lambda$ and $j/r\to\xi$, the two conditional entropy densities of any probability law supported on the survivor sector of fixed $r,K,s,j$ and $D_w\le Q$ satisfy
\begin{align}
 \limsup r^{-1} S(U\mid V)&\le[\alpha-\lambda g]_+,\\
 \limsup r^{-1} S(V\mid U)&\le[\alpha-\xi h]_+.
\end{align}
Here conditional entropy is bounded by the expected log support size.
For example the conditional prefix count is at most $\tau(G)(1+WQ/G)$ with $W\le s3^s/3$. Taking logarithms,
\begin{align*}
 \log M(Q)&\le\log\tau(G)+\log\bigl(1+(s/3)e^{\alpha r-\ell g+L_{r,K}}\bigr),\\
 \limsup r^{-1}\log\max(1,M(Q))&\le[\alpha-\lambda g]_+.
\end{align*}
The last line uses $\max(0,x)\le\log(1+e^x)\le\log2+\max(0,x)$ and the uniform logarithmic gap. The quadratic spacing bound uses $2\alpha$ in the same exponent and implies $WQ^2/G\to0$ if $2\alpha<\lambda g$. For the reverse count replace $\ell g$ by $jh$, and $s/3$ by $\ell/3$. For any conditional law $p_v$ supported on at most $M_v$ prefixes, $0\le\KL(p_v\Vert\mathrm{Unif}(M_v))=\log M_v-S(p_v)$, so
\[
S(U\mid V)=\sum_v p(v) S(p_v)\le\sum_vp(v)\log M_v\le\log\max_v M_v.
\]
The same calculation with $U,V$ exchanged proves the other entropy inequality.
The bounds are uniform for the admissible choices of the block that we condition on. We have the exact entropy identity $S(U,V)=S(V)+S(U\mid V)$. Does a small conditional entropy imply that the joint entropy is small? Consider the case where $V=U$ is uniform over $M$ possibilities. The two conditional entropies are zero but the joint entropy is $\log M$. In fact, if the marginal entropies are extensive and the conditional entropies are subextensive, the mutual information has to be extensive. So, the fact that we can reconstruct one block given the other does not by itself imply contraction of the entropy.

\subsection{An adaptive stopping code}
\begin{theorem}[Stopping-code injection]\label{thm:stop}
Let $r,K$ be fixed admissible parameters, $Q\ge1$ and choose a positive integer $J$ with $3G2^J>rQ3^r$. A survivor word with $D_w\le Q$ is uniquely specified by its reduced denominator, its prefix strictly before the first crossing of $K_s\ge J$, and the crossing valuation. If no crossing occurs, retain the whole word and a terminal sentinel. In particular,
\begin{equation}\label{eq:stop}
N_{r,K}(Q)\le \tau(G)(K+1)P(J),
\end{equation}
where $P(J)$ counts survivor prefixes of total valuation less than $J$, including the empty prefix.
\end{theorem}
\begin{proof}
For a crossing record, the pre-crossing word and $a_\star$ specify $u$ with sum $j\ge J$. Its length $s$ and the full parameters fix $\ell=r-s$ and $K_v=K-j$. For any two completions in the record, equality of denominator $D$ means $d=G/D$ divides both $C_{uv_i}$. Subtracting the affine formulas gives
\[
 d\mid2^j(C_{v_1}-C_{v_2})\quad\Longrightarrow\quad d\mid(C_{v_1}-C_{v_2}),
\]
using $\gcd(2^j,d)=1$. By \eqref{eq:sufbudget} and the stopping condition,
\begin{align*}
 |C_{v_1}-C_{v_2}|&\le\ell3^r/(3\cdot2^j)\le r3^r/(3\cdot2^J)\\
 &<G/Q\le G/D=d.
\end{align*}
An integer multiple of $d$ with absolute value less than $d$ is zero. Hence $C_{v_1}=C_{v_2}$, and their fixed length and sum imply equality by Lemma~\ref{lem:inject}. An empty suffix is unique already. In the no-crossing case the retained word has sum $K<J$ and is itself a counted prefix; the sentinel distinguishes it from a crossing record. There are at most $\tau(G)$ denominator labels, $P(J)$ retained prefixes and $K+1$ crossing/sentinel labels, so injectivity gives \eqref{eq:stop}.
\end{proof}
\par\smallskip{\small\raggedright\noindent\textit{Lean 4 appendix.} Formal components: unique reverse fiber, stopping budget and code cardinality; the word-level injection is assembled above. G127 \path{unique_reverse}; G127 \path{stop_budget}; G129 \path{code_card}; G129 \path{prefix_count}.\par}

Let $p=h/g>1/2$ and $\mathcal H(p)=-p\log p-(1-p)\log(1-p)$. For a prefix of total valuation $j>0$, its length $s$ must obey $s\ge pj$. The count $\binom{j-1}{s-1}\le\binom{j}{s}\le e^{j\mathcal H(s/j)}\le e^{j\mathcal H(p)}$ by monotonicity of binary entropy on $[1/2,1]$. Hence $P(J)\le1+J^2e^{J\mathcal H(p)}$.
The binomial inequality follows by taking the $s$th term of $(x+(1-x))^j=1$ at $x=s/j$, giving $\binom js x^s(1-x)^{j-s}\le1$; the endpoint $s=j$ has value one. Since $\mathcal H'(x)=\log((1-x)/x)\le0$ for $x\ge1/2$, every such count is at most $e^{j\mathcal H(p)}$. Hence
\[
P(J)\le1+\sum_{j=1}^{J-1}\sum_{s=\lceil pj\rceil}^{j}e^{j\mathcal H(p)}\le1+J^2e^{J\mathcal H(p)}.
\]
For $Q=e^{\alpha r}$ with $\alpha\ge0$, the minimal positive integer $J$ satisfying the stopping criterion is at most $\alpha r/h+O(\log(r+1))$ by Lemma~\ref{lem:gap}. Thus
\begin{equation}\label{eq:stopentropy}
 \limsup_{r\to\infty}\frac{\log\max(1,N_{r,K}(e^{\alpha r}))}{r}
 \le \frac{\mathcal H(h/g)}{h}\alpha,
\end{equation}
uniformly along admissible sequences $K=K(r)$. The coefficient is about $0.950$; summing over the polynomial number of $K$ preserves this bound. It is weaker than the sector-dependent theorem \eqref{eq:env} in some regimes and gives a different, one-ended reconstruction mechanism. It does give an independent global counting result rather than a bound at fixed continuation.

For the stopping threshold, take $J=\max(1,\lfloor h^{-1}\log(rQ3^r/(3G))\rfloor+1)$; this makes the strict inequality hold. Since $\log Q=\alpha r$ and $\log(3^r/G)=L_{r,K}$,
\begin{align*}
J&\le1+\max\{0,(\alpha r+L_{r,K}+\log(r/3))/h\}\\
 &\le\alpha r/h+O(\log(r+1)),\\
 \log\max(1,N_{r,K}(Q))&\le\log\tau(G)+\log(K+1)+\log(1+J^2e^{J\mathcal H(p)})\\
 &\le J\mathcal H(p)+o(r).
\end{align*}
This yields \eqref{eq:stopentropy} upon division and taking the upper limit.

For example, for $w=(1,1,2)^5$, $r=15$, $K=20$, $Q=D=11$, the smallest positive integer satisfying the strict threshold of Theorem~\ref{thm:stop} is $J=6$. Since $K_4=5$ and $K_5=6$, the first crossing is $s=5$. This one-ended code differs from the centered backward deletion in Figure~\ref{fig:centered_deletion}.

\subsection{Two-ended reconstruction}
For a survivor word decomposed as $w=uvz$, retain the prefix $u$ of valuation sum $j$ and suffix $z$ of length $\ell$, leaving a middle word $v$ of length $m$. At fixed total length and valuation sum, the unknown term of $C_w$ is $2^j3^\ell C_v$, coprime as a multiplier to $G$. By the same prefix growth argument, $C_v\le m3^{r-\ell}/(3\cdot2^j)$. Consequently the condition
\begin{equation}\label{eq:twoend}
 3G2^j3^\ell>mQ3^r
\end{equation}
ensures at most one middle word per exterior pair and denominator $D\le Q$.
To verify the reconstruction, let $|u|=s$ and let $J_v=K-j-K_z$ be fixed. Applying the composition rule twice yields
\[
C_{uvz}=3^{m+\ell}C_u+2^j3^\ell C_v+2^{j+J_v}C_z.
\]
Since $H_{s+i}\ge0$ for $0\le i<m$, the suffix-budget calculation with $m$ replacing $\ell$ gives $C_v\le(m/3)3^{s+m}/2^j$. Equal full denominators imply $G/D\mid 2^j3^\ell(C_v-C_{v'})$, hence $G/D\mid C_v-C_{v'}$. Under \eqref{eq:twoend},
\[
 |C_v-C_{v'}|\le m3^{r-\ell}/(3\cdot2^j)<G/Q\le G/D.
\]
Thus the difference is zero, and fixed length and sum give $v=v'$ by Lemma~\ref{lem:inject}.
This uses both forward valuation precision and backward length precision.

\section{Integer escape and exceptional histories}\label{sec:escape}
We have thus far calculated the pressure and properties of histories in the ensemble, and studied the arithmetic information that is retained under composition. To say something about the behavior of an individual integer using the denominator, we need a different argument.

\begin{theorem}[Signed reduced-denominator escape]\label{thm:escape}
For a nonreturning exact block from an odd integer $n$ to an odd integer $y$, with reduced fixed point $q=p/D$ as in \eqref{eq:q},
\begin{equation}\label{eq:escapebound}
 2B\mid Dn-p,\qquad |n|\ge\frac{2B}{D}-|q|.
\end{equation}
No multiplicative survival or positivity assumption is needed.
\end{theorem}
\begin{proof}
From $q=C/(B-A)=p/D$, we have $DC=(B-A)p$. Multiplying $By=An+C$ by $D$ gives
\begin{align*}
BDy&=ADn+(B-A)p,\\
B(Dy-p)&=A(Dn-p).
\end{align*}
Because $D,p,y$ are odd, $Dy-p=2z$ for some $z\in\mathbb Z$. Thus $2Bz=A(Dn-p)$. Since $\gcd(A,2B)=1$, $2B\mid Dn-p$. If $Dn-p=0$, the identity forces $Dy-p=0$, hence $y=n$. For a nonreturning block, write $Dn-p=2B\ell$ with $\ell\in\mathbb Z\setminus\{0\}$. The triangle inequality gives
\[
 2B\le2B|\ell|=|Dn-p|\le D|n|+|p|.
\]
Dividing by positive $D$ proves $|n|\ge2B/D-|p|/D=2B/D-|q|$.
\end{proof}
\par\smallskip{\small\raggedright\noindent\textit{Lean 4 appendix.} Formal components: signed defect divisibility and the nonnegative-initial-value escape specialization. The proof above establishes the absolute-value bound for signed initial values. G103 \path{signed_defect_divisible}; G103 \path{word_nonreturn_escape}.\par}

A complementary exact identity for an integer block with endpoints $n,y$ is
\begin{equation}\label{eq:displ}
 d_w=\gcd(G_w,y-n),\qquad D_w |y-n|\ge 2G_w\quad(y\ne n).
\end{equation}
Indeed $C_w=(B_w-A_w)n+B_w(y-n)$ and $B_w$ is coprime to $G_w$. The nonzero displacement is even and divisible by the odd integer $d_w$.
Explicitly,
\begin{align*}
 \gcd(G,C)&=\gcd(G,C-(B-A)n)\\
 &=\gcd(G,B(y-n))=\gcd(G,y-n),\\
 y-n&=2d_w z\quad(z\in\mathbb Z\setminus\{0\}),\\
D_w|y-n|&=2D_w d_w|z|\ge2G_w.
\end{align*}

For survivors, Eq.~\eqref{eq:normC} and Lemma~\ref{lem:gap} imply $|q_w|\le(r/3)e^{L_{r,K}}$. Their full block expands, so no positive integer realization can return.
For a survivor $C_w/3^r=\tfrac13\sum_{j=0}^{r-1}e^{-H_j}\le r/3$ and therefore $|q_w|=C_w/G_w\le(r/3)e^{L_{r,K}}$. Also $T_w(n)-n=((3^r-2^K)n+C_w)/2^K>0$ for $n>0$. If $hK_r-\log D_w\ge r\delta$, then $n\ge2e^{r\delta}-e^{O(\log(r+1))}$ by the gap lemma; the second term is eventually at most $e^{r\delta}$.
Theorem~\ref{thm:escape} therefore implies
\begin{equation}\label{eq:survescape}
 n\ge 2\exp(hK_r-\log D_w)-(r/3)e^{L_{r,K}}.
\end{equation}
If $hK_r/r-\log D_w/r\ge\delta>0$, the smallest positive integer realization grows at least exponentially with length. In particular, the frozen low-denominator sector cannot contain a fixed positive integer realizing arbitrarily long multiplicative-survivor prefixes. This is a pointwise restriction, not a consequence of a vanishing Gibbs probability.

\begin{theorem}[Necessary condition for divergence]\label{thm:div}
If a positive accelerated Collatz orbit $x_j$ tends to infinity, then for its length-$r$ prefixes,
\begin{equation}\label{eq:div}
 \limsup_{r\to\infty} r^{-1}(hK_r-\log D_r)\le0.
\end{equation}
\end{theorem}
\begin{proof}
Each step satisfies
\begin{align*}
 x_{i+1}/x_i&=3\,2^{-a_{i+1}}(1+1/(3x_i)),\\
 \log(x_{i+1}/x_i)&=g-ha_{i+1}+\log(1+1/(3x_i)),\\
 \log(x_j/x_0)&=jg-hK_j+S_j=H_j+S_j,\quad
S_j=\sum_{i=0}^{j-1}\log(1+1/(3x_i)).
\end{align*}
If $x_i\to\infty$, the summands tend to zero and are nonnegative. For each $\epsilon>0$ choose $I$ so the summands are at most $\epsilon$ for $i\ge I$. Then $0\le S_r/r\le S_I/r+\epsilon$, so $S_r=o(r)$. Since $x_j\ge1$ and $S_j\le S_r$ for $j\le r$,
\[
 -H_j=-\log(x_j/x_0)+S_j\le\log x_0+S_r,
 \qquad hK_r\le rg+\log x_0+S_r.
\]
In particular $K_r=O(r)$ and
\[
 \frac{C_r}{3^r}=\frac13\sum_{j=0}^{r-1}e^{-H_j}\le\frac{rx_0}{3}e^{S_r}.
\]
Set $\Delta_r=|rg-hK_r|>0$ and $M_r=\max(rg,hK_r)$. The logarithmic form estimate (\citep{matveev}) gives $\Delta_r\ge c(r+1)^{-C}$ for some fixed $c,C>0$. Consequently
\begin{align*}
G_r&=e^{M_r}(1-e^{-\Delta_r})\ge e^{rg}\frac{\Delta_r}{1+\Delta_r}\\
 &\ge 3^r c'(r+1)^{-C},\\
 |q_r|&=C_r/G_r\le \frac{rx_0}{3c'}(r+1)^C e^{S_r}.
\end{align*}
As $x_r\to\infty$, for sufficiently large $r$ the block does not return to $x_0$. Apply Theorem~\ref{thm:escape}:
\begin{align*}
 2e^{hK_r-\log D_r}&=2B_r/D_r\le x_0+|q_r|,\\
 \frac{hK_r-\log D_r}{r}&\le\frac{\log(x_0+|q_r|)-\log2}{r}\\
 &\le \frac{S_r+O(\log(r+1))}{r}\longrightarrow0.
\end{align*}
Taking the upper limit proves the assertion.
\end{proof}
\par\smallskip{\small\raggedright\noindent\textit{Lean 4 appendix.} Formal ingredient: finite nonreturn escape bound; the orbit asymptotics and logarithmic-form estimate give the limit above. G103 \path{word_nonreturn_escape}.\par}

The necessary condition selects the nonpositive escape-density region for divergent positive orbits. On a complete period of a positive periodic orbit, the logarithmic identity instead gives $H_r=-S_r<0$ and the reduced fixed point is integral.

\subsection{Escape as a thermodynamic observable}
Define $E_r=hK_r-\log D_r$. Its field shift is exact:
\begin{equation}
Z_r(\beta,t;\eta)=\sum_{w\in\Om_r}e^{-\beta hK_r+t\log D_r+\eta E_r}
 =Z_r(\beta-\eta,t-\eta).
\end{equation}
For a finite volume this identity holds without a limiting-domain restriction. Its susceptibility, defined as $r^{-1}\partial_\eta\E_\eta E_r$ at $\eta=0$, is
\begin{equation}
 \chi_E=r^{-1}\Var(E_r)=r^{-1}[h^2\Var(K_r)+\Var(\log D_r)-2h\Cov(K_r,\log D_r)].
\end{equation}
From the joint limit \eqref{eq:joint}, $E_r/r$ takes limiting values $h$ and $hk_*-g$ at balanced coexistence, with equal masses. Hence $\chi_E/r\to[g-h(k_*-1)]^2/4$.
Writing $X_r=E_r/r=hB_r-A_r$, its variance tends to
\[
 \tfrac12 h^2+\tfrac12(hk_*-g)^2-\bigl(\tfrac12(h+hk_*-g)\bigr)^2=\tfrac14[g-h(k_*-1)]^2.
\]
Since $\chi_E/r=\Var(X_r)$, this is the stated limit.
This identifies the fluctuation direction associated with the integer-escape inequality.

\par\smallskip{\small\raggedright\noindent\textit{Lean 4 appendix.} Formal counterparts: escape-field shift and finite susceptibility; the critical variance limit follows from the joint phase limit. G107 \path{actual_escape_moment_partition}; G107 \path{actual_escape_susceptibility}; G114 \path{balanced_escape_coefficient}.\par}

\section{Cancellation transport and modular returns}\label{sec:mod}
We would now like to understand how cancellation is carried along a trajectory when we compose blocks. For a congruence-state approach to Collatz using a De Bruijn graph, see Laarhoven and de Weger \citep{laarhoven}. The state that we will use in this calculation is an affine state, which contains more information than the residue of the integer position.
Write $b_w=B_w-A_w$ for the signed gap. Under composition,
\begin{equation}\label{eq:cvector}
 \begin{pmatrix}b_{uv}\\ C_{uv}\end{pmatrix}
 =A_v\begin{pmatrix}b_u\\ C_u\end{pmatrix}+B_u\begin{pmatrix}b_v\\ C_v\end{pmatrix}.
\end{equation}
The vector entries transform together. The associated gcd is not additive.

\begin{theorem}[Cancellation transport]\label{thm:transport}
For nonempty blocks $u,v$,
\begin{equation}\label{eq:cancel}
 \gcd(d_u,d_{uv})=\gcd(d_u,d_v)=\gcd(d_v,d_{uv}).
\end{equation}
\end{theorem}
\begin{proof}
Let $e>0$ and suppose $e\mid d_u$. Then $e\mid b_u,C_u$ and $\gcd(e,B_u)=1$. Reducing \eqref{eq:cvector} modulo $e$ gives
\begin{align*}
 b_{uv}&\equiv B_u b_v\pmod e, & C_{uv}&\equiv B_u C_v\pmod e,\\
 e\mid d_{uv}&\Longleftrightarrow e\mid b_{uv},\ e\mid C_{uv}\\
 &\Longleftrightarrow e\mid b_v,\ e\mid C_v\Longleftrightarrow e\mid d_v.
\end{align*}
Consequently the sets of common divisors of $(d_u,d_{uv})$ and $(d_u,d_v)$ coincide. If instead $e\mid d_v$, $\gcd(e,A_v)=1$ and the vector reduces to $A_v(b_u,C_u)^{\mathsf T}$, yielding
\[
 e\mid d_{uv}\Longleftrightarrow e\mid b_u,\ e\mid C_u\Longleftrightarrow e\mid d_u.
\]
The greatest elements of the respective sets of common positive divisors give the two equalities in \eqref{eq:cancel}.
\end{proof}
\par\smallskip{\small\raggedright\noindent\textit{Lean 4 appendix.} Formal counterparts: prefix and suffix cancellation transport with explicit coprimality premises. G131 \path{prefix_transport}; G131 \path{suffix_transport}; G132 \path{adjacent_unit}.\par}

An elementary step has $C=1$, hence $d=1$. For consecutive nonempty prefixes, \eqref{eq:cancel} therefore gives $\gcd(d_r,d_{r+1})=1$. Nonadjacent cancellation factors may share divisors, but any shared factor must divide the intervening block's cancellation factor. This gives a deterministic arithmetic renewal constraint on adjacent cancellation factors.

\subsection{A finite modular group representation}
Fix a modulus $m>1$ coprime to six and let the cumulative prefix state be
\begin{equation}
 \mathcal F_i=(\lambda_i,\mu_i)=(A_iB_i^{-1},C_iB_i^{-1})\pmod m,
 \qquad\mathcal F_0=(1,0).
\end{equation}
The inverses here are in $\Z/m\Z$. This is a state in the affine group. For the intervening block from $i$ to $j$, with coefficients $a,b,c$, we have $\lambda_j=ab^{-1}\lambda_i$ and $\mu_j=ab^{-1}\mu_i+cb^{-1}$.

\begin{theorem}[Modular return equivalence]\label{thm:return}
For $0\le i<j$ and cancellation factor $d_{i,j}$ of the intervening word,
\begin{equation}
 \mathcal F_i=\mathcal F_j\pmod m\quad\Longleftrightarrow\quad m\mid d_{i,j}.
\end{equation}
For an actual integer orbit this is also equivalent to $\lambda_i=\lambda_j$ and $x_i=x_j$ modulo $m$.
\end{theorem}
\begin{proof}
Composition in $\mathbb Z/m\mathbb Z$ gives
\[
 \lambda_j-\lambda_i=(ab^{-1}-1)\lambda_i,\qquad
 \mu_j-\mu_i=(ab^{-1}-1)\mu_i+cb^{-1}.
\]
Both $b$ and $\lambda_i$ are units. Hence
\begin{align*}
 \lambda_j=\lambda_i&\Longleftrightarrow ab^{-1}=1\Longleftrightarrow a=b,\\
 \lambda_j=\lambda_i,\ \mu_j=\mu_i&\Longleftrightarrow a=b,\ c=0\\
 &\Longleftrightarrow m\mid(a-b),\ m\mid c\\
 &\Longleftrightarrow m\mid\gcd(|a-b|,c)=d_{i,j}.
\end{align*}
For an actual integer orbit, $x_j-x_i=(\lambda_j-\lambda_i)x_0+\mu_j-\mu_i$ modulo $m$. If $\lambda_j=\lambda_i$, then $x_j=x_i$ exactly when $\mu_j=\mu_i$. This proves the second equivalence.
\end{proof}
\par\smallskip{\small\raggedright\noindent\textit{Lean 4 appendix.} Formal components: affine return equivalence and orbit-clock characterization over a ring with the specified units; the modular specialization is given above. G135 \path{affine_return_iff}; G136 \path{clock_position_iff}; G136 \path{clock_return_iff}.\par}

So in keeping track of returns we have to retain the multiplicative clock along with the position. A return of the position by itself does not necessarily imply a return in the cancellation state.

Let $\mathcal H_m$ be the subgroup of units generated by $2$ and $3$. The number of possible cumulative affine states is at most $M_m=m|\mathcal H_m|$. For $N=r+1$ cumulative states, write $n_z$ for their occupancies. The number of returning pairs is
\begin{equation}
R_m=\sum_z\binom{n_z}{2}=\tfrac12(\sum_z n_z^2-N).
\end{equation}
By Cauchy--Schwarz, $R_m\ge\max(0,N^2/(2M_m)-N/2)$.
Indeed $\sum_z n_z=N$ and $(\sum_z n_z)^2\le M_m\sum_z n_z^2$. Consequently
\[
 2R_m+N\ge N^2/M_m,\qquad \frac{R_m}{\binom N2}\ge\max\left(0,\frac{N/M_m-1}{N-1}\right)\longrightarrow 1/M_m
\]
as a lower bound when $N\to\infty$ with $m$ fixed.
At fixed $m$ the limiting inferior of the fraction of returning pairs is at least $1/M_m$. This is deterministic and applies to any valuation word, even without survival.

A counterexample prevents us from promoting interval recurrence to recurrence to the initial state. The infinite valuation word $(1,2,1,1,\dots)$ has nonnegative prefix growth. Modulo five its cumulative states are
\[ (1,0),\ (4,3),\ (3,0),\ (2,3),\ (3,0),\ (2,3),\ldots. \] Indeed the elementary state update is $(\lambda,\mu)\mapsto(3\cdot2^{-a}\lambda,3\cdot2^{-a}\mu+2^{-a})$ modulo five. Starting with $(1,0)$, $a=1$ gives $(4,3)$, then $a=2$ gives $(3,0)$; repeated $a=1$ acts as $(3,0)\mapsto(2,3)\mapsto(3,0)$. Also $H_1=g-h>0$, $H_2=2g-3h>0$ and $H_j=H_2+(j-2)(g-h)\ge0$ for $j\ge2$. Thus the word is a survivor and has infinitely many interval returns but no return to $(1,0)$ after time zero. The example establishes the obstruction at the level of symbolic survivor histories.

\begin{figure}[!htb]
\centering\includegraphics[width=.84\textwidth]{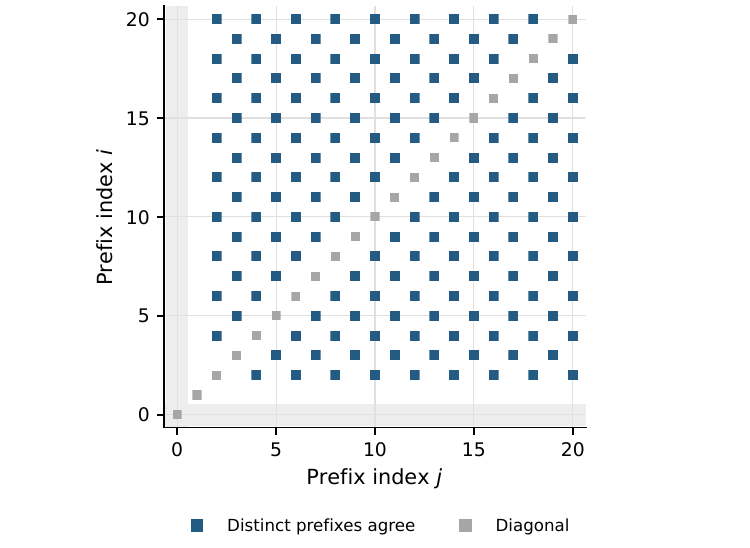}
\caption{Exact modular return matrix for the first twenty letters of $(1,2,1,1,\ldots)$ modulo five. Entry $(i,j)$ is one exactly when the cumulative affine states agree. Dark markers indicate equal states at distinct prefix indices; gray markers indicate diagonal equalities. The shaded row and column at index zero show the isolated initial state: interval recurrence does not imply recurrence to the origin. Every off-diagonal upper-triangular entry is independently checked against divisibility of $d_{i,j}$.}\label{fig:modular_returns}
\end{figure}

Figure~\ref{fig:modular_returns} displays the isolated initial affine state and the repeated returns between subsequent states.

\subsection{A prime-power interaction}
Prime factorization and Theorem~\ref{thm:return} give the finite identity
\begin{equation}\label{eq:prime}
 \sum_{0\le i<j\le r}\log d_{i,j}
 =\sum_{p\ge5\,\mathrm{prime}}\sum_{k\ge1}(\log p) R_{p^k}.
\end{equation}
Only finitely many terms are nonzero at a given horizon.
For each finite interval write $d_{i,j}=\prod_{p\ge5}p^{v_p(d_{i,j})}$. Then
\begin{align*}
 \log d_{i,j}&=\sum_{p\ge5}(\log p)v_p(d_{i,j})=\sum_{p\ge5}\sum_{k=1}^{v_p(d_{i,j})}\log p,\\
 \sum_{i<j}\log d_{i,j}&=\sum_{p\ge5}\sum_{k\ge1}(\log p)\sum_{i<j}\mathbf1_{p^k\mid d_{i,j}}\\
 &=\sum_{p\ge5}\sum_{k\ge1}(\log p)R_{p^k}.
\end{align*}
The sums can be exchanged because only finitely many prime powers divide the finitely many interval cancellation factors.
This calculation suggests a way to characterize interactions between indices of a trajectory through different prime powers. We can introduce a field conjugate to the sum on the left and use the finite-volume fluctuation--response relation. Note that using a fixed finite set of moduli is different from using the full set that increases with the horizon; the scaling in the thermodynamic limit need not be the same.

\section{Exact integer non-descent and finite-horizon realization}\label{sec:global}
For a word $w$ realized by an odd integer $n>1$, the non-descent condition at prefix $j$ is exactly
\begin{equation}
 (3^j-2^{K_j})n+C_j\ge0.
\end{equation}
For $n>0$ and $3^j\ge2^{K_j}$ the left side is nonnegative. If $3^j<2^{K_j}$, rearrangement gives $n\le C_j/(2^{K_j}-3^j)$, since the divisor is strictly positive. Taking the conjunction over $j$ is therefore equivalent to $n\le U_w$ on the realization cylinder, where
\begin{equation}
U_w=\min_{j:2^{K_j}>3^j}\frac{C_j}{2^{K_j}-3^j},
\end{equation}
with minimum of the empty set interpreted as $+\infty$. If $b_w$ is the least positive odd representative greater than one of the exact cylinder, the word admits a non-descending positive realization if and only if $b_w\le U_w$. This is an exact finite-horizon guard on the positive integers. It is different from membership of $w$ in $\Om_r$.

Let $\mathcal E_r=\{n\in\Z_{\rm odd}:n>1,\ T^j(n)\ge n,\ 1\le j\le r\}$ and let $N_{\min}(r)=\min\mathcal E_r$, with the empty-set value $+\infty$. The sets are nested decreasing. The positive Collatz conjecture is equivalent to each $n>1$ odd eventually reaching a smaller integer: one direction is immediate; the other uses strong induction over the positive odd integers. This, in turn, is equivalent to
\begin{equation}\label{eq:goal}
 \bigcap_r\mathcal E_r=\varnothing\quad\Longleftrightarrow\quad
 \lim_{r\to\infty}N_{\min}(r)=+\infty.
\end{equation}
For the last equivalence, if the nested sets have members in a common finite interval at every horizon, some member persists forever.
The equivalence follows by strong induction and nestedness. If every $n>1$ has a first descent, strong induction shows that the smaller odd integer reached by that descent eventually reaches one, so $n$ does too. Conversely, a trajectory reaching one descends below any initial $n>1$. Thus the conjecture is equivalent to $\forall n>1\ \exists r:n\notin\mathcal E_r$. If $N_{\min}(r)$ does not tend to infinity, nestedness implies there exists finite $M$ with $\mathcal E_r\cap[2,M]\ne\varnothing$ for every $r$. A decreasing sequence of nonempty subsets of the finite set of odd integers in $[2,M]$ eventually stabilizes at a nonempty set, giving a member of $\bigcap_r\mathcal E_r$. Conversely such a member $n$ implies $N_{\min}(r)\le n$ for all $r$. This proves both implications.
The all-one word has $A=3^r$, $B=2^r$, $C=3^r-2^r$. The cylinder condition becomes
\[
 3^r(n+1)\equiv0\pmod{2^{r+1}}\quad\Longleftrightarrow\quad n\equiv-1\pmod{2^{r+1}}.
\]
Every finite class contains arbitrarily large positive integers, but the intersection in $\mathbb Z_2$ is the singleton $\{-1\}$. It illustrates why arbitrary finite realizability is not positive-integer infinite realizability.

In particular, the least positive representative is $2^{r+1}-1$, which diverges with $r$ even though the nested two-adic intersection is the singleton $\{-1\}$.

\par\smallskip{\small\raggedright\noindent\textit{Lean 4 appendix.} Formal counterpart: equivalence of finite-cutoff escape and pointwise escape. G98 \path{escape_equiv}.\par}

\subsection{Quantitative transfer to positive integer intervals}\label{subsec:haartransfer}
We come back now to the relation between the ensemble and the integers that realize its histories. The cylinder law in Proposition~\ref{prop:cylinder} will help us make this relation quantitative for finite samples of starting integers. There is a precedent for using arithmetic progressions to study coefficient stopping times in the work of Terras \citep{terras}, and the density argument of Everett \citep{everett} provides another approach. Here we would like to retain the denominator as an observable and, more generally, obtain a bound that works for any nonnegative weight on survivor words.

For $L\ge0$, $M\ge1$ integers, put $I_{L,M}=\{2(L+i)+1:0\le i<M\}$ and let $w_r(n)$ be the first $r$ accelerated valuations of $n$. For $f:\Om_r\to[0,\infty)$ define
\begin{align*}
 Q_r(f)&=\sum_{w\in\Om_r}2^{-K(w)}f(w),\\
 Q_{r,L,M}(f)&=\frac1M\sum_{\substack{n\in I_{L,M}:\ w_r(n)\in\Om_r}} f(w_r(n)).
\end{align*}
Define the exact integer threshold
\begin{equation}\label{eq:non_descent_cut}
 U_r^*=\max_{1\le j\le r}\frac{j3^{j-1}}{2^{b_j}-3^j},\qquad
 b_j=\min\{b\in\N:2^b>3^j\}.
\end{equation}
\begin{theorem}[Finite-interval Haar transfer]\label{thm:haartransfer}
For every $r,L,M$ and nonnegative $f$,
\begin{equation}\label{eq:transfer}
 |Q_{r,L,M}(f)-Q_r(f)|\le\frac{3^r}{M}Q_r(f).
\end{equation}
Moreover $U_r^*=O((r+1)^C)$ for some finite constant $C>0$, and for every positive odd $n>U_r^*$,
\begin{equation}\label{eq:guard_equivalence}
 w_r(n)\in\Om_r\quad\Longleftrightarrow\quad T^j(n)\ge n\ \ (1\le j\le r).
\end{equation}
In particular, if $2L+1>U_r^*$, the integer sum in \eqref{eq:transfer} can be taken over the exact non-descent event.
\end{theorem}
\begin{proof}
For a fixed $w\in\Om_r$, write its unique odd cylinder residue as $2c+1$ modulo $2^{K(w)+1}$. The odd indices of $I_{L,M}$ realizing $w$ are precisely those satisfying $L+i\equiv c\pmod{2^{K(w)}}$. If $M=q2^{K(w)}+s$, $0\le s<2^{K(w)}$, each residue occurs either $q$ or $q+1$ times in the interval of indices. Thus, for the number $N_{L,M}(w)$ of realizations,
\begin{align*}
 |N_{L,M}(w)-M2^{-K(w)}|&\le1,\\
 \left|\frac{N_{L,M}(w)}M-2^{-K(w)}\right|&\le\frac{2^{K(w)}}M 2^{-K(w)}\le\frac{3^r}M 2^{-K(w)}.
\end{align*}
The last bound uses $2^{K(w)}\le3^r$. The cylinder classes for distinct words are disjoint because the exact valuation word is unique. Consequently
\begin{align*}
 |Q_{r,L,M}(f)-Q_r(f)|
 &\le\sum_{w\in\Om_r}f(w)\left|\frac{N_{L,M}(w)}M-2^{-K(w)}\right|\\
 &\le\frac{3^r}M\sum_{w\in\Om_r}f(w)2^{-K(w)},
\end{align*}
proving \eqref{eq:transfer}.

For the guard, suppose that $w_r(n)$ fails the multiplicative survivor constraint and let $j$ be its first failing prefix. Then $K_j\ge b_j$ and $H_i\ge0$ for $0\le i<j$. The numerator at $j$ satisfies
\begin{align*}
 C_j&=3^{j-1}\sum_{i=0}^{j-1}e^{-H_i}\le j3^{j-1},\\
 2^{K_j}-3^j&\ge 2^{b_j}-3^j>0.
\end{align*}
If $T^j(n)\ge n$, the exact affine formula gives
\begin{align*}
 2^{K_j}n&\le3^jn+C_j,\\
 n&\le\frac{C_j}{2^{K_j}-3^j}\le\frac{j3^{j-1}}{2^{b_j}-3^j}\le U_r^*.
\end{align*}
Thus for $n>U_r^*$ failure of the multiplicative constraint implies failure of exact non-descent. Conversely, $H_j\ge0$ for all $j$ gives $(3^j-2^{K_j})n+C_j\ge0$, so $T^j(n)\ge n$. This proves \eqref{eq:guard_equivalence}.

For the threshold bound set $\Lambda_j=b_jh-jg>0$. Since $b_j\le\kappa j+1$, the two-logarithm bound used in Lemma~\ref{lem:gap} gives constants $c_1,C_1>0$ such that $\Lambda_j\ge c_1(j+1)^{-C_1}$. Then
\begin{align*}
 2^{b_j}-3^j&=3^j(e^{\Lambda_j}-1)\ge3^j\Lambda_j,\\
 \frac{j3^{j-1}}{2^{b_j}-3^j}&\le\frac{j}{3\Lambda_j}\le\frac{(j+1)^{C_1+1}}{3c_1},\\
 U_r^*&\le\frac{(r+1)^{C_1+1}}{3c_1}.
\end{align*}
This completes the proof.
\end{proof}
\par\smallskip{\small\raggedright\noindent\textit{Lean 4 appendix.} Formal ingredients: exact cylinders and signed affine traces, G12 \path{exact_cylinder} and G97 \path{trace_affine}; the logarithmic-gap input is related to G80 \path{gap_budget_of_log_bound}. G157 \path{exact_odd_index_cylinder}, \path{quotient_discrepancy}; G158 \path{first_failure_bound}, \path{cutoff_budget}; G159 \path{weighted_transfer}, \path{pressure_error}, \path{transferred_pressure_limit}. Interval cardinality identification and the logarithmic-form specialization are assembled analytically.\par}

\paragraph{Weighted integer pressure.}
For $w\in\Om_r$ let $f_{\beta,t}(w)=2^{-(\beta-1)K(w)}D_w^t$. It satisfies
\begin{align*}
 Q_r(f_{\beta,t})&=\sum_w2^{-K(w)}2^{-(\beta-1)K(w)}D_w^t=Z_r(\beta,t).
\end{align*}
Put $\eta_r=3^r/M_r$. If $\eta_r<1$, then \eqref{eq:transfer} gives
\begin{align*}
 1-\eta_r&\le\frac{Q_{r,L_r,M_r}(f_{\beta,t})}{Z_r(\beta,t)}\le1+\eta_r,\\
 \left|r^{-1}\log Q_{r,L_r,M_r}(f_{\beta,t})-P_r(\beta,t)\right|
 &\le-r^{-1}\log(1-\eta_r).
\end{align*}
Hence for $\beta>0$, $M_r/3^r\to\infty$ and $2L_r+1>U_r^*$, the pressure $P(\beta,t)$ is also the limiting normalized logarithm of the corresponding weighted empirical mean over exact non-descending positive integer trajectories. The cutoff and interval width specify the joint large-horizon, large-starting-value limit.

\paragraph{Unweighted non-descent and denominator concentration.}
At $\beta=1,t=0$ the Haar survival mass is $Z_r(1,0)$ and the corresponding conditional history law is $\mu_{r,1,0}$. The fluid optimizer is $k_*(1)=\kappa$ because $\kappa<2$. Thus $F(1)=s(\kappa)-g<0$. For $I_{0,M_r}$ (or any positive odd interval of that size), the total number of starting values not covered by \eqref{eq:guard_equivalence} is at most $\lfloor U_r^*\rfloor+1$. If $p_{r,L,M}$ is the exact non-descent fraction in the interval, then
\begin{align*}
 |p_{r,L,M}-Z_r(1,0)|&\le\frac{3^r}{M}Z_r(1,0)+\frac{\lfloor U_r^*\rfloor+1}{M},\\
 \left|\frac{p_{r,L,M}}{Z_r(1,0)}-1\right|
 &\le\frac{3^r}{M}+\frac{(\lfloor U_r^*\rfloor+1)2^r}{M}.
\end{align*}
The all-one word gives $Z_r(1,0)\ge2^{-r}$ in the second inequality. If $M_r/3^r\to\infty$, both errors tend to zero, uniformly in $L$. In particular
\begin{equation}\label{eq:integer_survival_rate}
 \lim_{r\to\infty}\frac1r\log p_{r,L_r,M_r}=s(\kappa)-g.
\end{equation}
This is the accelerated-horizon survival rate associated with the classical coefficient-stopping-time law, now with a quantitative finite-interval transfer. For instance, $r=\lfloor c\log M\rfloor$ with $0<c<1/g$ gives $p_{r,L,M}=M^{-c[g-s(\kappa)]+o(1)}$ uniformly in $L$.

For the denominator refinement fix $0<\epsilon<g$ and let
\begin{align*}
 B_r(\epsilon)&=\{w\in\Om_r:\log D_w/r\le g-\epsilon\},\\
 F_\epsilon&=\max_{1\le k\le\kappa}\{(1-\epsilon/g)s(k)-hk\}.
\end{align*}
Summation of \eqref{eq:env} over these sectors gives
\begin{align*}
 Q_r(\mathbf1_{B_r(\epsilon)})&\le\lfloor\kappa r\rfloor\exp(b_r+u_r+rF_\epsilon),\\
 \limsup_{r\to\infty}r^{-1}\log \mu_{r,1,0}(B_r(\epsilon))&\le F_\epsilon-F(1)<0.
\end{align*}
The strict inequality holds because at $k=1$ the value is $-h<F(1)$, while for every $k>1$ one subtracts the strictly positive quantity $\epsilon s(k)/g$ from a value at most $F(1)$; the continuous objective attains its maximum on the compact interval. If $2L_r+1>U_r^*$ and $M_r/3^r\to\infty$, then for the conditional empirical law $\widehat\mu_{r,L_r,M_r}$ of histories among exact non-descending starting values, \eqref{eq:transfer} applied to $f=\mathbf1_B$ and $f=1$ gives for any $B\subseteq\Om_r$,
\begin{align*}
 \frac{1-\eta_r}{1+\eta_r}\mu_{r,1,0}(B)&\le\widehat\mu_{r,L_r,M_r}(B)
 \le\frac{1+\eta_r}{1-\eta_r}\mu_{r,1,0}(B).
\end{align*}
In particular the conditional probability of $B_r(\epsilon)$ for the integer samples has the same negative upper exponential rate $F_\epsilon-F(1)$. This is of interest because we are able to say something about the denominator distribution for the non-descending integer histories, in addition to the probability of survival.

\subsection{Obstruction to a stationary probability on native positive integers}\label{subsec:nativestationarity}
Let $T$ be the deterministic accelerated map on positive odd integers and let $\rho$ be an invariant probability, meaning $\rho(T^{-1}B)=\rho(B)$ for all subsets $B$. For a positive odd integer $n$ that is not periodic, define $B_k=T^{-k}\{n\}$ for $k\ge0$. If $x\in B_k\cap B_\ell$ for $k<\ell$, then
\begin{align*}
T^k(x)&=n,\qquad T^\ell(x)=n,\\
T^{\ell-k}(n)&=T^{\ell-k}(T^k(x))=T^\ell(x)=n,
\end{align*}
contradicting nonperiodicity. Thus the $B_k$ are disjoint. Invariance gives $\rho(B_k)=\rho(\{n\})$ for every $k$, and consequently
\begin{align*}
 (N+1)\rho(\{n\})&=\sum_{k=0}^N\rho(B_k)=\rho\left(\bigcup_{k=0}^N B_k\right)\le1,\\
 \rho(\{n\})&\le (N+1)^{-1}\longrightarrow0.
\end{align*}
Countable additivity shows that $\rho$ is supported on periodic integers. On a periodic cycle each state has precisely one periodic predecessor, so invariance forces all masses on that cycle to coincide; any invariant probability is therefore a mixture of uniform cycle laws. If the positive Collatz conjecture holds, the only cycle of the accelerated odd map is $\{1\}$ and $\rho=\delta_1$. The invariant probabilities on the native positive integer space are thereby characterized in terms of its periodic cycles.

\section{Discussion}
{\setlength{\emergencystretch}{3em}
The question that motivated the thermodynamic calculations in this work was whether an arithmetic quantity for an entire history could be used to understand the collective statistics of Collatz trajectories. The choice of the reduced denominator of the affine fixed point as an observable is important as it is not a sum of contributions from the individual steps. To calculate the partition function with this observable we needed a counting result. In Theorem~\ref{thm:sector} we develop a centered cyclic deletion procedure using the congruence-based deletion and numerator-counting method of Lagarias \citep{lagarias90}, but retain the composition entropy and use a centered stopping scale. At a given slope $k$ the leading term of the counting envelope is $(s(k)/g)\log D$. Recall the comparison we made with the elementary count in Proposition~\ref{prop:elementarysector}. The latter gives a rate $\min(s(k),a)$ which, when used to estimate the pressure at coexistence, leaves an excess in the upper bound. With $s(k)a/g$ there is an improvement over the entire intermediate region. This was what enabled us to obtain the two branches of the pressure in Theorem~\ref{thm:pressure}, corresponding to a low-denominator regime and a high-denominator regime with the composition-entropy maximizer. We also wanted to understand whether the pressure is due to repetition of the histories. In Theorem~\ref{thm:restrictedpressure} we find that the fluid pressure is unaffected by removing the repeated words, and that after removal of the all-one word we recover both branches along horizons with two diverging factors. The criterion for obtaining the frozen pressure in a restricted ensemble concerns both the near-minimal valuation and the subextensive growth of the logarithm of the denominator.

From the calculation of the pressure we obtain a first-order transition for the denominator density. In the study of the distributions at coexistence we see why this characterization of the transition is useful. The intermediate densities are suppressed exponentially, the balanced distribution tends to a two-point law, and the crossover is logistic. The joint critical covariance has rank one. The internal-energy difference and the entropy, along with the slope of the coexistence curve, have the canonical thermodynamic relations discussed earlier. We have illustrated these results by finite system size calculations in which the arithmetic multiplicities are counted exactly. The point of proceeding in this order, from the counting problem to the thermodynamic limit, is that the statistics we obtain are a consequence of the arithmetic estimate.

The other part of the work deals with the change of scale. In composing the affine blocks we have to carry the survivor and realization guards with them. What makes the renormalization qualitatively different from simply replacing a block by its marginal distribution is illustrated by the example in Section~\ref{sec:rg}: the two ensembles in the example have the same block marginals but different distributions of the composite denominator. To characterize the information that is lost we used conditional potentials and a quantitative merger bound. This is an instance of exact marginalization and effective interactions in the position-space renormalization formalism \citep{vanenter}, where our choice of variables comes from the valuation and congruence data. For the work calculation, in addition to the interaction work and the redistribution of the probability, there is a free-energy cost due to restriction of the arithmetic support.

There is also a nonequilibrium aspect to the construction. Recall that the steady-state distribution does not characterize the currents of a Markov process. We gave an example of auxiliary dynamics with nonzero stationary currents having the same Gibbs distribution as a reversible process. In this setting the stationary-law work relation, the adjoint reverse process and the housekeeping entropy give a way of separating the contributions to path irreversibility. Upon coarse projection the stationary current is conserved in the sense of the flux projection and the one-step relative entropy contracts. These are finite-ensemble relations in stochastic thermodynamics for which the transition kernel needs to be specified. For the symbolic histories, the calculation of subsequential prefix limits and the characterization of the shift-invariant anchored laws show the importance of the initial-time constraint.

Finally, one of our aims in using the arithmetic ensemble was to retain a connection to actual integer trajectories. The results on signed realization, escape, reconstruction and modular returns give a description at the level of individual histories. The escape observable gives a necessary asymptotic constraint for divergent orbits by relating the denominator of the fixed point to the starting integer. From the finite-interval transfer theorem we have a relative discrepancy of at most $3^r/M$ for nonnegative weights on the survivor words. Once the starting value is above the polynomial first-failure cutoff, multiplicative survival and exact non-descent are equivalent. In the joint limit specified in the transfer theorem, we can therefore interpret the tilted pressure and the exponential suppression of small denominators in terms of finite-horizon integer histories. The cancellation transport and modular recurrence calculations give us information about what is carried from one arithmetic block to another. The work presented here develops a statistical mechanics of finite Collatz histories using exact arithmetic, with the pressure, its phase structure and the correlations between blocks obtained from that construction.

\par}
\section*{Data, code and electronic appendix}\label{sec:cert}
The electronic Lean 4 appendix accompanying the manuscript contains the paper-specific formal development, its declaration index and pinned Lean/Mathlib configuration. The designated repository for the electronic appendix is \url{https://github.com/umdsid/collatz-paper1-lean}; the companion snapshot for this manuscript is identified by the release tag \path{paper1-v2}. The formal results retain their explicit hypotheses; analytical bridges and external logarithmic-form estimates are identified locally. The local proof references identify the corresponding scripts and declarations. The accompanying index and correspondence ledger give their fully qualified names and hypotheses.

All thirteen figures are generated by the deterministic Matplotlib program \path{reproducibility/make_figures.py}, with the plotted CSV data, vector PDFs and environment manifest supplied alongside it. For the finite survivor enumeration, initialize $(K,C)=(0,0)$ and append at depth $j$ every $a\ge1$ satisfying $2^{K+a}\le3^j$, updating $(K,C)$ to $(K+a,3C+2^K)$. Integer gcds and reduced denominators are evaluated exactly. Multiplicities are counted; the enumeration sizes are $30$, $476$, $8045$, $51033$ and $312455$ words at $r=6,9,12,14,16$, respectively. Partition sums use double-precision logarithms with log-sum-exp stabilization. Balanced fields use bisection of the log ratio of the high and low restricted sums at $\epsilon=g/4$ and $\beta=2$, with endpoint-mass equality checked to absolute tolerance $10^{-10}$. The full partition includes the intermediate sector. Captions distinguish finite enumerations, analytical curves and deterministic examples.

\end{document}